\documentclass[10pt,a4paper]{article}
\usepackage[margin=20mm]{geometry}
\usepackage{cite}
\usepackage{amsmath,amssymb,amsthm,bm,hyperref}
\usepackage{amsfonts}
\usepackage{mathrsfs}
\usepackage{bm}

\numberwithin{equation}{section}
\title{Toward Klein--Gordon Quantization in Teleparallel Gravity with a Coframe--Spin-Connection Pair}

\author{Alexandre Landry\\Dalhousie University\\ Halifax, Nova Scotia, Canada, B3H 4R2\\\texttt{a.landry@dal.ca}}
\date{\today}
\begin{document}
\maketitle
\begin{abstract}
	We develop a covariant formulation of Klein--Gordon
	quantization on teleparallel geometries described by
	a coframe and a flat Lorentz spin connection.
	The formally self-adjoint scalar operator is constructed
	with respect to the invariant volume measure, and
	its parity-even nonminimal couplings to the irreducible
	torsion invariants and the boundary term are classified.
	We identify the curvature-equivalent and conformally
	covariant sectors and establish how inequivalent
	teleparallel realizations of the same metric can
	produce distinct scalar dynamics.
	A general scalar--torsion action yields independent
	coframe, connection and scalar equations, together
	with an explicit decomposition of the coupled
	kinetic matrix and its primary degeneracy conditions.
	The fixed-background quantum theory is formulated
	through the covariant symplectic structure, causal
	propagators and Hadamard states.
	Time-dependent torsion on a flat metric provides
	exactly solvable particle-production models,
	including nontrivial transparent profiles.
	Scalar-induced semiclassical corrections generate
	higher-order torsion counterterms, conformal-anomaly
	contributions and nonlocal vacuum-polarization
	interactions.
	Applications to homogeneous cosmologies, spherically
	symmetric geometries and generalized McVittie
	backgrounds illustrate the resulting framework.
	In particular, two teleparallel realizations of the
	Schwarzschild metric exhibit different horizon
	behaviour, and an exact massless scalar spectral
	stability threshold is obtained for the
	Painlev\'e--Gullstrand realization.
	These results establish a framework for scalar
	quantum fields and their semiclassical backreaction
	in teleparallel gravity, distinguishing metric
	equivalence from teleparallel and quantum-field
	equivalence.
\end{abstract}


\section{Introduction}
\label{sec:introduction}

Teleparallel gravity provides a geometrical formulation
of gravitation in which curvature is replaced by
torsion as the fundamental geometrical quantity.
The teleparallel equivalent of general relativity
(TEGR) reproduces Einstein's gravitational equations,
whereas more general torsion-based actions, including
New General Relativity (NGR) and nonlinear extensions,
define alternative gravitational dynamics
\cite{HS,Aldrovandi,Maluf,BahamondeReview,
	BahamondeBoehmerKrsak2017}.
In the covariant formulation, the fundamental
geometrical variables are a coframe and a flat
Lorentz spin connection, transforming simultaneously
under local Lorentz transformations \cite{Krssak}.

An important feature of this formulation is that
a spacetime metric does not uniquely determine
its teleparallel geometry.
Distinct coframe--spin-connection pairs may induce
the same metric while possessing inequivalent
torsion tensors and affine symmetry structures
\cite{ColeyVanDenHoogenMcNutt2020,
	McNuttColeyVanDenHoogen2021,
	ColeySym,McNuttSym,McNuttColeyVanDenHoogen2024RC}.
This distinction raises a fundamental question:
under which conditions can classical and quantum
matter fields distinguish teleparallel geometries
that are metrically equivalent?

Scalar fields provide a natural setting in which
to investigate this question.
Nonminimal scalar--torsion interactions have been
studied extensively in teleparallel cosmology,
dark-energy models and generalized gravitational
theories \cite{Geng,BW,BBW,HJU,H1,H2,H3,
	Flathmann,HohmannPfeifer2021Axion}.
The corresponding conformal transformations and
field-redefinition invariants establish important
connections with scalar--tensor gravity
\cite{Brans,H2024}.
However, the classical gravitational formulation
and the quantum theory of scalar fluctuations
address distinct aspects of the same problem.
A unified treatment must account for the
self-adjointness of the scalar wave operator,
the independent geometrical variations,
the constrained canonical structure and the
quantum response to changes in torsion.

Quantum field theory on curved spacetimes provides
the mathematical foundations for scalar
quantization through normally hyperbolic
operators, conserved symplectic structures,
causal Green functions and Hadamard states
\cite{BD,WaldQ,Fulling,BGP,Bar,
	BeniniDappiaggiHack2013,Radzikowski}.
Locally covariant quantum field theory further
relates the response of quantum observables to
variations of the underlying geometrical
structures \cite{BFV,FewsterVerch2012}.
In a teleparallel setting, these variations
need not involve a change of metric.
Independent torsion-dependent scalar couplings
therefore introduce a geometrical response
beyond the conventional metric description.

The present work develops this scalar sector
within the covariant coframe--spin-connection
formulation, complementing the investigation
of Dirac quantization in Ref.~\cite{LandryDirac}.
Unlike spinorial fields, Lorentz scalars carry
no direct spin-connection representation.
Nevertheless, the spin connection enters
their nonminimal interactions through the
irreducible torsion invariants and the
teleparallel boundary term.

The first objective is to establish the
volume-compatible Klein--Gordon operator and
identify the conditions under which it reduces
to a purely metric operator.
The torsion-trace contribution to the affine
d'Alembertian must be compensated to recover
formal self-adjointness with respect to the
invariant volume measure.
The resulting nonminimal scalar potential
distinguishes the vectorial, axial and
tensorial torsion sectors and admits both
curvature-equivalent and conformally covariant
subfamilies.

The second objective is to embed this operator
in a general dynamical scalar--torsion action.
Independent variations of the coframe,
flat spin connection and scalar field yield
a unified constitutive formulation.
The Hamiltonian analysis extends the irreducible
kinetic decomposition of NGR
\cite{Blixt,BlixtEtAl2021PrimaryConstraints,
	HamiltonReview} by incorporating the scalar
and its boundary-induced derivative coupling.
In particular, the mixed trace--scalar sector
introduces additional kinetic degeneracy
conditions, whose interpretation requires
the constrained-system framework of
Refs.~\cite{Dirac,Henneaux,LeeWald}.

The third objective is to characterize the
quantum and semiclassical consequences of
relative teleparallel variations.
On prescribed globally hyperbolic backgrounds,
the scalar field is quantized using the
standard covariant phase-space and algebraic
constructions.
The teleparallel dependence is encoded in
the scalar operator and its associated
causal propagators. Exact time-dependent torsion profiles on a flat metric
demonstrate that particle production can occur independently
of metric expansion or curvature. Within the exactly solvable
family considered below, special transparent profiles produce
no asymptotic particles. The particle interpretation and
unitary implementability of the corresponding Bogoliubov
transformations are understood within the standard framework
of Refs.~\cite{Parker,Shale1962}.

At the semiclassical level, scalar fluctuations
induce local and nonlocal corrections to the
gravitational effective action.
The heat-kernel expansion, local Wick
polynomials and vacuum-polarization form factors
provide complementary descriptions of these
corrections
\cite{DeWitt,Vassilevich,ParkerToms,HollandsWald}.
Their torsion-dependent contributions clarify
the effective-field-theory status of quadratic
scalar--torsion models.

The general formalism is subsequently applied
to homogeneous cosmologies, static spherical
geometries and generalized McVittie backgrounds.
These applications are motivated by recent
investigations of teleparallel de Sitter and
spherically symmetric geometries
\cite{ColeyLandryVanDenHoogenMcNutt2023,
	ColeyLandryVanDenHoogenMcNutt2024},
as well as cosmological and black-hole
solutions in NGR and scalar--tensor theories
\cite{Lopez25,Lopez26,YCL,YildirimColey}.
Particular attention is given to inequivalent
teleparallel realizations of the Schwarzschild
metric, for which scalar horizon regularity
and spectral stability depend on the
nonminimal torsion couplings.

The scope of this work is the classical
coupled scalar--torsion system, the quantum
scalar field on prescribed backgrounds and
its scalar-induced semiclassical corrections.
The complete quantization of the constrained
gravitational sector and a universal
classification of its propagating degrees
of freedom are not assumed.

The paper is organized as follows.
Sections~2 and~3 establish the teleparallel
geometrical framework and the scalar wave
operator.
Sections~4 and~5 introduce the general
scalar--torsion action and its independent
variational equations.
Sections~6--8 develop the canonical formulation,
covariant phase space and Klein--Gordon
quantization.
Section~9 addresses the coupled perturbative
dynamics, while Section~10 investigates
scalar-induced semiclassical corrections.
Section~11 presents applications to selected
teleparallel geometries.
Section~12 discusses the physical implications,
limitations and future directions.
The appendices provide complementary
algebraic, variational and spectral calculations.

\section{Covariant teleparallel backgrounds}
\label{sec:teleparallel_backgrounds}

\subsection{Geometrical structure and irreducible torsion}

Let $(M,h^a,\omega^a{}_b)$ be an oriented and
time-oriented spacetime equipped with an invertible
coframe $h^a=h^a{}_\mu dx^\mu$, its inverse
$e_a{}^\mu$, and a flat Lorentz connection
$\omega_{ab}=-\omega_{ba}$. We adopt
\begin{equation}
	g=\eta_{ab}h^a\otimes h^b,
	\qquad
	\eta_{ab}=\operatorname{diag}(-1,1,1,1),
	\qquad h=\sqrt{-g}.
\end{equation}
The torsion and curvature two-forms are
\begin{align}
	T^a&=dh^a+\omega^a{}_b\wedge h^b,
	\\
	R^a{}_b&=d\omega^a{}_b
	+\omega^a{}_c\wedge\omega^c{}_b=0.
\end{align}
The associated affine connection is
\begin{equation}
	\Gamma^\rho{}_{\mu\nu}
	=
	e_a{}^\rho
	\left(
	\partial_\mu h^a{}_\nu
	+\omega^a{}_{b\mu}h^b{}_\nu
	\right),
	\qquad
	T^\rho{}_{\mu\nu}
	=2\Gamma^\rho{}_{[\mu\nu]}.
\end{equation}
The derivative index is the first lower index
of $\Gamma$.

Simultaneous local Lorentz transformations,
\begin{equation}
	h\mapsto\Lambda h,
	\qquad
	\omega\mapsto
	\Lambda\omega\Lambda^{-1}
	+\Lambda d\Lambda^{-1},
\end{equation}
preserve the metric and spacetime torsion tensor.
Flatness implies locally $\omega=\Lambda^{-1}d\Lambda$,
without excluding global holonomy
\cite{HS,Aldrovandi,Maluf,Krssak,BahamondeReview}.
The Bianchi identities reduce to $DT^a=0$ and
$DR^a{}_b=0$ on the flat sector.

Writing $\Gamma=\mathring{\Gamma}+K$ and
$v_\mu=T^\nu{}_{\nu\mu}$, the contorsion satisfies
\begin{align}
	K_{\rho\mu\nu}
	&=
	\frac12
	(T_{\rho\mu\nu}+T_{\mu\rho\nu}+T_{\nu\rho\mu}),
	\\
	K^\nu{}_{\nu\mu}&=v_\mu,
	\qquad K^\nu{}_{\mu\nu}=0,
	\qquad g^{\mu\nu}K^\rho{}_{\mu\nu}=-v^\rho.
\end{align}
Consequently, for any vector field $J^\mu$,
\begin{equation}
	\boxed{
		\frac1h\partial_\mu(hJ^\mu)
		=
		\nabla^{\mathrm{TP}}_\mu J^\mu-v_\mu J^\mu
		=
		\mathring{\nabla}_\mu J^\mu.
	}
	\label{eq:teleparallel_divergence}
\end{equation}
This identity determines the integration-by-parts
prescription with respect to the metric volume
$\epsilon=h\,d^4x$.

The axial and tensorial irreducible components are
\begin{align}
	a^\mu&=\frac16\epsilon^{\mu\nu\rho\sigma}
	T_{\nu\rho\sigma},
	\\
	t_{abc}
	&=
	\frac12(T_{abc}+T_{bac})
	+\frac16(\eta_{ca}v_b+\eta_{cb}v_a)
	-\frac13\eta_{ab}v_c.
\end{align}
Their inverse decomposition is
\begin{equation}
	T_{abc}
	=
	\frac23(t_{abc}-t_{acb})
	+\frac13(\eta_{ab}v_c-\eta_{ac}v_b)
	+\epsilon_{abcd}a^d.
	\label{eq:irreducible_torsion_decomposition}
\end{equation}

Introducing
\begin{equation}
	I_v=v_av^a,\qquad
	I_a=a_aa^a,\qquad
	I_t=t_{abc}t^{abc},
\end{equation}
the TEGR torsion scalar and boundary invariant are
\begin{equation}
	T=\frac23I_t+\frac32I_a-\frac23I_v,
	\qquad
	B=2\mathring{\nabla}_\mu v^\mu.
	\label{eq:torsion_scalar_boundary}
\end{equation}
Before imposing flatness,
\begin{equation}
	\mathring R=R(\Gamma)-T+B,
\end{equation}
so that
\begin{equation}
	\boxed{\mathring R=-T+B}
	\label{eq:curvature_torsion_identity}
\end{equation}
on the teleparallel sector.

The irreducible projectors have respective ranks
$4$, $4$ and $16$. Their explicit algebra and
quadratic contractions are collected in Appendix~A.

The parity-even quadratic NGR action is
\begin{equation}
	S_{\mathrm{NGR}}
	=
	-\frac1{2\kappa}
	\int_M\epsilon\sum_{I=v,a,t}c_I I_I,
\end{equation}
with the TEGR point
\begin{equation}
	(c_v,c_a,c_t)
	=
	\left(-\frac23,\frac32,\frac23\right)
\end{equation}
\cite{HS,Maluf,BahamondeBoehmerKrsak2017,
	HohmannPfeifer2021Axion}.

For a scalar-dependent function $f(\varphi)$,
Eq.~\eqref{eq:teleparallel_divergence} gives
\begin{equation}
	fB
	=
	\frac2h\partial_\mu(hfv^\mu)
	-2f'v^\mu\partial_\mu\varphi.
	\label{eq:boundary_coupling_identity}
\end{equation}
This relation will be used in Section~4.

\subsection{Relative teleparallel geometry and affine symmetries}

The metric does not uniquely determine the
teleparallel affine structure
\cite{ColeyVanDenHoogenMcNutt2020,
	McNuttColeyVanDenHoogen2021,ColeySym,McNuttSym,
	McNuttColeyVanDenHoogen2024RC}.

For a metric-preserving deformation, write
\begin{equation}
	\delta h^a=\chi^a{}_b h^b,
	\qquad
	\chi_{ab}=-\chi_{ba},
	\qquad
	\Xi^a{}_b=\delta\omega^a{}_b+D\chi^a{}_b.
\end{equation}
The relative torsion variation is
\begin{align}
	\delta T^a
	&=\chi^a{}_bT^b+\Xi^a{}_b\wedge h^b,
	\\
	\delta T^\rho{}_{\mu\nu}
	&=2e_a{}^\rho\Xi^a{}_{b[\mu}h^b{}_{\nu]}.
	\label{eq:relative_torsion_variation}
\end{align}
Preservation of flatness requires $D\Xi=0$,
whereas a pure simultaneous Lorentz gauge
transformation satisfies $\Xi=0$.

Locally, $\Xi=D\zeta$ on a contractible flat
patch. Global flat-connection moduli need not
be covariantly exact.

The corresponding trace and boundary variations are
\begin{equation}
	\delta v_\mu=e_a{}^\nu h^b{}_\mu\Xi^a{}_{b\nu},
	\qquad
	\delta B=2\mathring{\nabla}_\mu\delta v^\mu
	=\delta T.
	\label{eq:relative_boundary_variation}
\end{equation}

An infinitesimal affine symmetry generated by $X$
satisfies
\begin{equation}
	\mathcal L_Xh^a=\Lambda_X{}^a{}_bh^b,
	\qquad
	\mathcal L_X\omega^a{}_b=-D\Lambda_X{}^a{}_b.
\end{equation}
It preserves both the metric and spacetime torsion,
and hence all irreducible torsion invariants.
This condition is stronger than metric Killing
symmetry and provides a sufficient criterion for
scalar-operator symmetry reduction
\cite{ColeySym,McNuttSym,
	ColeyLandryVanDenHoogenMcNutt2023,
	ColeyLandryVanDenHoogenMcNutt2024}.

Throughout this work, prescribed teleparallel
geometries are distinguished from on-shell
solutions of a specified gravitational theory.

\subsection{Inequivalent flat-metric teleparallel realizations}

Consider the Cartesian Minkowski coframe
\begin{equation}
	(h^0,h^1,h^2,h^3)=(dt,dx,dy,dz).
\end{equation}
Besides the torsion-free realization, introduce
the flat boost and rotation connections
\begin{align}
	\omega^0{}_1=\omega^1{}_0&=b(t)\,dt,
	&&\text{(boost)},
	\\
	\omega^1{}_2=-\omega^2{}_1&=c(t)\,dt,
	&&\text{(rotation)},
\end{align}
with all remaining components vanishing.

The nonzero torsion two-forms are respectively
\begin{align}
	T^0&=b(t)h^0\wedge h^1,
	\\
	T^1&=c(t)h^0\wedge h^2,
	\qquad
	T^2=-c(t)h^0\wedge h^1.
\end{align}
Their invariants are summarized by
\begin{equation}
	\begin{array}{c|ccc|c}
		\text{Realization}&I_v&I_a&I_t&T=B=\mathring R\\
		\hline
		\text{Boost}&b^2&0&b^2&0\\
		\text{Rotation}&0&4c^2/9&-c^2&0
	\end{array}
	\label{eq:Minkowski_torsion_invariants}
\end{equation}

For the nonminimal scalar potential introduced
in Section~3, these realizations yield
\begin{equation}
	U_{\mathrm{boost}}=g_{\mathrm{boost}}b^2(t),
	\qquad
	U_{\mathrm{rot}}=g_{\mathrm{rot}}c^2(t),
\end{equation}
where
\begin{equation}
	\boxed{
		g_{\mathrm{boost}}=\xi_v+\xi_t,
		\qquad
		g_{\mathrm{rot}}=\frac49\xi_a-\xi_t.
	}
	\label{eq:Minkowski_effective_couplings}
\end{equation}
We also denote $g_T=g_{\mathrm{boost}}$.

Neither realization is related to the torsion-free
Cartesian pair by a simultaneous Lorentz gauge
transformation. Thus vanishing metric curvature
and vanishing TEGR torsion scalar do not imply
vanishing scalar--torsion interactions.

The profiles
\begin{equation}
	b(t)=\varepsilon b_0\,\operatorname{sech}(t/\tau),
	\qquad
	c(t)=\varepsilon c_0\,\operatorname{sech}(t/\tau)
\end{equation}
provide the exactly solvable particle-production
examples of Section~8 and Appendix~C.

\section{Bosonic fields and the Klein--Gordon operator}
\label{sec:bosonic_fields}

\subsection{Scalar representation and formal self-adjointness}

Scalar fields carry the trivial Lorentz representation,
in contrast with the spinorial fields considered
in Ref.~\cite{LandryDirac}. Their first frame derivative
is $D_a\varphi=e_a{}^\mu\partial_\mu\varphi$, while
the second derivative acts on a frame covector:
\begin{equation}
	D_aD_b\varphi
	=
	e_a{}^\mu
	\left(
	\partial_\mu D_b\varphi
	-\omega^c{}_{b\mu}D_c\varphi
	\right).
\end{equation}
Consequently, the antisymmetric part of the
covariant Hessian satisfies
\begin{equation}
	2D_{[a}D_{b]}\phi
	=
	-T^{c}{}_{ab}D_c\phi.
\end{equation}
Here the antisymmetrization refers to the covariant
Hessian, including the Lorentz connection acting on
the frame index of the first derivative, rather than
to the ordinary commutator of directional
derivatives in an anholonomic frame.

Using the contorsion contraction of Section~2,
the affine wave operator becomes
\begin{equation}
	\Box_{\mathrm{TP}}\varphi
	=
	\mathring{\Box}\varphi+v^\mu\partial_\mu\varphi.
	\label{eq:teleparallel_scalar_wave_operator}
\end{equation}

The minimally coupled scalar action,
\begin{equation}
	S_0=-\frac12\int_M\epsilon
	\left[(\partial\varphi)^2+m^2\varphi^2\right],
\end{equation}
therefore yields
\begin{equation}
	P_0\varphi
	=
	(\Box_{\mathrm{TP}}-v^\mu\partial_\mu-m^2)\varphi
	=
	(\mathring{\Box}-m^2)\varphi=0.
\end{equation}

\paragraph{Formal self-adjointness.}

Consider the operator family
\begin{equation}
	P_\gamma
	=
	\Box_{\mathrm{TP}}+\gamma v^\mu\partial_\mu-M^2,
	\qquad \gamma\in\mathbb R,
\end{equation}
with smooth real $M^2$.
Integration by parts with respect to $\epsilon$ gives
\begin{align}
	(v^\mu\partial_\mu)^\dagger
	&=-v^\mu\partial_\mu-\frac12B,
	\\
	\Box_{\mathrm{TP}}^\dagger
	&=\Box_{\mathrm{TP}}-2v^\mu\partial_\mu-\frac12B.
\end{align}
Hence
\begin{equation}
	P_\gamma-P_\gamma^\dagger
	=
	(1+\gamma)
	\left(2v^\mu\partial_\mu+\frac12B\right).
\end{equation}
Formal self-adjointness on every smooth
teleparallel background therefore uniquely selects
\begin{equation}
	\boxed{\gamma=-1.}
\end{equation}
On backgrounds with $v^\mu=0$, the parameter is
immaterial.

The variational and self-adjointness prescriptions
thus select the same metric Klein--Gordon operator,
consistently with the standard normally hyperbolic
formulation \cite{WaldQ,Fulling,BGP,Bar}.

\subsection{Nonminimal torsion couplings and conformal covariance}

Motivated by scalar--torsion theories
\cite{Geng,BW,BBW,HJU,H1,H2,H3,Flathmann,
	HohmannPfeifer2021Axion}, consider
\begin{equation}
	S_\varphi
	=
	-\frac12\int_M\epsilon
	\left[(\partial\varphi)^2+M^2\varphi^2\right],
	\qquad M^2=m^2+U,
	\label{eq:nonminimal_scalar_action}
\end{equation}
where
\begin{equation}
	U=\xi_vI_v+\xi_aI_a+\xi_tI_t+\xi_BB.
	\label{eq:nonminimal_torsion_potential}
\end{equation}
The field equation is
\begin{equation}
	\boxed{
		P\varphi
		=
		(\mathring{\Box}-M^2)\varphi
		=
		(\Box_{\mathrm{TP}}-v^\mu\partial_\mu-M^2)
		\varphi=0.
	}
	\label{eq:nonminimal_KG_operator}
\end{equation}

For constant $\zeta$, the derivative interaction
$\zeta v^\mu\varphi\partial_\mu\varphi$ is equivalent
to $-\zeta B\varphi^2/4$ modulo a divergence and
introduces no independent quadratic coupling.

Using Eq.~\eqref{eq:curvature_torsion_identity},
define
\begin{equation}
	\zeta_v=\xi_v-\frac23\xi_B,\qquad
	\zeta_a=\xi_a+\frac32\xi_B,\qquad
	\zeta_t=\xi_t+\frac23\xi_B.
\end{equation}
Then
\begin{equation}
	U=\xi_B\mathring R+\sum_{I=v,a,t}\zeta_I I_I.
	\label{eq:relative_torsion_potential}
\end{equation}
The curvature-equivalent line is
\begin{equation}
	\boxed{
		(\xi_v,\xi_a,\xi_t,\xi_B)
		=
		\left(\frac23\xi,-\frac32\xi,-\frac23\xi,\xi\right),
	}
	\label{eq:curvature_equivalent_couplings}
\end{equation}
for which $U=\xi\mathring R$.

Under the conformal transformation
$\widetilde h^a=\Omega h^a$,
$\widetilde\omega^a{}_b=\omega^a{}_b$,
with $\sigma=\ln\Omega$, the invariants transform as
\begin{align}
	\widetilde v_\mu
	&=v_\mu-3\partial_\mu\sigma,
	\\
	\widetilde I_v
	&=\Omega^{-2}
	[I_v-6v^\mu\partial_\mu\sigma+9(\partial\sigma)^2],
	\\
	\widetilde I_a&=\Omega^{-2}I_a,
	\qquad
	\widetilde I_t=\Omega^{-2}I_t,
	\\
	\widetilde T
	&=\Omega^{-2}
	[T+4v^\mu\partial_\mu\sigma-6(\partial\sigma)^2],
	\\
	\widetilde B
	&=\Omega^{-2}
	[B+4v^\mu\partial_\mu\sigma
	-6\mathring{\Box}\sigma-12(\partial\sigma)^2].
	\label{eq:conformal_torsion_transformations}
\end{align}
These relations reproduce the standard curvature
transformation and agree with the scalar--torsion
conformal framework \cite{H1,H3,H2024}.

For $m=0$, the two-parameter operator family
\begin{equation}
	P_{\mathrm{conf}}
	=
	\mathring{\Box}-\frac16\mathring R
	-\alpha I_a-\beta I_t
\end{equation}
satisfies
\begin{equation}
	\widetilde P_{\mathrm{conf}}(\Omega^{-1}\varphi)
	=
	\Omega^{-3}P_{\mathrm{conf}}\varphi.
\end{equation}
Its couplings are
\begin{equation}
	(\xi_v,\xi_a,\xi_t,\xi_B)
	=
	\left(
	\frac19,-\frac14+\alpha,-\frac19+\beta,\frac16
	\right).
	\label{eq:conformal_scalar_couplings}
\end{equation}
Classical conformal covariance therefore does not
require scalar insensitivity to torsion.
The corresponding quantum anomaly is discussed
in Section~10 \cite{WaldQ,ParkerToms,HollandsWald}.

\subsection{Analytical extensions and characteristic geometry}

The principal symbol of
Eq.~\eqref{eq:nonminimal_KG_operator} is
\begin{equation}
	\sigma_P(x,\zeta)=g^{\mu\nu}\zeta_\mu\zeta_\nu.
\end{equation}
Thus potential couplings preserve the metric
characteristic cone. Standard existence and
uniqueness results apply on globally hyperbolic
spacetimes \cite{BGP,Bar,BeniniDappiaggiHack2013}.

For a positive smooth weight $\rho$, the
corresponding symmetric operator in the measure
$\rho\epsilon$ is
\begin{equation}
	P_\rho
	=
	\frac1{\rho h}\partial_\mu
	(\rho h g^{\mu\nu}\partial_\nu)-M^2.
\end{equation}
The uncorrected affine operator
$\Box_{\mathrm{TP}}-M^2$ is symmetric in this
measure precisely when $v=d\ln\rho$.

Writing $f_\rho=\ln\rho$, conjugation gives
\begin{equation}
	\rho^{1/2}P_\rho\rho^{-1/2}
	=
	\mathring{\Box}-M^2
	-\frac12\mathring{\Box}f_\rho
	-\frac14(\partial f_\rho)^2.
\end{equation}

For a Hermitian scalar multiplet with compatible
internal connection $D_\mu$, the generalization is
\begin{equation}
	P_D=\frac1hD_\mu(hg^{\mu\nu}D_\nu)-\mathcal M^2,
\end{equation}
where $\mathcal M^2$ is a Hermitian endomorphism.
For a scalar multiplet carrying an internal gauge
representation, the antisymmetric covariant Hessian
satisfies
\begin{equation}
	2D_{[a}D_{b]}\Psi
	=
	\mathcal{F}_{ab}\Psi
	-
	T^{c}{}_{ab}D_c\Psi,
\end{equation}
where $\mathcal{F}_{ab}$ denotes the curvature of
the internal gauge connection. The Lorentz spin
connection acts on the frame index of the first
covariant derivative, whereas the internal
connection acts on the multiplet itself.

More general derivative couplings may introduce
a symmetric Lorentzian principal tensor $G^{\mu\nu}$:
\begin{equation}
	P_G=\frac1h\partial_\mu
	(hG^{\mu\nu}\partial_\nu)-M^2.
	\label{eq:effective_principal_operator}
\end{equation}
Define
\begin{equation}
	\widetilde g_{\mu\nu}=(G^{-1})_{\mu\nu},
	\qquad
	\rho=\frac{h}{\sqrt{-\widetilde g}}.
\end{equation}
The transformation $\widetilde\varphi=\rho^{1/2}\varphi$
then yields
\begin{equation}
	\rho^{1/2}P_G\rho^{-1/2}
	=
	\widetilde\Box-\widetilde M^2,
\end{equation}
where
\begin{equation}
	\widetilde M^2
	=
	M^2+\frac12\widetilde\Box\ln\rho
	+\frac14G^{\mu\nu}
	\partial_\mu\ln\rho\,\partial_\nu\ln\rho.
\end{equation}

The Lorentzian signature of $G^{\mu\nu}$ determines
the local characteristic cone, whereas global
hyperbolicity of the effective metric
$\widetilde g_{\mu\nu}$ provides the appropriate
global setting for the Cauchy problem and the
construction of causal propagators. Neither
condition alone establishes Hamiltonian positivity
or the stability of the fully coupled
scalar--torsion system.

\subsection{Scalar-field equivalence and nonlinear torsion sensitivity}

Consider two teleparallel pairs inducing the
same metric, with identical scalar coupling
constants and mass. Their scalar operators satisfy
\begin{equation}
	\boxed{
		P_1=P_2
		\quad\Longleftrightarrow\quad
		\sum_{I=v,a,t}
		\zeta_I(I_I^{(2)}-I_I^{(1)})=0.
	}
	\label{eq:scalar_operator_equivalence}
\end{equation}
Scalar-field equivalence is therefore weaker than
equivalence of the complete teleparallel geometries
\cite{ColeyVanDenHoogenMcNutt2020,
	McNuttColeyVanDenHoogen2021,
	McNuttColeyVanDenHoogen2024RC}.

For a smooth fixed-metric deformation, write the
irreducible components collectively as
\begin{equation}
	X_I(\varepsilon)
	=
	\overline X_I+\varepsilon X_{I1}
	+\frac{\varepsilon^2}{2}X_{I2}
	+O(\varepsilon^3),
	\qquad
	I_I=\langle X_I,X_I\rangle_I.
\end{equation}
Their first two potential variations are
\begin{align}
	\delta U
	&=
	2\sum_I\zeta_I
	\langle\overline X_I,X_{I1}\rangle_I,
	\\
	\delta^2U
	&=
	2\sum_I\zeta_I
	\left[
	\langle X_{I1},X_{I1}\rangle_I
	+\langle\overline X_I,X_{I2}\rangle_I
	\right].
	\label{eq:second_order_torsion_response}
\end{align}
In particular, on a torsion-free background,
\begin{equation}
	\delta U=0,
	\qquad
	U_\varepsilon-U_0
	=
	\varepsilon^2\sum_I\zeta_I
	\langle X_{I1},X_{I1}\rangle_I
	+O(\varepsilon^3).
\end{equation}
This explains the quadratic onset of the
Minkowski potentials of Section~2.

\paragraph{Universal metric dependence.}

At a point, the first derivatives of a local
Lorentz matrix defining a flat connection
$\omega=\Lambda^{-1}d\Lambda$ can be prescribed
arbitrarily in the Lorentz algebra.
The invertible contorsion map consequently permits
arbitrary algebraic torsion values at that point
while preserving the metric and flatness.

The vectorial, axial and tensorial irreducible
sectors can therefore be varied independently.
Universal local insensitivity to relative
teleparallel geometry requires and is implied by
\begin{equation}
	\boxed{\zeta_v=\zeta_a=\zeta_t=0.}
\end{equation}
Thus Eq.~\eqref{eq:curvature_equivalent_couplings}
is the unique universally metric-dependent line
within the specified potential family.

This statement concerns unrestricted prescribed
teleparallel realizations. Restricted on-shell
families may exhibit additional equivalences.

Equality of scalar operators implies equality of
the corresponding abstract free-field algebras,
but not necessarily of the selected quantum states
\cite{WaldQ,BFV,FewsterVerch2012}.
The causal, algebraic and semiclassical responses
are developed in Sections~7, 8 and~10.

\section{General scalar--torsion actions}
\label{sec:scalar_torsion_actions}

\subsection{Quadratic scalar--torsion action}

We extend the fixed-background theory to a coupled
coframe--connection--scalar system through the
first-order action
\begin{equation}
	S[h,\omega,\varphi]
	=
	\int_M\epsilon\,\mathcal L,
\end{equation}
with
\begin{equation}
	\boxed{
		\mathcal L
		=
		-\frac12Z(\varphi)s_as^a
		-V(\varphi)
		-\frac12\sum_{I=v,a,t}C_I(\varphi)I_I
		+A(\varphi)v^as_a,
	}
	\label{eq:master_scalar_torsion_Lagrangian}
\end{equation}
where $s_a=D_a\varphi$.
This family generalizes the covariant scalar--torsion
framework \cite{Geng,BW,HJU,H1,H2,H3,H2024}.

By Eq.~\eqref{eq:boundary_coupling_identity},
the boundary interaction satisfies
\begin{equation}
	-\frac12C_B(\varphi)B
	\simeq C_B'(\varphi)v^as_a,
	\qquad A=C_B',
	\label{eq:boundary_derivative_equivalence}
\end{equation}
where $\simeq$ denotes equality modulo a divergence.

The NGR--Klein--Gordon specialization is
\begin{align}
	C_I(\varphi)&=\frac{c_I}{\kappa}+\xi_I\varphi^2,
	\\
	C_B(\varphi)&=\xi_B\varphi^2,
	\qquad A(\varphi)=2\xi_B\varphi,
	\\
	Z(\varphi)&=1,
	\qquad V(\varphi)=\frac12m^2\varphi^2.
	\label{eq:NGR_KG_specialization}
\end{align}
The coefficients $C_I$ already include the inverse
gravitational coupling.

This action includes minimally coupled TEGR and NGR,
independent quadratic scalar--torsion interactions,
and the metric-equivalent scalar--tensor sector.
General self-interactions may be included in $V$,
although the quantum construction of Section~8
concerns free fields or linearized fluctuations.

\subsection{Field transformations and invariant quantities}

Consider the regular field transformation
\begin{equation}
	\widetilde h^a=\Omega(\varphi)h^a,
	\qquad
	\widetilde\omega^a{}_b=\omega^a{}_b,
	\qquad
	\widetilde\varphi=f(\varphi),
\end{equation}
where $\Omega>0$, $f'\neq0$, and
$\beta=(\ln\Omega)'$.

Using the conformal transformations of Section~3,
the action retains its first-order functional form,
with coefficients
\begin{align}
	\widetilde C_I&=\Omega^{-2}C_I,
	&
	\widetilde V&=\Omega^{-4}V,
	\\
	\widetilde A
	&=
	\frac{\Omega^{-2}}{f'}(A-3C_v\beta),
	\\
	\widetilde Z
	&=
	\frac{\Omega^{-2}}{(f')^2}
	(Z+9C_v\beta^2-6A\beta).
	\label{eq:scalar_torsion_frame_transformations}
\end{align}
These expressions extend the scalar--torsion
frame transformations to independent irreducible
coefficients \cite{H1,H3,H2024}.

Define the mixed kinetic combination
\begin{equation}
	\boxed{\Delta=C_vZ-A^2.}
	\label{eq:mixed_kinetic_invariant}
\end{equation}
Its transformation law is
\begin{equation}
	\widetilde\Delta
	=
	\frac{\Omega^{-4}}{(f')^2}\Delta.
\end{equation}
Hence its sign and degeneracy locus are invariant
under regular field transformations.

On a branch with $C_v\neq0$, choosing
\begin{equation}
	\beta=\frac{A}{3C_v}
\end{equation}
eliminates the derivative mixing and gives
\begin{equation}
	\widetilde A=0,
	\qquad
	\widetilde Z
	=
	\frac{\Omega^{-2}\Delta}{C_v(f')^2}.
\end{equation}

The invariant combinations
\begin{equation}
	\frac{C_a}{C_v},
	\qquad
	\frac{C_t}{C_v},
	\qquad
	\frac{V}{C_v^2},
	\qquad
	\frac{\Delta}{C_v^2}d\varphi^2
\end{equation}
define a local invariant scalar coordinate
\begin{equation}
	\mathcal I_\varphi
	=
	\int^\varphi
	\frac{\sqrt{|\Delta(u)|}}{|C_v(u)|}\,du
\end{equation}
on nondegenerate branches.

Constant gravitational coefficients and
vanishing derivative mixing can be attained
simultaneously on a branch with nonzero $C_v$
if and only if
\begin{equation}
	A=\frac32C_v',
	\qquad
	\left(\frac{C_a}{C_v}\right)'=0,
	\qquad
	\left(\frac{C_t}{C_v}\right)'=0.
\end{equation}
These transformations need not extend regularly
through zeros of $C_v$ or $\Delta$.

\subsection{Metric-equivalent scalar--tensor sector}

Introduce the three combinations
\begin{equation}
	\boxed{
		\mathcal C_V=C_v+C_t,\qquad
		\mathcal C_R=9C_t-4C_a,\qquad
		\mathcal C_{\mathrm{mix}}=A-\frac32C_v'.
	}
	\label{eq:metric_equivalence_invariants}
\end{equation}
Under the preceding transformations,
\begin{equation}
	\widetilde{\mathcal C}_V=\Omega^{-2}\mathcal C_V,
	\qquad
	\widetilde{\mathcal C}_R=\Omega^{-2}\mathcal C_R,
	\qquad
	\widetilde{\mathcal C}_{\mathrm{mix}}
	=
	\frac{\Omega^{-2}}{f'}\mathcal C_{\mathrm{mix}}.
\end{equation}
Their simultaneous vanishing is therefore invariant.

The metric-equivalent sector is characterized by
\begin{equation}
	\mathcal C_V=\mathcal C_R
	=\mathcal C_{\mathrm{mix}}=0.
\end{equation}
Defining $F=-3\kappa C_v/2$, these conditions give
\begin{equation}
	C_v=-\frac{2F}{3\kappa},
	\qquad
	C_a=\frac{3F}{2\kappa},
	\qquad
	C_t=\frac{2F}{3\kappa},
	\qquad
	A=-\frac{F'}{\kappa}.
	\label{eq:metric_equivalent_coefficients}
\end{equation}
The torsion-dependent contribution satisfies
\begin{equation}
	-\frac{F}{2\kappa}T-\frac{F'}{\kappa}v^as_a
	\simeq\frac{F}{2\kappa}\mathring R
\end{equation}
on the flat sector.

Consequently, the action reduces to
\begin{equation}
	S_{\mathrm{ST}}
	=
	\int_M\epsilon
	\left[
	\frac{F(\varphi)}{2\kappa}\mathring R
	-\frac12Z(\varphi)(\partial\varphi)^2
	-V(\varphi)
	\right].
	\label{eq:metric_scalar_tensor_action}
\end{equation}

For $F>0$, the Einstein-frame transformation
$\widetilde h^a=\sqrt F\,h^a$ yields
\begin{equation}
	Z_E
	=
	\frac ZF+\frac{3}{2\kappa}
	\left(\frac{F'}F\right)^2,
	\qquad
	V_E=\frac{V}{F^2}.
\end{equation}
In particular,
\begin{equation}
	\boxed{
		\Delta=-\frac{2F^2}{3\kappa}Z_E.
	}
	\label{eq:Einstein_frame_kinetic_relation}
\end{equation}

The generalized Brans--Dicke family corresponds to
\begin{equation}
	F=\Phi,
	\qquad
	Z=\frac{\omega_{\mathrm{BD}}(\Phi)}{\kappa\Phi},
	\qquad
	V=\frac{V_{\mathrm{BD}}(\Phi)}{2\kappa}
\end{equation}
\cite{Brans,H3,YildirimColey}.

Eliminating the derivative mixing alone does not
establish metric equivalence: the two independent
irreducible torsion conditions must also hold.

\subsection{Nonlinear extensions and quadratic fluctuations}

The quadratic action belongs to the broader
first-order family
\begin{equation}
	\mathcal L
	=
	\mathcal F(\varphi,X,Y,I_v,I_a,I_t),
	\qquad
	X=-\frac12s_as^a,
	\qquad Y=v^as_a,
\end{equation}
generalizing the $L(T,X,Y,\varphi)$ framework
\cite{H2,H2024,Flathmann}.

Its scalar constitutive momentum and Hessian are
\begin{align}
	J^a
	&=-\mathcal F_Xs^a+\mathcal F_Yv^a,
	\\
	\frac{\partial J^a}{\partial s_b}
	&=
	-\mathcal F_X\eta^{ab}
	+\mathcal F_{XX}s^as^b
	-\mathcal F_{XY}(s^av^b+v^as^b)
	+\mathcal F_{YY}v^av^b.
\end{align}
At fixed teleparallel geometry, the principal
tensor of the scalar equation is determined by
this constitutive Hessian. In the fully coupled
system, however, the physical characteristic
structure also depends on the mixed
geometry--scalar principal blocks and on the
reduction of the gravitational constraints.
The scalar constitutive Hessian alone is therefore
insufficient to determine the complete set of
physical characteristic cones.

More general effective derivative couplings
may be represented by
\begin{equation}
	G^{\mu\nu}
	=
	g^{\mu\nu}
	+\frac1{M_*^2}
	\left(
	\alpha_1v^\mu v^\nu
	+\alpha_2a^\mu a^\nu
	+\alpha_3T^\mu{}_{\rho\sigma}T^{\nu\rho\sigma}
	\right),
\end{equation}
where $M_*$ is an effective interaction scale.
The corresponding characteristic geometry is
described in Section~3.

An additional nonlinear torsion contribution
$-F(T)/(2\kappa)$ can be represented locally on
a nondegenerate Legendre branch by
\begin{equation}
	\mathcal L_{\mathrm{aux}}
	=
	-\frac1{2\kappa}
	[\Theta T-W(\Theta)],
\end{equation}
where
\begin{equation}
	\Theta=F_T(\chi),
	\qquad
	W(\Theta)=\chi\Theta-F(\chi),
	\qquad F_{TT}(\chi)\neq0.
\end{equation}
The auxiliary variable $\Theta$ is not an
independent Klein--Gordon field
\cite{Krssak,BahamondeReview,
	BahamondeBoehmerKrsak2017}.

For a constant scalar background $\varphi_0$,
the scalar background equation requires
\begin{equation}
	V'_0+\frac12\sum_I C'_{I0}\overline I_I
	+\frac12A_0\overline B=0.
\end{equation}
At fixed geometry, the fluctuation
$\vartheta=\delta\varphi$ obeys
\begin{equation}
	(Z_0\mathring{\Box}-M_0^2)\vartheta=0,
\end{equation}
where
\begin{equation}
	M_0^2
	=
	V''_0+\frac12\sum_I C''_{I0}\overline I_I
	+\frac12A'_0\overline B.
\end{equation}
For $Z_0\neq0$, the normalized mass coefficient
is $M_0^2/Z_0$.

The conditions
\begin{equation}
	C'_{I0}=A_0=V'_0=0
\end{equation}
are sufficient for quadratic geometry--scalar
decoupling. They hold at $\varphi_0=0$ for the
NGR--Klein--Gordon specialization, recovering
the operator of Section~3.

General nonconstant backgrounds and coupled
fluctuations are considered in Section~9.

\section{Independent coframe and spin-connection variations}
\label{sec:independent_variations}

\subsection{Constitutive momenta and fundamental variations}

For the first-order Lagrangian
\eqref{eq:master_scalar_torsion_Lagrangian}, define
\begin{equation}
	Q_a{}^{bc}
	=
	\frac{\partial\mathcal L}{\partial T^a{}_{bc}},
	\qquad
	J^a=\frac{\partial\mathcal L}{\partial s_a},
\end{equation}
with $Q_a{}^{bc}=Q_a{}^{[bc]}$.

Using the irreducible decomposition of Section~2,
one obtains
\begin{align}
	Q_a{}^{bc}
	&=
	\delta_a^{[b}(-C_vv^{c]}+As^{c]})
	-\frac{C_a}{6}a_d\epsilon^{debc}\eta_{ea}
	-C_t\eta_{ad}t^{d[bc]},
	\label{eq:constitutive_torsion_momentum}
	\\
	J^a&=-Zs^a+Av^a.
	\label{eq:constitutive_scalar_momentum}
\end{align}

Introduce the independent variations
\begin{equation}
	u^a{}_b=e_b{}^\mu\delta h^a{}_\mu,
	\qquad
	w^a{}_{b\mu}=\delta\omega^a{}_{b\mu},
	\qquad
	\vartheta=\delta\varphi.
\end{equation}
Since
\begin{equation}
	\delta h=hu^a{}_a,
	\qquad
	\delta e_a{}^\mu=-u^b{}_ae_b{}^\mu,
\end{equation}
the fundamental variations are
\begin{align}
	\delta T^a{}_{bc}
	&=
	2e_b{}^\mu e_c{}^\nu D_{[\mu}\delta h^a{}_{\nu]}
	+2w^a{}_{d[b}\delta^d{}_{c]}
	-2u^d{}_{[b}T^a{}_{|d|c]},
	\label{eq:fundamental_torsion_variation}
	\\
	\delta s_a
	&=
	e_a{}^\mu\partial_\mu\vartheta-u^b{}_as_b.
	\label{eq:fundamental_scalar_variation}
\end{align}
These expressions include the inverse-coframe
variations and do not assume a fixed metric.

The boundary invariant satisfies
\begin{equation}
	\delta(hB)
	=
	2\partial_\mu(v^\mu\delta h+h\delta v^\mu),
\end{equation}
where
\begin{equation}
	\delta v^\mu
	=
	\delta e_a{}^\mu v^a
	+e_a{}^\mu\eta^{ab}\delta T^c{}_{cb}.
\end{equation}
Its contribution is already incorporated in the
first-order representative through $A=C_B'$.

\subsection{Coupled field equations and boundary potential}

The first variation takes the form
\begin{equation}
	\delta S
	=
	\int_M d^4x
	\left[
	h\left(
	\mathcal E_a{}^\mu\delta h^a{}_\mu
	+\mathcal S_{ab}{}^\mu w^{ab}{}_\mu
	+\mathcal E_\varphi\vartheta
	\right)
	+\partial_\mu\Theta^\mu
	\right].
\end{equation}
Substitution of the fundamental variations yields
\begin{align}
	\boxed{
		\begin{aligned}
			\mathcal E_a{}^\nu
			&=
			e_a{}^\nu\mathcal L
			-e_b{}^\nu J^bs_a
			-2e_b{}^\nu Q_d{}^{bc}T^d{}_{ac}
			-\frac2hD_\mu
			(hQ_a{}^{bc}e_b{}^\mu e_c{}^\nu).
		\end{aligned}
	}
	\label{eq:master_coframe_equation}
\end{align}
The connection and scalar Euler derivatives are
\begin{align}
	\mathcal S_{ab}{}^\mu
	&=2Q_{[a}{}^{cd}e_c{}^\mu\eta_{b]d},
	\label{eq:master_connection_source}
	\\
	\mathcal E_\varphi
	&=
	\mathcal L_{,\varphi}
	-\frac1h\partial_\mu(hJ^ae_a{}^\mu).
\end{align}
In the absence of additional matter,
$\mathcal E_a{}^\mu=0$.

The boundary potential density is
\begin{equation}
	\boxed{
		\Theta^\mu
		=
		h\left(
		2Q_a{}^{bc}e_b{}^\mu e_c{}^\nu\delta h^a{}_\nu
		+J^ae_a{}^\mu\delta\varphi
		\right).
	}
	\label{eq:master_boundary_potential}
\end{equation}
It determines the canonical momenta and
presymplectic current of Sections~6 and~7.

Using Eq.~\eqref{eq:teleparallel_divergence},
the scalar equation reduces to
\begin{equation}
	\boxed{
		Z\mathring{\Box}\varphi
		+\frac12Z's_as^a
		-V'
		-\frac12\sum_I C_I'I_I
		-\frac12AB=0.
	}
	\label{eq:master_scalar_equation}
\end{equation}
The terms proportional to $A'v^as_a$ cancel
between the explicit scalar derivative and
the divergence of $J^a$.

For the NGR--Klein--Gordon specialization,
this equation immediately recovers
Eq.~\eqref{eq:nonminimal_KG_operator}.

Minimally coupled scalar matter contributes no
direct torsion constitutive momentum and has the
standard metric stress tensor
\begin{equation}
	T_{\mu\nu}^{(\varphi)}
	=
	\partial_\mu\varphi\partial_\nu\varphi
	-\frac12g_{\mu\nu}
	[(\partial\varphi)^2+m^2\varphi^2].
\end{equation}
Its direct independent connection source
therefore vanishes.

\subsection{Flat-connection equations and Noether identities}

Flatness-preserving connection variations are
locally of the form
\begin{equation}
	w^{ab}{}_\mu=D_\mu\chi^{ab},
	\qquad \chi^{ab}=-\chi^{ba}.
\end{equation}
Integration by parts yields the restricted
connection equation
\begin{equation}
	\boxed{D_\mu(h\mathcal S_{ab}{}^\mu)=0,}
	\label{eq:restricted_connection_equation}
\end{equation}
with boundary density
\begin{equation}
	\Theta^\mu_{\mathrm{res}}
	=
	\Theta^\mu+h\mathcal S_{ab}{}^\mu\chi^{ab}.
\end{equation}
Thus flatness does not imply the algebraic
condition $\mathcal S_{ab}{}^\mu=0$.

Alternatively, introduce the multiplier action
\begin{equation}
	S_\lambda=\int_M\lambda_{ab}\wedge R^{ab},
\end{equation}
where $\lambda_{ab}$ is a Lorentz-valued two-form.
Define the source three-form $\mathcal J_{ab}$ by
\begin{equation}
	w^{ab}\wedge\mathcal J_{ab}
	=
	h\mathcal S_{ab}{}^\mu w^{ab}{}_\mu\,d^4x.
\end{equation}
Independent variations give
\begin{equation}
	R^{ab}=0,
	\qquad
	D\lambda_{ab}+\mathcal J_{ab}=0,
	\label{eq:multiplier_connection_equations}
\end{equation}
and the boundary potential
\begin{equation}
	\Theta_\lambda=\lambda_{ab}\wedge\delta\omega^{ab}.
\end{equation}

Applying $D$ to the multiplier equation recovers
$D\mathcal J_{ab}=0$ on the flat sector.
Conversely, local solvability follows from the
flat covariant Poincar\'e lemma.
Global equivalence requires control of holonomy,
cohomology and boundary conditions.

The multiplier symmetry
$\lambda_{ab}\mapsto\lambda_{ab}+D\zeta_{ab}$
and its on-shell reducibility are discussed
in Appendix~B.

Under infinitesimal Lorentz transformations,
\begin{equation}
	\delta_\epsilon h^a=\epsilon^a{}_bh^b,
	\qquad
	\delta_\epsilon\omega^{ab}=-D\epsilon^{ab},
	\qquad
	\delta_\epsilon\varphi=0,
\end{equation}
invariance implies the off-shell identity
\begin{equation}
	\boxed{
		h\mathcal E_{[a}{}^\mu h_{b]\mu}
		+D_\mu(h\mathcal S_{ab}{}^\mu)=0.
	}
	\label{eq:Lorentz_Noether_identity}
\end{equation}
The restricted connection equation is consequently
related to the antisymmetric coframe equation
\cite{HJU,H1,H2,H3}.

Covariant diffeomorphism invariance similarly gives
\begin{equation}
	\frac1hD_\mu(h\mathcal E_a{}^\mu)
	=
	\mathcal E_b{}^\mu T^b{}_{a\mu}
	+\mathcal S_{bc}{}^\mu R^{bc}{}_{a\mu}
	+\mathcal E_\varphi s_a,
	\label{eq:diffeomorphism_Noether_identity}
\end{equation}
where the curvature term vanishes on the
teleparallel sector. The identity above follows from covariant
diffeomorphism invariance before imposing the
flatness constraint. Its restriction to the
teleparallel sector is obtained by setting
$R^{ab}{}_{\mu\nu}=0$. Thus, on the flat sector,
\begin{equation}
	\frac{1}{h}D_\mu(h\mathcal{E}_a{}^\mu)
	=
	\mathcal{E}_b{}^\mu T^b{}_{a\mu}
	+
	\mathcal{E}_\phi s_a .
\end{equation}
This identity does not require the coframe or
scalar field equations to hold. In the
curvature-multiplier formulation, the complete
Noether identities additionally include the
multiplier Euler derivative.

The vectorial and derivative contributions to
the connection source are
\begin{equation}
	\mathcal S_{ab}{}^\mu\big|_{v,Y}
	=
	e_{[a}{}^\mu(-C_vv_{b]}+As_{b]}).
\end{equation}
In particular, the quadratic boundary interaction
contributes
\begin{equation}
	\mathcal S_{ab}{}^\mu\big|_B
	=
	\xi_B e_{[a}{}^\mu D_{b]}(\varphi^2).
\end{equation}
The connection equation constrains the sum of all
constitutive contributions.

For a prescribed external scalar potential $U$,
define the Klein--Gordon stress tensor
\begin{equation}
	T_{\mu\nu}^{(\phi,\mathrm{ext})}
	=
	\partial_\mu\phi\,\partial_\nu\phi
	-
	\frac{1}{2}g_{\mu\nu}
	\left[
	(\partial\phi)^2+(m^2+U)\phi^2
	\right].
\end{equation}
On solutions of the scalar field equation, it
satisfies
\begin{equation}
	\mathring{\nabla}_\mu
	T^{(\phi,\mathrm{ext})\mu}{}_\nu
	=
	-\frac{1}{2}\phi^2\partial_\nu U.
\end{equation}
This expression treats $U$ as an external
background function. When $U$ is constructed
from the coframe and spin connection, its
independent geometrical variations generate
additional contributions to the complete
coframe and connection sources. The resulting exchange with the teleparallel
geometry is governed by the coupled Lorentz
and diffeomorphism Noether identities derived above.

\subsection{Constitutive Hessians and linearization}

Let $\mathsf V$, $\mathsf A$ and $\mathsf T$
denote the linear extraction maps for the
vectorial, axial and tensorial torsion components.
Their adjoints use the corresponding internal
Lorentzian contractions (Appendix~A).

The constitutive torsion momentum is
\begin{equation}
	Q=
	\mathsf V^*(-C_vv+As)
	-C_a\mathsf A^*a-C_t\mathsf T^*t.
\end{equation}
At fixed scalar field, the constitutive Hessians are
\begin{align}
	\mathcal L_{TT}
	&=
	-C_v\mathsf V^*\mathsf V
	-C_a\mathsf A^*\mathsf A
	-C_t\mathsf T^*\mathsf T,
	\\
	\mathcal L_{Ts}&=A\mathsf V^*,
	\qquad
	\mathcal L_{sT}=A\mathsf V,
	\\
	\mathcal L_{ss}&=-Z\eta^{-1}.
	\label{eq:constitutive_Hessians}
\end{align}
The mixed derivatives are mutually adjoint.

The explicit coefficient derivatives are
\begin{align}
	Q_{,\varphi}
	&=
	\mathsf V^*(-C_v'v+A's)
	-C_a'\mathsf A^*a-C_t'\mathsf T^*t,
	\\
	J_{,\varphi}&=-Z's+A'v.
\end{align}
Hence the complete constitutive linearization is
\begin{equation}
	\boxed{
		\begin{aligned}
			\delta Q
			&=
			\mathcal L_{TT}\delta T
			+A\mathsf V^*\delta s
			+Q_{,\varphi}\delta\varphi,
			\\
			\delta J
			&=
			A\mathsf V\delta T
			-Z\eta^{-1}\delta s
			+J_{,\varphi}\delta\varphi.
		\end{aligned}
	}
	\label{eq:constitutive_linearization}
\end{equation}
Together with the fundamental variations,
these relations determine the kinetic matrix,
presymplectic current and coupled perturbations.

For the nonlinear first-order family of
Section~4, the master Euler derivatives remain
valid with constitutive momenta obtained by
the chain rule.

In particular, an additional contribution
$-F(T)/(2\kappa)$ modifies the torsion Hessian by
\begin{equation}
	\Delta\mathcal L_{TT}
	=
	-\frac1{2\kappa}
	\left[
	F_TT_{,TT}
	+F_{TT}T_{,T}\otimes T_{,T}
	\right],
	\label{eq:nonlinear_constitutive_Hessian}
\end{equation}
where the comma denotes differentiation with
respect to the full torsion tensor.
The second term is the rank-one correction
investigated in Section~6.

\subsection{Consistency of the metric-equivalent sector}

For the coefficients
\eqref{eq:metric_equivalent_coefficients},
the flat-sector action is equivalent to
\eqref{eq:metric_scalar_tensor_action}.
With an additional minimally coupled matter
action $S_m$, the corresponding equations are
\begin{align}
	F\mathring G_{\mu\nu}
	&=
	\kappa T_{\mu\nu}^{(m)}
	+\kappa Z
	\left(
	\partial_\mu\varphi\partial_\nu\varphi
	-\frac12g_{\mu\nu}s^2
	\right)
	-\kappa Vg_{\mu\nu}
	+\mathring{\nabla}_\mu\mathring{\nabla}_\nu F
	-g_{\mu\nu}\mathring{\Box}F,
	\\
	0
	&=
	Z\mathring{\Box}\varphi
	+\frac12Z's^2-V'
	+\frac{F'}{2\kappa}\mathring R.
\end{align}
The metric trace gives
\begin{equation}
	F\mathring R
	=
	-\kappa T_m+\kappa Zs^2
	+4\kappa V+3\mathring{\Box}F.
\end{equation}

For $F\neq0$, eliminating $\mathring R$ yields
\begin{align}
	0
	&=
	\left(Z+\frac{3F'^2}{2\kappa F}\right)
	\mathring{\Box}\varphi
	+
	\left(
	\frac{Z'}2+\frac{F'Z}{2F}
	+\frac{3F'F''}{2\kappa F}
	\right)s^2
	-V'+\frac{2F'V}{F}-\frac{F'T_m}{2F}.
	\label{eq:trace_reduced_scalar_equation}
\end{align}
The effective scalar kinetic coefficient is
\begin{equation}
	\boxed{
		Z_{\mathrm{eff}}
		=
		Z+\frac{3F'^2}{2\kappa F}
		=
		-\frac{3\kappa}{2F}\Delta.
	}
	\label{eq:trace_reduced_kinetic_coefficient}
\end{equation}
For $F>0$, this equals $FZ_E$.
The variational degeneracy thus agrees with
the conformal and canonical criteria.

In the generalized Brans--Dicke specialization,
Eq.~\eqref{eq:trace_reduced_scalar_equation}
reduces to
\begin{equation}
	\boxed{
		\begin{aligned}
			(3+2\omega_{\mathrm{BD}})
			\mathring{\Box}\Phi
			&=
			\kappa T_m
			-\omega_{\mathrm{BD}}'(\partial\Phi)^2
			+\Phi V_{\mathrm{BD}}'-2V_{\mathrm{BD}}.
		\end{aligned}
	}
	\label{eq:generalized_Brans_Dicke_equation}
\end{equation}
This provides an independent consistency check
against the curvature-based scalar--tensor
formulation \cite{Brans,H3,YildirimColey}.

In the metric-equivalent sector, the restricted
connection equation is identically satisfied
for compactly supported flatness-preserving
variations, since the bulk action depends only
on the metric and scalar field.

Before imposing flatness, the additional term
$R(\Gamma)$ in the curvature decomposition
must be retained. In the multiplier formulation,
its contribution can be absorbed into a
corresponding redefinition of the curvature
multiplier.

The canonical implications of the mixed
degeneracy are developed in Section~6.

\section{Canonical formulation and kinetic degeneracies}
\label{sec:canonical_formulation}

We distinguish the canonical quantization of scalar fields
on prescribed teleparallel backgrounds from the constrained
Hamiltonian dynamics of the coupled coframe--connection--scalar
system. The former has the standard Klein--Gordon Legendre
structure, whereas the latter exhibits theory-dependent
kinetic degeneracies.

\subsection{Fixed-background scalar Hamiltonian}
\label{subsec:fixed_background_Hamiltonian}

Consider the ADM decomposition
\begin{equation}
	ds^2=-N^2dt^2
	+q_{ij}(dx^i+N^idt)(dx^j+N^jdt),
	\qquad h=N\sqrt q.
\end{equation}
For the scalar action of Section~3, with $M^2=m^2+U$,
the canonical momentum and Hamiltonian density are
\begin{align}
	\pi
	&=
	\frac{\sqrt q}{N}
	(\dot\varphi-N^i\partial_i\varphi),
	\\
	\mathcal H_\varphi
	&=
	N\left[
	\frac{\pi^2}{2\sqrt q}
	+\frac{\sqrt q}{2}
	\left(
	q^{ij}\partial_i\varphi\partial_j\varphi
	+M^2\varphi^2
	\right)
	\right]
	+N^i\pi\partial_i\varphi.
	\label{eq:scalar_ADM_Hamiltonian}
\end{align}
The velocity Hessian $\sqrt q/N$ is nondegenerate
for a regular positive lapse.

The canonical bracket
\begin{equation}
	\{\varphi(x),\pi(y)\}
	=\delta^{(3)}(x-y)
\end{equation}
gives Hamilton's equations
\begin{align}
	\dot\varphi
	&=
	\frac{N\pi}{\sqrt q}
	+N^i\partial_i\varphi,
	\\
	\dot\pi
	&=
	\partial_i
	\left(
	N\sqrt q\,q^{ij}\partial_j\varphi+N^i\pi
	\right)
	-N\sqrt q\,M^2\varphi.
\end{align}
These are equivalent to the covariant Klein--Gordon
equation.

For the effective principal tensor $G^{\mu\nu}$
introduced in Sections~3 and~4,
\begin{equation}
	\pi_G=-h(G^{00}\dot\varphi
	+G^{0i}\partial_i\varphi).
\end{equation}
Provided $G^{00}\neq0$, the Hamiltonian density becomes
\begin{equation}
	\mathcal H_G
	=
	-\frac{(\pi_G+hG^{0i}\partial_i\varphi)^2}
	{2hG^{00}}
	+\frac h2
	\left(
	G^{ij}\partial_i\varphi\partial_j\varphi
	+M^2\varphi^2
	\right).
\end{equation}
The corresponding initial-value formulation requires
a Cauchy hypersurface for the effective characteristic
geometry.

\subsection{Coupled Legendre map and kinetic decomposition}
\label{subsec:coupled_Legendre_map}

For the coupled action of Section~4, write
\begin{equation}
	h^a{}_0=Nn^a+N^ih^a{}_i,
	\qquad
	E^a{}_i=n^\mu T^a{}_{\mu i},
	\qquad
	y=n^\mu\partial_\mu\varphi.
\end{equation}
The coordinate velocities satisfy
\begin{align}
	\dot h^a{}_i
	&=
	NE^a{}_i+N^jT^a{}_{ji}
	+D_i h^a{}_0-\omega^a{}_{b0}h^b{}_i,
	\\
	\dot\varphi
	&=Ny+N^i\partial_i\varphi.
\end{align}

In an adapted orthonormal frame, decompose the
electric torsion according to
\begin{equation}
	b_i=T^0{}_{0i},
	\qquad
	K_{ij}=T^i{}_{0j}
	=S_{ij}+R_{ij}+\frac{k}{3}\delta_{ij},
\end{equation}
where $S_{ij}$ is symmetric and trace-free,
$R_{ij}$ is antisymmetric and $k=K_{ii}$.

Introducing $\tau=k/\sqrt3$ and
$z=(b,R,S,\tau,y)$, the electric--magnetic
decomposition of Appendix~A yields
\begin{equation}
	\mathcal L
	=
	\mathcal L_0+\ell^Tz+\frac12z^TWz,
	\label{eq:quadratic_velocity_decomposition}
\end{equation}
with reduced kinetic matrix
\begin{equation}
	W=
	\operatorname{diag}
	\left(
	\lambda_V\mathbb 1_3,
	\lambda_R\mathbb 1_3,
	\lambda_S\mathbb 1_5,
	W_m
	\right),
	\label{eq:irreducible_kinetic_matrix}
\end{equation}
where
\begin{align}
	\lambda_V&=-(C_v+C_t),
	&
	\lambda_R&=\frac{C_t}{2}-\frac{2C_a}{9},
	&
	\lambda_S&=\frac32C_t,
	\\
	W_m&=
	\begin{pmatrix}
		3C_v&\sqrt3 A\\
		\sqrt3 A&Z
	\end{pmatrix},
	&
	\Delta&=C_vZ-A^2.
\end{align}

Consequently,
\begin{equation}
	\boxed{
		\det W=3\lambda_V^3\lambda_R^3
		\lambda_S^5\Delta.
	}
	\label{eq:reduced_kinetic_determinant}
\end{equation}
The mixed eigenvalues are
\begin{equation}
	\lambda_\pm
	=
	\frac12\left[
	3C_v+Z
	\pm\sqrt{(3C_v-Z)^2+12A^2}
	\right].
\end{equation}

The relations
\begin{equation}
	\lambda_V=-\mathcal C_V,
	\qquad
	\lambda_R=\frac{\mathcal C_R}{18},
	\qquad
	\det W_m=3\Delta
\end{equation}
connect the canonical degeneracies with the
conformal invariants of Section~4.

The metric-equivalent sector additionally requires
$\mathcal C_{\mathrm{mix}}=0$; the vanishing of
$\lambda_V$ and $\lambda_R$ alone is insufficient.

The canonical momentum densities follow from the
constitutive derivatives of Section~5:
\begin{align}
	\Pi_a{}^i
	&=2hQ_a{}^{bc}e_b{}^0e_c{}^i,
	\\
	\pi
	&=hJ^ae_a{}^0
	=\sqrt q\,(Zy+Ak).
	\label{eq:coupled_scalar_momentum}
\end{align}

Let $\mathfrak{p}$ denote the projected canonical
momenta per unit spatial volume, expressed in
the orthonormal velocity basis associated with
$z=(b,R,S,\tau,y)$. Define the shifted momenta by
\begin{equation}
	p:=\mathfrak{p}-\ell=Wz.
	\label{eq:shifted_canonical_momenta}
\end{equation}
In components,
\begin{align}
	p_V &= \mathfrak{p}_V-\ell_V,\\
	p_R &= \mathfrak{p}_R-\ell_R,\\
	p_S &= \mathfrak{p}_S,\\
	p_\tau &= \mathfrak{p}_\tau,\\
	p_y &= \mathfrak{p}_y.
\end{align}
The last three relations follow from
$\ell_S=\ell_\tau=\ell_y=0$.
Throughout the following analysis, $p$ denotes
the shifted momentum vector, whereas
$\mathfrak{p}$ denotes the unshifted one.

In terms of the magnetic torsion components
$N_{ij}=T^0{}_{ij}$ and $\mu_i=T^j{}_{ji}$,
the nonvanishing affine shifts are
\begin{align}
	\ell_{V,i}
	&=
	\left(\frac{C_t}{2}-C_v\right)\mu_i+As_i,
	\\
	\ell_{R,ij}
	&=
	-\left(\frac{C_a}{9}+\frac{C_t}{2}\right)N_{ij}.
\end{align}
Their derivation and the complete expression for
$\mathcal L_0$ are given in Appendix~A.

The affine shifts leave the Hessian unchanged but
are essential for the primary momentum constraints.
The rank and inertia of $W$ are invariant under
regular invertible velocity redefinitions.

\subsection{Hamiltonian and primary constraint structure}
\label{subsec:coupled_Hamiltonian_constraints}

On a regular kinetic branch, the reduced Legendre
transform per unit spatial volume is
\begin{align}
	\mathcal H_{\mathrm{red}}
	&=
	\frac12p^TW^{-1}p-\mathcal L_0
	\nonumber\\
	&=
	\frac{p_V^2}{2\lambda_V}
	+\frac{p_R^2}{2\lambda_R}
	+\frac{p_S^2}{2\lambda_S}
	-\mathcal L_0
	+
	\frac{
		Zp_\tau^2-2\sqrt3 A p_\tau p_y
		+3C_vp_y^2
	}{6\Delta}.
	\label{eq:reduced_Hamiltonian}
\end{align}

On a constant-rank singular branch,
\begin{equation}
	\mathcal H_{\mathrm{red}}
	=
	\frac12p^TW^+p-\mathcal L_0,
	\qquad p\in\operatorname{Im}W,
\end{equation}
where $W^+$ denotes the generalized inverse
described in Appendix~A.

Each null vector $n\in\ker W$ determines a
primary momentum relation
\begin{equation}
	\mathcal{C}_n
	:=
	n^{\mathrm T}(\mathfrak{p}-\ell)
	=
	n^{\mathrm T}p
	\approx 0.
\end{equation}
In particular, the irreducible primary
constraints are
\begin{align}
	\lambda_V=0:\qquad
	\mathcal{C}_V
	&=\mathfrak{p}_V-\ell_V=p_V\approx0,\\
	\lambda_R=0:\qquad
	\mathcal{C}_R
	&=\mathfrak{p}_R-\ell_R=p_R\approx0,\\
	\lambda_S=0:\qquad
	\mathcal{C}_S
	&=\mathfrak{p}_S=p_S\approx0.
\end{align}
These relations are imposed on the primary
constraint surface and must subsequently be
stabilized under the total Hamiltonian evolution.

For $\Delta=0$ and $C_v\neq0$, the mixed
constraint is
\begin{equation}
	\sqrt3 A p_\tau-3C_vp_y\approx0.
\end{equation}
Alternatively, for $Z\neq0$, the mixed kinetic
Hamiltonian can be written as
\begin{equation}
	\mathcal H_m
	=
	\frac{Z}{6\Delta}
	\left(
	p_\tau-\frac{\sqrt3 A}{Z}p_y
	\right)^2
	+\frac{p_y^2}{2Z}.
	\label{eq:mixed_Hamiltonian_square}
\end{equation}
On the degenerate branch $\Delta=0$ with $Z\neq 0$,
\begin{equation}
	p_\tau-\frac{\sqrt3 A}{Z}p_y\approx0,
	\qquad
	\mathcal H_m=\frac{p_y^2}{2Z}.
\end{equation}
The remaining singular mixed cases are classified
in Appendix~A.

Integration by parts gives the bulk normal and
spatial Hamiltonian densities,
\begin{align}
	\mathcal H_\perp
	&=
	\sqrt q\,\mathcal H_{\mathrm{red}}
	-n^aD_i\Pi_a{}^i,
	\\
	\mathcal H_i
	&=
	\Pi_a{}^jT^a{}_{ij}
	+\pi\partial_i\varphi
	-h^a{}_iD_j\Pi_a{}^j.
\end{align}

In the curvature-multiplier formulation of
Section~5, define
\begin{equation}
	P_{ab}{}^i
	=\frac12\widetilde\epsilon^{ijk}\lambda_{abjk}.
\end{equation}
We use the antisymmetric-index canonical
normalization
\begin{equation}
	\left\{
	\omega^{ab}{}_i(x),
	P_{cd}{}^j(y)
	\right\}
	=
	\delta_i^j
	\delta^{[a}_c\delta^{b]}_d
	\delta^{(3)}(x-y),
	\label{eq:connection_canonical_bracket}
\end{equation}
with antisymmetrization of weight one half.
Repeated antisymmetric Lorentz-index pairs are
summed over all ordered index values, consistently
with the multiplier action and the canonical
symplectic potential. The multiplier Lagrangian density becomes
\begin{equation}
	\mathcal L_\lambda
	=
	P_{ab}{}^i
	(\dot\omega^{ab}{}_i-D_i\omega^{ab}{}_0)
	+\frac12\widetilde\epsilon^{ijk}
	\lambda_{ab0i}R^{ab}{}_{jk}.
\end{equation}
The Lorentz and spatial flatness generators are
\begin{align}
	\mathcal G_{ab}
	&=
	D_iP_{ab}{}^i+\Pi_{[a}{}^ih_{b]i},
	\\
	\mathcal F^{iab}
	&=
	\frac12\widetilde\epsilon^{ijk}R^{ab}{}_{jk}.
\end{align}

After incorporating the elementary
connection--multiplier momentum relations into the
canonical connection pair, the total Hamiltonian
takes the form
\begin{align}
	H_{\mathrm{tot}}
	&=
	\int_\Sigma d^3x\,
	\big[
	N\mathcal H_\perp+N^i\mathcal H_i
	-\omega^{ab}{}_0\mathcal G_{ab}
	-\lambda_{ab0i}\mathcal F^{iab}
	+u^\alpha\mathcal C_\alpha
	\big]
	+H_{\partial\Sigma}.
	\label{eq:total_coupled_Hamiltonian}
\end{align}
Here $\mathcal C_\alpha$ denotes the remaining
primary constraints and $H_{\partial\Sigma}$
is determined by the boundary conditions.

Let $L_B$ denote the representative containing
$-C_BB/2$, and let $L_Y$ denote the first-order
representative containing $C_B'v^\mu\partial_\mu\phi$.
Their action densities satisfy
\begin{equation}
	hL_B
	=
	hL_Y-\partial_\mu(hC_Bv^\mu).
\end{equation}
At fixed geometry and in the absence of spatial
boundary contributions, define
\begin{equation}
	F_\Sigma[\phi]
	=
	\int_\Sigma d^3x\,hC_B(\phi)v^0 .
\end{equation}
The corresponding scalar canonical momenta
are related by
\begin{equation}
	\pi_B
	=
	\pi_Y-\frac{\delta F_\Sigma}{\delta\phi}
	=
	\pi_Y-hC_B'v^0 .
\end{equation}
Since $hv^0=-\sqrt q\,n_\mu v^\mu$, this
relation recovers the canonical momentum of
the original boundary-coupling representative.

For dynamical geometry, $F_\Sigma$ may also
depend on gravitational velocities. It cannot
then be treated as an ordinary configuration-space
generating functional without further analysis.
The appropriate equivalence is established
through the complete covariant boundary
potentials, as discussed in Appendix B.

The subsequent constraint stabilization requires
a branch-dependent Dirac--Bergmann analysis
\cite{Dirac,Henneaux,Blixt,HamiltonReview}.
The primary Legendre relations alone do not
determine the physical degree-of-freedom count.

\subsection{Structural and field-dependent degeneracy branches}
\label{subsec:kinetic_degeneracy_branches}

For the NGR--Klein--Gordon specialization of
Section~4, introduce
\begin{align}
	D_V(\varphi)
	&=
	\frac{c_v+c_t}{\kappa}
	+(\xi_v+\xi_t)\varphi^2,
	\\
	D_R(\varphi)
	&=
	\frac{9c_t-4c_a}{\kappa}
	+(9\xi_t-4\xi_a)\varphi^2,
	\\
	D_S(\varphi)
	&=
	\frac{c_t}{\kappa}+\xi_t\varphi^2,
	\\
	D_M(\varphi)
	&=
	\frac{c_v}{\kappa}
	+(\xi_v-4\xi_B^2)\varphi^2.
\end{align}
These functions satisfy
\begin{equation}
	\lambda_V=-D_V,
	\qquad
	\lambda_R=\frac{D_R}{18},
	\qquad
	\lambda_S=\frac32D_S,
	\qquad
	\Delta=D_M.
\end{equation}
Hence
\begin{equation}
	\boxed{
		\det W=-\frac1{256}
		D_V^3D_R^3D_S^5D_M.
	}
	\label{eq:NGR_KG_determinant}
\end{equation}

The structural degeneracies are summarized in
Table~\ref{tab:NGR_KG_degeneracies}.

\begin{table}[htbp]
	\centering
	\small
	\begin{tabular}{c c c c}
		\hline
		Sector & NGR condition
		& Scalar coupling condition & Nullity\\
		\hline
		$V$ & $c_v+c_t=0$
		& $\xi_v+\xi_t=0$ & $3$\\
		$R$ & $9c_t-4c_a=0$
		& $9\xi_t-4\xi_a=0$ & $3$\\
		$S$ & $c_t=0$
		& $\xi_t=0$ & $5$\\
		$M$ & $c_v=0$
		& $\xi_v=4\xi_B^2$ & $1$\\
		\hline
	\end{tabular}
	\caption{Structural kinetic degeneracies of the
		NGR--Klein--Gordon family.}
	\label{tab:NGR_KG_degeneracies}
\end{table}

The primary constraints associated with an
identically degenerate kinetic sector must be
distinguished from those arising on a
field-dependent rank-changing locus. At such a
locus, the regular Legendre map ceases to be
invertible, and the admissibility of evolution
through the degeneracy surface requires a
separate constraint-stabilization analysis.
A change of kinetic rank alone does not establish
the emergence of an additional gauge symmetry.

Since $Z=1$, the reduced nullity is
\begin{equation}
	\dim\ker W
	=
	3\mathbf 1_{D_V=0}
	+3\mathbf 1_{D_R=0}
	+5\mathbf 1_{D_S=0}
	+\mathbf 1_{D_M=0}.
\end{equation}

A nonstructural degeneracy occurs at a real root
of $D(\varphi)=d_0+d_2\varphi^2$, namely
\begin{equation}
	\varphi_\star^2=-\frac{d_0}{d_2}\geq0,
	\qquad d_2\neq0.
\end{equation}
Nonzero roots are simple, whereas a root at
$\varphi=0$ is quadratic.

For the mixed sector,
\begin{equation}
	\mathcal H_m
	=
	\frac{(p_\tau-\sqrt3 A p_y)^2}{6D_M}
	+\frac12p_y^2.
\end{equation}
Near $D_M=0$, finiteness of this kinetic
contribution requires
\begin{equation}
	(p_\tau-\sqrt3 A p_y)^2=O(|D_M|).
\end{equation}
Bounded normal velocities require the stronger
condition
\begin{equation}
	p_\tau-\sqrt3 A p_y=O(D_M),
\end{equation}
since
\begin{equation}
	\tau=\frac{p_\tau-\sqrt3 A p_y}{3D_M}.
\end{equation}
Analogous conditions apply to the remaining
irreducible sectors.

A field-dependent rank-changing locus need not
define a dynamically invariant constraint branch.
Its accessibility and stability require the
complete equations and constraint stabilization
\cite{Blixt,BlixtEtAl2021PrimaryConstraints,
	HamiltonReview}.

\paragraph{Metric-equivalent sector.}

For the scalar--tensor representative of Section~4,
\begin{equation}
	\lambda_V=\lambda_R=0,
	\qquad
	\lambda_S=\frac F\kappa,
	\qquad
	\Delta=
	-\frac{2F}{3\kappa}
	\left(
	Z+\frac{3F'^2}{2\kappa F}
	\right).
\end{equation}
For $F>0$, this gives
\begin{equation}
	\Delta=-\frac{2F^2}{3\kappa}Z_E.
\end{equation}
Thus the mixed canonical degeneracy coincides
with the vanishing of the trace-reduced scalar
kinetic coefficient.

Minimally coupled TEGR has
\begin{equation}
	\operatorname{rank}W=7,
	\qquad
	\dim\ker W=6.
\end{equation}
The negative gravitational trace coefficient
does not by itself establish a physical ghost,
since the trace belongs to the constrained
gravitational system.

\paragraph{Degenerate Brans--Dicke sector.}

For $F=\Phi$ and $Z=\omega_{\mathrm{BD}}/(\kappa\Phi)$,
the unnormalized trace--scalar block is
\begin{equation}
	W_{k\Phi}
	=
	\frac1\kappa
	\begin{pmatrix}
		-2\Phi/3&-1\\
		-1&\omega_{\mathrm{BD}}/\Phi
	\end{pmatrix},
\end{equation}
with determinant
\begin{equation}
	\Delta=-\frac{3+2\omega_{\mathrm{BD}}}{3\kappa^2}.
\end{equation}

At $\omega_{\mathrm{BD}}=-3/2$, with $\Phi\neq0$,
the mixed primary relation is
\begin{equation}
	2\Phi p_\Phi-3p_k\approx0,
	\qquad p_k=\frac{p_\tau}{\sqrt3}.
\end{equation}
The trace-reduced scalar equation of Section~5
independently yields
\begin{equation}
	(3+2\omega_{\mathrm{BD}})
	\mathring{\Box}\Phi
	=
	\kappa T_m
	-\omega_{\mathrm{BD}}'(\partial\Phi)^2
	+\Phi V_{\mathrm{BD}}'-2V_{\mathrm{BD}}.
\end{equation}

If $\omega_{\mathrm{BD}}\equiv-3/2$ on an open
field domain, the scalar equation reduces to
\begin{equation}
	\kappa T_m+\Phi V_{\mathrm{BD}}'
	-2V_{\mathrm{BD}}=0.
\end{equation}
For conformally invariant matter and
$V_{\mathrm{BD}}=\Lambda_\Phi\Phi^2$, the action
possesses the additional Weyl symmetry
\begin{equation}
	g_{\mu\nu}\mapsto\Omega^2g_{\mu\nu},
	\qquad
	\Phi\mapsto\Omega^{-2}\Phi.
\end{equation}

At an isolated zero of $3+2\omega_{\mathrm{BD}}$,
the derivative term generally survives, and no
additional gauge invariance follows solely from
the kinetic degeneracy
\cite{Brans,H3,H2024,YildirimColey,Dirac,Henneaux}.

\subsection{Nonlinear torsion corrections and kinetic rank}
\label{subsec:nonlinear_kinetic_rank}

The nonlinear constitutive correction of Section~5,
associated with an additional contribution
$-F(T)/(2\kappa)$, induces the rank-one update
\begin{equation}
	W=W_0-\gamma tt^T,
	\qquad
	\gamma=\frac{F_{TT}}{2\kappa},
	\qquad
	t=\frac{\partial T}{\partial z},
\end{equation}
where $W_0$ includes the $F_T$-weighted quadratic
torsion Hessian.

From the electric--magnetic decomposition
of Appendix~A,
\begin{equation}
	T=2\tau^2-S^2-2b_i\mu_i
	+R_{ij}N_{ij}+T^{(0)},
\end{equation}
one obtains
\begin{equation}
	\boxed{
		t=(-2\mu,N,-2S,4\tau,0)^T.
	}
	\label{eq:explicit_rank_one_vector}
\end{equation}
The correction therefore has no direct
scalar--scalar component.

If $W_0$ is invertible, the determinant lemma gives
\begin{equation}
	\det W
	=
	\det W_0
	\left(1-\gamma t^TW_0^{-1}t\right).
\end{equation}

For a singular $W_0$, write
\begin{equation}
	W_0=
	\begin{pmatrix}D&0\\0&0\end{pmatrix},
	\qquad
	t=\begin{pmatrix}u\\w\end{pmatrix},
	\qquad
	r=\operatorname{rank}W_0,
\end{equation}
where $D$ is invertible and $w$ is the projection
of $t$ onto $\ker W_0$.

For $\gamma\neq0$, the corrected kernel equations
give the rank classification
\begin{equation}
	\boxed{
		\operatorname{rank}W=
		\begin{cases}
			r+1,
			&w\neq0,\\
			r,
			&w=0,\quad
			1-\gamma u^TD^{-1}u\neq0,\\
			r-1,
			&w=0,\quad
			1-\gamma u^TD^{-1}u=0.
		\end{cases}
	}
	\label{eq:rank_one_classification}
\end{equation}
Indeed, for $w\neq0$, the kernel equations imply
$x=0$ and $w^Ty=0$ in the image--kernel
decomposition. For $w=0$, the determinant lemma
applies directly to $D$.

Nonlinear torsion interactions can therefore lift
or introduce at most one reduced kinetic null
direction through this rank-one contribution.
This statement concerns the velocity Hessian,
rather than the complete physical constraint
algebra
\cite{Blixt,BlixtEtAl2021PrimaryConstraints,HamiltonReview}.

\section{Covariant phase space}
\label{sec:covariant_phase_space}

The canonical structure of Section~6 admits a
covariant formulation through the space of
classical solutions and the boundary potential
derived in Section~5. We first consider the
fixed-background scalar theory and subsequently
the coupled presymplectic system.

\subsection{Scalar symplectic structure}
\label{subsec:scalar_symplectic_structure}

Let $(M,g)$ be globally hyperbolic and let
\begin{equation}
	P=\mathring{\Box}-M^2
\end{equation}
be the formally self-adjoint scalar operator
of Section~3, with smooth real $M^2$.

For two real solutions $u,w$, define
\begin{equation}
	j^\mu(u,w)
	=
	u\partial^\mu w-w\partial^\mu u.
\end{equation}
The metric-volume divergence identity gives
\begin{equation}
	\mathring{\nabla}_\mu j^\mu
	=
	\nabla^{\mathrm{TP}}_\mu j^\mu-v_\mu j^\mu
	=
	uPw-wPu.
\end{equation}
Thus $j^\mu$ is conserved on the solution space.

The scalar symplectic form is
\begin{equation}
	\boxed{
		\Omega_\Sigma(u,w)
		=
		\int_\Sigma d^3x\,\sqrt q\,
		\left(
		u n^\mu\partial_\mu w
		-w n^\mu\partial_\mu u
		\right).
	}
	\label{eq:scalar_covariant_symplectic}
\end{equation}
For spacelike-compact solutions, or suitable
vanishing boundary flux, this expression is
independent of the Cauchy hypersurface.

In canonical variables,
\begin{equation}
	\Omega_\Sigma(\delta_1,\delta_2)
	=
	\int_\Sigma d^3x\,
	\left(
	\delta_1\varphi\,\delta_2\pi
	-\delta_2\varphi\,\delta_1\pi
	\right).
\end{equation}
The covariant and canonical constructions
therefore agree.

The complex Klein--Gordon product is obtained
by sesquilinear extension,
\begin{equation}
	(u,w)_{\mathrm{KG}}
	=i\Omega_\Sigma(u^*,w).
\end{equation}
Its explicit mode normalizations are summarized
in Appendix~C
\cite{BD,WaldQ,Fulling,BGP}.

For the effective principal tensor $G^{\mu\nu}$,
the corresponding conserved current is
\begin{equation}
	j_G^\mu
	=
	G^{\mu\nu}
	(u\partial_\nu w-w\partial_\nu u),
	\qquad
	\partial_\mu(hj_G^\mu)=0.
\end{equation}
The corresponding symplectic form is obtained
by integrating the conserved three-form
\begin{equation}
	\boldsymbol{j}_G(u,w)
	=
	\iota_{j_G}\epsilon
\end{equation}
with the orientation convention corresponding
to Eq.~\eqref{eq:scalar_covariant_symplectic}, on Cauchy hypersurfaces of the effective characteristic metric $\widetilde g_{\mu\nu}$.

Writing $\rho=h/\sqrt{-\widetilde g}$ and
$\widetilde u=\rho^{1/2}u$,
$\widetilde w=\rho^{1/2}w$, one finds
\begin{equation}
	\rho j_G^\mu(u,w)
	=
	G^{\mu\nu}
	\left(
	\widetilde u\,\partial_\nu\widetilde w
	-
	\widetilde w\,\partial_\nu\widetilde u
	\right).
\end{equation}
The field transformation of Section~3
therefore preserves the symplectic structure
when the corresponding volume measures are
used consistently.

\subsection{Causal propagators and teleparallel response}
\label{subsec:causal_propagators}

Normal hyperbolicity and global hyperbolicity
ensure the existence of unique retarded and
advanced Green operators $G_{\mathrm{ret}}$
and $G_{\mathrm{adv}}$
\cite{BGP,Bar,BeniniDappiaggiHack2013}.

Define the causal propagator by
\begin{equation}
	E=G_{\mathrm{ret}}-G_{\mathrm{adv}}.
\end{equation}
The standard exact sequence is
\begin{equation}
	0\longrightarrow C_c^\infty(M)
	\xrightarrow{P}C_c^\infty(M)
	\xrightarrow{E}C_{\mathrm{sc}}^\infty(M)
	\xrightarrow{P}C_{\mathrm{sc}}^\infty(M)
	\longrightarrow0.
\end{equation}
Here $C_{\mathrm{sc}}^\infty(M)$ denotes
the space of smooth spacelike-compact functions.

For $f\in C_c^\infty(M)$ and
$u\in\operatorname{Sol}_{\mathrm{sc}}(P)$,
Green's identity gives
\begin{equation}
	\Omega(Ef,u)=\int_M\epsilon\,fu.
	\label{eq:symplectic_Green_duality}
\end{equation}
Consequently,
\begin{equation}
	\Omega(Ef,Eg)=E(f,g),
	\qquad
	E(f,g)=\int_M\epsilon\,fEg.
\end{equation}

The map $[f]\mapsto Ef$ defines a symplectic
isomorphism between
\begin{equation}
	\mathcal E_P=
	C_c^\infty(M)/PC_c^\infty(M)
\end{equation}
and $\operatorname{Sol}_{\mathrm{sc}}(P)$.
For the linear observables
\begin{equation}
	F_f(\varphi)=\int_M\epsilon\,f\varphi,
\end{equation}
the Peierls bracket is therefore
\begin{equation}
	\{F_f,F_g\}=E(f,g).
\end{equation}
The sign of the Peierls bracket is fixed by
the simultaneous conventions
$P=\mathring{\Box}-M^2$,
$E=G_{\mathrm{ret}}-G_{\mathrm{adv}}$,
and the symplectic form defined above.
These conventions reproduce the canonical
equal-time bracket
\begin{equation}
	\{\phi(t,\mathbf{x}),\pi(t,\mathbf{y})\}
	=
	\delta^{(3)}(\mathbf{x}-\mathbf{y}).
\end{equation}

Consider a smooth compactly supported
teleparallel deformation preserving the metric.
Since $\delta P=-\delta U$, differentiation
of the Green-operator identities yields
\begin{equation}
	\delta G_\pm=G_\pm\delta U G_\pm.
\end{equation}
The corresponding causal response is
\begin{equation}
	\boxed{
		\delta E=
		G_{\mathrm{ret}}\delta U G_{\mathrm{ret}}
		-
		G_{\mathrm{adv}}\delta U G_{\mathrm{adv}}.
	}
	\label{eq:causal_torsion_response}
\end{equation}

More generally, for two potentials with
compactly supported difference,
\begin{equation}
	G_{2,\pm}-G_{1,\pm}
	=
	G_{2,\pm}(U_2-U_1)G_{1,\pm}.
\end{equation}

At fixed metric, Section~3 gives
\begin{equation}
	\delta U=\sum_{I=v,a,t}\zeta_I\delta I_I.
\end{equation}
The curvature-equivalent coupling line therefore
has vanishing causal response under every
fixed-metric teleparallel deformation.

These identities provide the classical basis
for the relative Cauchy evolution developed
in Section~8 \cite{BGP,Bar,BFV,FewsterVerch2012}. The compact-support assumption ensures that the Green-operator compositions and the
relative Cauchy evolution are well defined
on the relevant test-function spaces.
Spatially homogeneous time-dependent
potentials, such as the torsion pulses of
Section~8, are instead treated through
asymptotic mode scattering and appropriate
infrared or finite-volume prescriptions.

\subsection{Coupled presymplectic structure and gauge reduction}
\label{subsec:coupled_presymplectic_structure}

For the coupled scalar--torsion action, define
the constitutive momentum densities
\begin{equation}
	\mathcal P_a{}^{\mu\nu}
	=
	2hQ_a{}^{bc}e_b{}^\mu e_c{}^\nu,
	\qquad
	\mathcal J^\mu=hJ^ae_a{}^\mu.
\end{equation}
The boundary potential of Section~5 becomes
\begin{equation}
	\Theta^\mu
	=
	\mathcal P_a{}^{\mu\nu}\delta h^a{}_\nu
	+\mathcal J^\mu\delta\varphi.
\end{equation}

For commuting variations, adopt the convention
\begin{equation}
	\omega(\delta_1,\delta_2)
	=
	\delta_2\Theta(\delta_1)
	-\delta_1\Theta(\delta_2).
\end{equation}
For noncommuting field-space variations, this
convention extends to
\begin{equation}
	\boldsymbol{\omega}(\delta_1,\delta_2)
	=
	\delta_2\boldsymbol{\Theta}(\delta_1)
	-
	\delta_1\boldsymbol{\Theta}(\delta_2)
	+
	\boldsymbol{\Theta}([\delta_1,\delta_2]).
\end{equation}
The last term vanishes for commuting
variations, as assumed in the explicit
component expressions below.

The coframe--scalar contribution is
\begin{align}
	\omega_{h,\varphi}^\mu
	&=
	\delta_2\mathcal P_a{}^{\mu\nu}
	\delta_1h^a{}_\nu
	-
	\delta_1\mathcal P_a{}^{\mu\nu}
	\delta_2h^a{}_\nu
	\nonumber\\
	&\quad+
	\delta_2\mathcal J^\mu\delta_1\varphi
	-
	\delta_1\mathcal J^\mu\delta_2\varphi.
	\label{eq:coupled_presymplectic_current}
\end{align}

Writing $u^a{}_b=e_b{}^\mu\delta h^a{}_\mu$,
the required variations are
\begin{align}
	\delta\mathcal P_a{}^{\mu\nu}
	&=
	2he_b{}^\mu e_c{}^\nu
	\big[
	\delta Q_a{}^{bc}
	+u^d{}_dQ_a{}^{bc}
	\nonumber\\
	&\hspace{2cm}
	-u^b{}_dQ_a{}^{dc}
	-u^c{}_dQ_a{}^{bd}
	\big],
	\\
	\delta\mathcal J^\mu
	&=
	he_a{}^\mu
	\left(
	\delta J^a+u^b{}_bJ^a-u^a{}_bJ^b
	\right).
\end{align}
The constitutive linearization of Section~5
determines $\delta Q$ and $\delta J$.
In particular, the mixed constitutive Hessian
contributes directly to the coupled current.

In the multiplier formulation,
\begin{align}
	\Theta_\lambda
	&=\lambda_{ab}\wedge\delta\omega^{ab},
	\\
	\omega_\lambda
	&=
	\delta_2\lambda_{ab}\wedge\delta_1\omega^{ab}
	-
	\delta_1\lambda_{ab}\wedge\delta_2\omega^{ab}.
\end{align}

The complete current satisfies
\begin{equation}
	d\omega
	=
	\delta_1E_A\,\delta_2\Psi^A
	-
	\delta_2E_A\,\delta_1\Psi^A,
\end{equation}
where $\Psi^A$ denotes all dynamical fields
and $E_A$ their Euler forms.
It is therefore closed for linearized solutions
about an on-shell background \cite{LeeWald}.

Before constraint reduction, the integrated
canonical form is
\begin{align}
	\Omega_\Sigma
	&=
	\int_\Sigma d^3x\,
	\big[
	\delta h^a{}_i\wedge_F\delta\Pi_a{}^i
	+\delta\varphi\wedge_F\delta\pi
	+\delta\omega^{ab}{}_i
	\wedge_F\delta P_{ab}{}^i
	\big],
	\label{eq:total_canonical_symplectic}
\end{align}
where $\wedge_F$ denotes the field-space
exterior product. 

The antisymmetric Lorentz-index normalization
of the connection sector is the same as in
Section~6. The integrated presymplectic form
is evaluated on tangent variations satisfying
the linearized field equations and the
appropriate boundary conditions before
quotienting by its gauge null directions.

On the constraint surface, compactly supported
Lorentz and diffeomorphism gauge transformations
define presymplectic null directions.
Transformations acting nontrivially at boundaries
may instead generate charges.

Adding an exact form to the Lagrangian leaves
the bulk presymplectic current unchanged, whereas
the ambiguity $\Theta\mapsto\Theta+dY$ may modify
corner contributions. The relation between the
restricted-connection and multiplier formulations
is developed in Appendix~B.

On a regular reduced branch, a complete
independent second-class constraint set $\chi_A$
defines the Dirac bracket
\begin{equation}
	\{F,G\}_D
	=
	\{F,G\}
	-
	\{F,\chi_A\}
	(C^{-1})^{AB}
	\{\chi_B,G\},
	\qquad
	C_{AB}=\{\chi_A,\chi_B\}.
\end{equation}
Its construction requires the stabilized
constraint algebra
\cite{Dirac,Henneaux,HamiltonReview}.

The primary kinetic degeneracies of Section~6
do not determine this algebra universally.
Accordingly, the following quantum construction
concerns scalar fields on prescribed teleparallel
backgrounds.

\section{Quantization on fixed backgrounds}
\label{sec:KG_quantization}

The symplectic and causal structures of Section~7
provide the basis for quantizing the scalar field
on prescribed globally hyperbolic teleparallel
backgrounds. No quantization of the complete
coupled gravitational constraint system is assumed.

\subsection{Canonical algebra and quantum states}
\label{subsec:canonical_quantum_algebra}

Canonical quantization of the fixed-background
Hamiltonian imposes
\begin{align}
	[\hat\varphi(x),\hat\pi(y)]
	&=i\hbar\delta^{(3)}(x-y),
	\\
	[\hat\varphi(x),\hat\varphi(y)]
	&=[\hat\pi(x),\hat\pi(y)]=0
\end{align}
at equal times.

Equivalently, the covariant field algebra is
generated by smeared fields $\hat\varphi(f)$,
linear in real test functions, satisfying
\begin{align}
	\hat\varphi(Pf)&=0,
	\\
	\hat\varphi(f)^*&=\hat\varphi(f),
	\\
	[\hat\varphi(f),\hat\varphi(g)]
	&=i\hbar E(f,g)\mathbb 1.
	\label{eq:covariant_CCR}
\end{align}
Causal support of $E$ implies microcausality.

The corresponding Weyl generators
$W(f)=\exp[i\hat\varphi(f)]$ satisfy
\begin{equation}
	W(f)W(g)
	=
	e^{-i\hbar E(f,g)/2}W(f+g).
\end{equation}

A compatible complex structure $J$ on the
real solution space satisfies
\begin{equation}
	J^2=-\mathbb 1,
	\qquad
	\Omega(Ju,Jw)=\Omega(u,w),
	\qquad
	\Omega(u,Ju)>0
\end{equation}
for nonzero $u$. A compatible complex structure determines a
pure quasifree representation of the scalar
canonical commutation relations. Compatibility
with the symplectic form and positivity alone
do not guarantee the Hadamard property.
The latter must be imposed independently
through the microlocal spectrum condition.

The resulting one-particle Hilbert space
$\mathcal H_1$ defines the symmetric Fock space
\begin{equation}
	\mathcal F_s(\mathcal H_1)
	=
	\bigoplus_{n=0}^{\infty}
	\operatorname{Sym}^n\mathcal H_1.
\end{equation}

For a complete normalized positive-frequency
mode family,
\begin{equation}
	\hat\varphi(x)
	=
	\sqrt{\hbar}
	\sum_\alpha
	\left[
	\hat a_\alpha u_\alpha(x)
	+
	\hat a_\alpha^\dagger u_\alpha^*(x)
	\right],
\end{equation}
with
\begin{equation}
	[\hat a_\alpha,\hat a_\beta^\dagger]
	=\delta_{\alpha\beta}.
\end{equation}
Continuous spectra are treated through spectral
integrals or normalized wave packets.

Generic backgrounds possess no preferred
positive-frequency decomposition
\cite{BD,WaldQ,Fulling}.

For a state $\omega$, the two-point function
\begin{equation}
	W_2(x,x')
	=
	\omega\big(\hat\varphi(x)\hat\varphi(x')\big)
\end{equation}
is of positive type, is a bisolution of $P$,
and satisfies
\begin{equation}
	W_2-W_2^T=i\hbar E.
\end{equation}
The Hadamard condition is characterized by
the microlocal spectrum condition
\begin{equation}
	\operatorname{WF}(W_2)
	=
	\left\{
	(x,k;x',-k'):
	(x,k)\sim(x',k'),\
	k\ \text{future-directed null}
	\right\}.
	\label{eq:Hadamard_wavefront}
\end{equation}
Here $\sim$ denotes the null-geodesic relation
with parallel transport of the covectors
\cite{Radzikowski,KayWald,WaldQ}.
The local Hadamard expansion and renormalization
are considered in Section~10.

The construction is locally covariant under
causally convex pair-preserving embeddings
\cite{BFV,FewsterVerch2012}.
Simultaneous Lorentz gauge transformations
preserve the scalar algebra.

By Section~3, two teleparallel pairs inducing
the same metric and scalar operator define
the same abstract free-field algebra on the
same domain. Their selected quantum states
need not coincide.

\subsection{Mode representations and state selection}
\label{subsec:mode_state_selection}

For a complex scalar field $\Psi$, the quadratic
action is
\begin{equation}
	S_\Psi
	=
	-\int_M\epsilon
	\left(
	\partial_\mu\Psi^*\partial^\mu\Psi
	+M^2|\Psi|^2
	\right).
\end{equation}
Its canonical momenta are
\begin{equation}
	\pi_\Psi=\sqrt q\,n^\mu\partial_\mu\Psi^*,
	\qquad
	\pi_{\Psi^*}=\sqrt q\,n^\mu\partial_\mu\Psi.
\end{equation}
The global $U(1)$ symmetry gives the conserved
current
\begin{equation}
	j^\mu
	=
	i(\Psi^*\partial^\mu\Psi
	-\Psi\partial^\mu\Psi^*),
	\qquad
	\nabla^{\mathrm{TP}}_\mu j^\mu-v_\mu j^\mu=0.
\end{equation}
The overall sign of the conserved $U(1)$
current depends on the convention chosen for
the global phase transformation. The
particle and antiparticle mode normalization
is fixed independently by the Klein--Gordon
product of Section~7.

The mode expansion takes the form
\begin{equation}
	\hat\Psi
	=
	\sqrt{\hbar}
	\sum_\alpha
	\left(
	\hat a_\alpha u_\alpha
	+
	\hat b_\alpha^\dagger u_\alpha^*
	\right),
\end{equation}
with independent particle and antiparticle
oscillator algebras.

For a static metric with vanishing shift and
time-independent $M^2$, the real scalar equation
can be written as
\begin{equation}
	\partial_t^2\varphi+\mathscr A\varphi=0,
\end{equation}
where
\begin{equation}
	\mathscr A
	=
	-\frac{N}{\sqrt q}
	\partial_i
	\left(
	N\sqrt q\,q^{ij}\partial_j
	\right)
	+N^2M^2.
\end{equation}
The natural spatial Hilbert space for the
static operator is
\begin{equation}
	\mathcal{H}_{\mathrm{sp}}
	=
	L^2\left(
	\Sigma,
	\frac{\sqrt q}{N}\,d^3x
	\right).
\end{equation}
For compactly supported smooth functions,
integration by parts gives
\begin{equation}
	\langle u,\mathcal{A}u\rangle_{\mathrm{sp}}
	=
	\int_\Sigma d^3x\,N\sqrt q
	\left[
	q^{ij}\partial_i u^*\partial_j u
	+
	M^2|u|^2
	\right].
\end{equation}
A positive-frequency construction based on
$\mathcal{A}^{1/2}$ requires an appropriate
nonnegative self-adjoint realization of
$\mathcal{A}$, together with suitable treatment
of possible zero modes.

A positive self-adjoint realization with
appropriate spectral properties defines
positive-frequency evolution
$e^{-it\sqrt{\mathscr A}}$.
Zero modes and negative eigenvalues require
separate treatment.

Stationarity of the metric alone is insufficient
when the teleparallel potential is time-dependent
\cite{Fulling,KayWald}.

The time-ordered two-point function, defined
without an additional factor of $i$, obeys
\begin{equation}
	P_xG_F(x,x')=i\hbar\delta_g(x,x').
\end{equation}
Unlike the causal propagator, $G_F$ depends
on the selected quantum state.

A formal functional representation is given by
\begin{equation}
	\hat\pi(x)
	=
	-i\hbar\frac{\delta}{\delta\varphi(x)}.
\end{equation}
This representation does not by itself
construct a functional measure or a
self-adjoint interacting Hamiltonian.
Coincident-point products require the
renormalization discussed in Section~10.

\subsection{Bogoliubov response to teleparallel deformations}
\label{subsec:Bogoliubov_torsion_response}

Consider a fixed metric and a normalized
positive-frequency mode family $\{u_\alpha\}$
for the unperturbed operator $P_0$.

Let a smooth compactly supported teleparallel
deformation induce
\begin{equation}
	U_\varepsilon
	=
	U_0+\varepsilon\delta U+O(\varepsilon^2).
\end{equation}
Writing
$u_{\alpha,\varepsilon}
=u_\alpha+\varepsilon\delta u_\alpha
+O(\varepsilon^2)$, the linearized mode equation is
\begin{equation}
	P_0\delta u_\alpha=\delta U\,u_\alpha.
\end{equation}
Retarded initial conditions give
\begin{equation}
	\delta u_\alpha
	=
	G_{\mathrm{ret}}(\delta U\,u_\alpha).
\end{equation}

To the future of the perturbation support,
expand
\begin{equation}
	u_{\alpha,\varepsilon}
	=
	\sum_\beta
	\left(
	A_{\beta\alpha}u_\beta
	+
	B_{\beta\alpha}u_\beta^*
	\right).
\end{equation}
Using the symplectic duality of Section~7,
the first-order coefficients are
\begin{align}
	A_{\beta\alpha}
	&=
	\delta_{\beta\alpha}
	-i\varepsilon
	\int_M\epsilon\,
	u_\beta^*\delta U\,u_\alpha
	+O(\varepsilon^2),
	\\
	B_{\beta\alpha}
	&=
	i\varepsilon
	\int_M\epsilon\,
	u_\beta\delta U\,u_\alpha
	+O(\varepsilon^2).
\end{align}

In particular, the fixed-metric torsion response
is
\begin{equation}
	\boxed{
		\delta B_{\beta\alpha}
		=
		i\sum_{I=v,a,t}\zeta_I
		\int_M\epsilon\,
		u_\beta u_\alpha\,\delta I_I.
	}
	\label{eq:torsion_Bogoliubov_response}
\end{equation}
The leading occupation number is
\begin{equation}
	\langle N_\beta\rangle
	=
	\varepsilon^2
	\sum_\alpha|\delta B_{\beta\alpha}|^2
	+O(\varepsilon^3),
\end{equation}
whenever the corresponding mode sum is
well defined.

On the curvature-equivalent line, all
$\zeta_I$ vanish and no additional
Bogoliubov mixing is induced by a fixed-metric
teleparallel deformation.

Conversely, $\delta U\neq0$ does not guarantee
particle production: the mode overlaps may
vanish. Global unitary implementability
additionally requires the Hilbert--Schmidt
condition on the Bogoliubov mixing operator
\cite{Parker,BD,Fulling,WaldQ,Shale1962}.

\subsection{Relative Cauchy evolution at fixed metric}
\label{subsec:relative_Cauchy_evolution}

Consider
\begin{equation}
	P_\varepsilon=P_0-V_\varepsilon,
	\qquad
	V_\varepsilon=U_\varepsilon-U_0,
\end{equation}
with smooth compactly supported $V_\varepsilon$.

The retarded and advanced comparison maps
between the solution spaces are
\begin{equation}
	R_\varepsilon^\pm u
	=
	u+G_{\varepsilon,\pm}(V_\varepsilon u).
\end{equation}
They satisfy
$P_\varepsilon R_\varepsilon^\pm u=0$
whenever $P_0u=0$.

Define the classical scattering map by
\begin{equation}
	S_\varepsilon
	=
	(R_\varepsilon^{\mathrm{adv}})^{-1}
	R_\varepsilon^{\mathrm{ret}}.
\end{equation}
Its first variation is
\begin{equation}
	\delta Su=E(\delta U\,u).
\end{equation}

For the linear observable
$F_f(u)=\int_M\epsilon\,fu$, the induced
variation under pullback is
\begin{equation}\label{eqn:839}
	\delta F_f
	=
	-F_{\delta U Ef},
\end{equation}
where the antisymmetry of $E$ has been used.

Introduce the renormalized quadratic generator
\begin{equation}
	\hat{\mathcal V}
	=
	\frac12\int_M\epsilon\,
	\delta U:\hat\varphi^2:.
\end{equation}
The canonical commutation relations give
\begin{equation}
	\boxed{
		\delta\operatorname{rce}
		\big(\hat\varphi(f)\big)
		=
		\frac{i}{\hbar}
		[\hat{\mathcal V},\hat\varphi(f)].
	}
	\label{eq:relative_Cauchy_generator}
\end{equation}
Indeed, the canonical commutation relations
imply
\begin{equation}
	[:\widehat{\phi}^{\,2}(x):,\widehat{\phi}(f)]
	=
	2i\hbar(Ef)(x)\widehat{\phi}(x).
\end{equation}
Consequently,
\begin{equation}
	\frac{i}{\hbar}
	[\widehat{V},\widehat{\phi}(f)]
	=
	-\widehat{\phi}(\delta U\,Ef),
\end{equation}
which reproduces the classical pullback
variation in Eq.~\eqref{eqn:839}.

For a fixed-metric teleparallel deformation,
\begin{equation}
	\hat{\mathcal V}
	=
	\frac12\sum_{I=v,a,t}\zeta_I
	\int_M\epsilon\,
	\delta I_I:\hat\varphi^2:.
\end{equation}
The curvature-equivalent family consequently
has trivial relative Cauchy evolution under
such deformations.

Finite local changes in the Wick-square
prescription modify $\hat{\mathcal V}$ by
central terms and leave its commutator with
the free field unchanged.

This construction gives a local algebraic
description of the quantum response to
relative teleparallel geometry
\cite{BFV,FewsterVerch2012,HollandsWald}.

\subsection{Exact particle production and transparent torsion profiles}
\label{subsec:exact_particle_production}

The inequivalent Minkowski realizations of
Section~2 provide explicit examples of
torsion-induced particle production without
metric curvature.

Both the boost and rotation profiles give
the common potential
\begin{equation}
	U(t)=\varepsilon^2\mathcal G\,
	\mathrm{sech}^2(t/\tau),
\end{equation}
where
\begin{equation}
	\mathcal G=
	\begin{cases}
		g_{\mathrm{boost}}b_0^2,
		&\text{boost realization},\\
		g_{\mathrm{rot}}c_0^2,
		&\text{rotation realization}.
	\end{cases}
\end{equation}

The scalar Fourier modes satisfy
\begin{equation}
	\ddot u_k+
	\left[
	\omega_k^2+
	\varepsilon^2\mathcal G\,
	\mathrm{sech}^2(t/\tau)
	\right]u_k=0,
	\qquad
	\omega_k^2=k^2+m^2.
\end{equation}
Since $U(t)$ vanishes asymptotically, normalized
in and out modes exist for $\omega_k>0$.

At leading perturbative order,
\begin{equation}
	\beta_k
	=
	\frac{i}{2\omega_k}
	\int_{-\infty}^{\infty}
	U(t)e^{-2i\omega_kt}\,dt
	+O(\varepsilon^4).
\end{equation}
Using
\begin{equation}
	\int_{-\infty}^{\infty}
	\mathrm{sech}^2x\,e^{-ipx}\,dx
	=
	\frac{\pi p}{\sinh(\pi p/2)},
\end{equation}
one obtains
\begin{align}
	\beta_k
	&=
	\frac{i\pi\varepsilon^2\mathcal G\tau^2}
	{\sinh(\pi\omega_k\tau)}
	+O(\varepsilon^4),
	\\
	N_k
	&=
	\frac{\pi^2\varepsilon^4\mathcal G^2\tau^4}
	{\sinh^2(\pi\omega_k\tau)}
	+O(\varepsilon^6).
\end{align}

The first nonzero occupation is fourth order
in the connection-deformation amplitude,
because the potential begins at quadratic
order in the torsion.

\paragraph{Exact nonperturbative spectrum.}

Introduce
\begin{equation}
	K=\omega_k\tau,
	\qquad
	L=\varepsilon^2\mathcal G\tau^2,
	\qquad
	\lambda(\lambda+1)=L.
\end{equation}
The hypergeometric construction of Appendix~C
gives the exact Bogoliubov coefficients
\begin{align}
	\alpha_k
	&=
	\frac{
		\Gamma(1-iK)\Gamma(-iK)
	}{
		\Gamma(1+\lambda-iK)
		\Gamma(-\lambda-iK)
	},
	\\
	\beta_k
	&=
	\frac{i\sin(\pi\lambda)}{\sinh(\pi K)},
	\qquad
	\lambda=\frac{-1+\sqrt{1+4L}}{2}.
\end{align}
They satisfy $|\alpha_k|^2-|\beta_k|^2=1$.

The exact occupation number is therefore
\begin{equation}
	\boxed{
		N_k=
		\frac{|\sin(\pi\lambda)|^2}
		{\sinh^2(\pi\omega_k\tau)}.
	}
	\label{eq:exact_torsion_particle_spectrum}
\end{equation}

For small $L$,
\begin{equation}
	N_k
	=
	\frac{\pi^2}{\sinh^2(\pi K)}
	\left[L^2-2L^3+O(L^4)\right],
\end{equation}
recovering the perturbative result.
At fixed $L$, the ultraviolet spectrum
is exponentially suppressed.

\paragraph{Transparent torsion profiles.}

For the discrete family
\begin{equation}
	L=n(n+1),
	\qquad n\in\mathbb N_0,
\end{equation}
one obtains
\begin{equation}
	\beta_k=0,
	\qquad
	\alpha_k=
	\prod_{j=1}^{n}
	\frac{K-ij}{K+ij}.
\end{equation}
Thus the torsion pulse produces no asymptotic
particles but induces a nontrivial phase.

Transparency is therefore weaker than
scalar-operator equivalence: the instantaneous
operator and intermediate-time quantum
observables may still differ from those of
the torsion-free theory.

\paragraph{Integrated particle densities.}

Writing $\mathcal{A}(L)=|\sin(\pi\lambda)|^2$,
the asymptotic particle number density and
vacuum-subtracted particle energy density are
\begin{align}
	n_{\mathrm{out}}
	&=
	\frac{\mathcal{A}(L)}{2\pi^2}
	\int_0^\infty
	\frac{k^2\,dk}
	{\sinh^2(\pi\tau\omega_k)},\\
	\rho_{\mathrm{out}}
	&=
	\frac{\hbar\mathcal{A}(L)}{2\pi^2}
	\int_0^\infty
	\frac{k^2\omega_k\,dk}
	{\sinh^2(\pi\tau\omega_k)}.
\end{align}
For a massless real scalar field, Appendix C
gives the exact expressions
\begin{equation}
	\boxed{
		n_{\mathrm{out}}
		=
		\frac{\mathcal{A}(L)}{12\pi^3\tau^3},
		\qquad
		\rho_{\mathrm{out}}
		=
		\frac{3\hbar\zeta(3)\mathcal{A}(L)}
		{4\pi^6\tau^4}.
	}
\end{equation}
Here $\hbar$ is retained explicitly in the
particle energy $\hbar\omega_k$.

The massive Bessel-function series, the
complex-index branch and the infrared
properties are derived in Appendix~C.

Finite densities on noncompact Minkowski
spacetime do not establish a finite total
particle number or global Fock-space
unitary equivalence
\cite{BD,Fulling,Parker,Shale1962}.

These examples concern prescribed
teleparallel backgrounds. Their realization
as solutions of a coupled gravitational
theory and their semiclassical backreaction
require the additional analysis of
Sections~9 and~10.

\section{Coupled gravitational and scalar dynamics}
\label{sec:coupled_dynamics}

\subsection{Linearized equations and quadratic action}

Let $(\overline h,\overline\omega,\overline\varphi)$
be an on-shell background of the coupled system
defined in Sections~4 and~5.
Introduce the perturbations
\begin{equation}
	h^a{}_\mu=\overline h^a{}_\mu+\delta h^a{}_\mu,
	\qquad
	\omega^a{}_{b\mu}
	=\overline\omega^a{}_{b\mu}
	+\delta\omega^a{}_{b\mu},
	\qquad
	\varphi=\overline\varphi+\vartheta.
\end{equation}
The connection perturbation satisfies the
linearized flatness condition
$\overline D\delta\omega=0$.

Define the metric perturbation and its trace by
\begin{equation}
	\gamma_{\mu\nu}=\delta g_{\mu\nu},
	\qquad
	\gamma^{\mu\nu}
	=
	\overline g^{\mu\rho}
	\overline g^{\nu\sigma}\gamma_{\rho\sigma},
	\qquad
	\gamma=\overline g^{\mu\nu}\gamma_{\mu\nu}.
\end{equation}
In particular,
$\delta g^{\mu\nu}=-\gamma^{\mu\nu}$.
All indices of perturbations are raised and
lowered using the background metric.
The geometric variation of the metric wave
operator is therefore
\begin{equation}
	\delta\mathring{\Box}\overline{\phi}
	=
	-\gamma^{\mu\nu}
	\mathring{\nabla}_\mu
	\mathring{\nabla}_\nu\overline{\phi}
	-
	\left(
	\mathring{\nabla}_\mu\gamma^{\mu\nu}
	-
	\frac12\mathring{\nabla}^{\nu}\gamma
	\right)
	\partial_\nu\overline{\phi}.
\end{equation}
The boundary variation is
\begin{equation}
	\delta B
	=
	\frac2{\overline h}
	\partial_\mu
	\left[
	\overline h
	\left(\delta v^\mu+\frac12\gamma\overline v^\mu\right)
	\right]
	-\frac12\gamma\overline B.
\end{equation}

Linearizing the master scalar equation
\eqref{eq:master_scalar_equation} gives
\begin{equation}
	\boxed{
		\mathcal D_\varphi\vartheta
		+\mathcal M_{\varphi g}\delta\mathcal G=0,
	}
	\label{eq:linearized_coupled_scalar_equation}
\end{equation}
where $\delta\mathcal G$ collectively denotes
the coframe and connection perturbations, and
\begin{align}
	\mathcal D_\varphi
	&=
	\overline{\mathring{\nabla}}_\mu
	\left(
	\overline Z
	\overline{\mathring{\nabla}}^\mu
	\right)
	-\mathcal U_\varphi,
	\\
	\mathcal U_\varphi
	&=
	\overline V''
	+\frac12\sum_I\overline C_I''\overline I_I
	+\frac12\overline A'\overline B
	-\overline Z'\overline{\mathring{\Box}}
	\overline\varphi
	-\frac12\overline Z''\overline s^2.
\end{align}
The mixed geometric source is
\begin{align}
	\mathcal M_{\varphi g}\delta\mathcal G
	&=
	\overline Z\,
	\delta\mathring{\Box}\,\overline\varphi
	-\frac12\overline Z'
	\gamma^{\mu\nu}
	\partial_\mu\overline\varphi
	\partial_\nu\overline\varphi
	-\frac12\sum_I\overline C_I'\delta I_I
	-\frac12\overline A\,\delta B.
	\label{eq:mixed_scalar_geometry_operator}
\end{align}

On a branch with $\overline Z>0$, the normalized
field $\psi=\sqrt{\overline Z}\,\vartheta$ has
fixed-geometry mass coefficient
\begin{equation}
	M_{\mathrm{lin}}^2
	=
	\frac{\mathcal U_\varphi}{\overline Z}
	+\frac12\overline{\mathring{\Box}}\ln\overline Z
	+\frac14
	(\partial\ln\overline Z)^2.
\end{equation}

The quadratic action can be written schematically as
\begin{equation}
	S^{(2)}
	=
	\frac12
	\int_M\overline\epsilon
	\begin{pmatrix}
		\delta\mathcal G & \vartheta
	\end{pmatrix}
	\begin{pmatrix}
		\mathcal D_{gg} & \mathcal M_{g\varphi}\\
		\mathcal M_{\varphi g} & \mathcal D_\varphi
	\end{pmatrix}
	\begin{pmatrix}
		\delta\mathcal G\\
		\vartheta
	\end{pmatrix}.
	\label{eq:coupled_quadratic_action}
\end{equation}
Here $\mathcal D_{gg}$ is the gravitational
Hessian restricted to admissible flat-connection
perturbations, and
$\mathcal M_{g\varphi}
=\mathcal M_{\varphi g}^{\dagger}$
under the appropriate boundary conditions.

The constitutive linearization
\eqref{eq:constitutive_linearization}
determines the remaining entries.
Gauge degeneracies and primary kinetic constraints
are those discussed in Sections~6 and~7
\cite{Blixt,HamiltonReview,Dirac,Henneaux,LeeWald}.

\subsection{Quadratic decoupling and reduced scalar dynamics}

For a constant scalar background, the sufficient
conditions
\begin{equation}
	\overline C_I'=0,
	\qquad
	\overline A=0,
	\qquad
	\overline V'=0
\end{equation}
imply $\mathcal M_{\varphi g}=0$.
They hold at $\overline\varphi=0$ in the
NGR--Klein--Gordon specialization.

Consequently,
\begin{equation}
	S^{(2)}
	=
	S_g^{(2)}
	-\frac12\int_M\overline\epsilon
	\left[
	(\partial\vartheta)^2
	+(m^2+\overline U)\vartheta^2
	\right],
	\label{eq:quadratic_scalar_decoupling}
\end{equation}
where
\begin{equation}
	\overline U
	=
	\sum_I\xi_I\overline I_I+\xi_B\overline B.
\end{equation}
The fixed-background quantization of Section~8
therefore describes an exact quadratic scalar
subsector of the coupled theory on these backgrounds.

When the mixed operator does not vanish,
a formal elimination of the gravitational
perturbations gives
\begin{equation}
	\boxed{
		\mathcal D_{\mathrm{red}}
		=
		\mathcal D_\varphi
		-
		\mathcal M_{\varphi g}
		\mathcal D_{gg}^{-1}
		\mathcal M_{g\varphi}.
	}
	\label{eq:reduced_scalar_Schur_operator}
\end{equation}
This expression presupposes a consistent
gauge reduction, treatment of constraints,
and a specified inverse of
$\mathcal{D}_{gg}$ on the reduced perturbation
space. It is generally nonlocal.

For a reduced quadratic action, the inverse
must be compatible with the variational
boundary conditions and the corresponding
formal adjointness properties. A causal
elimination of gravitational perturbations
instead requires a retarded inverse and
specified initial data. These two reductions
need not define the same nonlocal kernel.

At the level of the local trace--scalar kinetic
block, eliminating the trace velocity on a
branch with $C_v\neq0$ gives the coefficient
\begin{equation}
	Z_{\mathrm{kin}}
	=
	Z-\frac{A^2}{C_v}
	=
	\frac{\Delta}{C_v}.
\end{equation}
In the metric-equivalent sector this becomes
$Z_{\mathrm{kin}}=FZ_E$, in agreement with
Sections~4--6.

The vanishing of $\Delta$ signals a primary
kinetic degeneracy rather than, by itself,
a complete classification of propagating
degrees of freedom. Such a classification
requires the full constraint analysis.

\subsection{Scalar-induced gravitational sources}

Although the scalar and gravitational sectors
decouple quadratically at $\overline\varphi=0$,
the scalar fluctuations source the geometry
at the next perturbative order.

For the quadratic scalar--torsion interaction,
the induced constitutive momentum is obtained
directly from
\eqref{eq:constitutive_torsion_momentum}
by the substitutions
\begin{equation}
	C_I\longmapsto\xi_I\vartheta^2,
	\qquad
	As_a\longmapsto\xi_BD_a(\vartheta^2).
	\label{eq:scalar_induced_constitutive_substitution}
\end{equation}
Explicitly,
\begin{align}
	Q_a{}^{bc}[\vartheta]
	&=
	\delta_a^{[b}
	\left[
	-\xi_v\vartheta^2v^{c]}
	+\xi_BD^{c]}(\vartheta^2)
	\right]
	-\frac{\xi_a}{6}\vartheta^2
	a_d\epsilon^{debc}\eta_{ea}
	-\xi_t\vartheta^2\eta_{ad}t^{d[bc]}.
	\label{eq:scalar_induced_torsion_momentum}
\end{align}
The corresponding coframe and connection sources
follow from the master equations of Section~5.

The interaction linear in the geometric
perturbation and quadratic in the scalar is
\begin{align}
	S_{\mathrm{int}}^{(3)}
	&=
	-\frac12\int_M\overline\epsilon
	\left[
	\left(
	\frac12\gamma\overline g^{\mu\nu}
	-\gamma^{\mu\nu}
	\right)
	\partial_\mu\vartheta\partial_\nu\vartheta
	+\left(
	\frac12\gamma\overline M^2+\delta U
	\right)\vartheta^2
	\right].
	\label{eq:cubic_scalar_geometry_interaction}
\end{align}
For fixed-metric relative teleparallel variations,
this reduces to
\begin{equation}
	\boxed{
		S_{\mathrm{int}}^{(3)}
		=
		-\frac12\int_M\overline\epsilon\,
		\delta U\,\vartheta^2.
	}
	\label{eq:fixed_metric_scalar_interaction}
\end{equation}
The constitutive momentum in Eq.~\eqref{eq:scalar_induced_torsion_momentum}
describes the nonminimal torsion contribution
to the scalar-induced geometrical source.
The complete coframe source also contains
the minimally coupled kinetic and mass
contributions obtained from the master
coframe equation.

This interaction connects the classical coupled
theory with the relative quantum response of
Section~8 and the semiclassical sources of
Section~10.

On torsion-free backgrounds, the fixed-metric
first variation $\delta U$ vanishes by Section~3.
The leading relative torsion interaction then
occurs at quadratic order in the geometric
perturbation.

The present construction establishes the
coupled perturbative framework without assuming
a universal gravitational degree-of-freedom
count or quantizing the complete constrained
gravitational system.

\section{Semiclassical theory and one-loop effective action}
\label{sec:semiclassical}

\subsection{Heat-kernel expansion and induced counterterms}

Consider the real scalar operator of Section~3
on a prescribed teleparallel background.
On a Riemannian continuation, when available,
the corresponding elliptic operator is
\begin{equation}
	\mathscr P_E=-\mathring\Delta+M^2,
	\qquad M^2=m^2+U.
\end{equation}
The scalar one-loop effective action is formally
\begin{equation}
	\Gamma_E^{(1)}
	=
	\frac{\hbar}{2}
	\operatorname{Tr}\ln
	\left(\frac{\mathscr P_E}{\mu^2}\right).
\end{equation}
Its local ultraviolet structure follows from the
standard heat-kernel expansion
\cite{DeWitt,Vassilevich,ParkerToms}:
\begin{equation}
	\operatorname{Tr}e^{-s\mathscr P_E}
	\sim
	\frac1{(4\pi s)^2}
	\int_M\epsilon_E
	(a_0+sa_2+s^2a_4+\cdots).
\end{equation}

Defining
\begin{equation}
	X=M^2-\frac16\mathring R,
	\label{eq:heat_kernel_shifted_mass}
\end{equation}
the first three local coefficients are
\begin{align}
	a_0&=1,
	\qquad a_2=-X,
	\\
	a_4
	&=
	\frac1{180}
	\left(
	\mathring R_{\mu\nu\rho\sigma}
	\mathring R^{\mu\nu\rho\sigma}
	-
	\mathring R_{\mu\nu}
	\mathring R^{\mu\nu}
	\right)
	+\frac12X^2
	+\frac1{180}\mathring\Delta\mathring R
	-\frac16\mathring\Delta X.
	\label{eq:scalar_heat_kernel_a4}
\end{align}
No independent bundle-curvature term occurs
for the real Lorentz-scalar representation.

In dimensional regularization with
$d=4-\varepsilon$, the pole contribution is
\begin{equation}
	\Gamma_{\mathrm{div}}^{(1)}
	=
	-\frac{\hbar}{16\pi^2\varepsilon}
	\int_M\epsilon_E\,a_4.
	\label{eq:one_loop_divergent_action}
\end{equation}
The local coefficients are meaningful independently
of the existence of a global Euclidean continuation.

The sign and normalization of this pole
follow from the proper-time representation
\begin{equation}
	\Gamma_E^{(1)}
	=
	-\frac{\hbar}{2}
	\int_0^\infty\frac{ds}{s}
	\operatorname{Tr}(e^{-sP_E}),
\end{equation}
understood with the appropriate ultraviolet
regularization and infrared prescription.
In $d=4-\varepsilon$ dimensions, the
logarithmically divergent term contains
\begin{equation}
	\int_0^1 ds\,s^{-1+\varepsilon/2}
	=
	\frac{2}{\varepsilon}.
\end{equation}
This yields the pole coefficient
$-\hbar/(16\pi^2\varepsilon)$ multiplying
the integrated $a_4$ coefficient.

Using $\mathring R=-T+B$, introduce
\begin{equation}
	\widehat\xi_v=\xi_v-\frac19,
	\qquad
	\widehat\xi_a=\xi_a+\frac14,
	\qquad
	\widehat\xi_t=\xi_t+\frac19,
	\qquad
	\widehat\xi_B=\xi_B-\frac16.
\end{equation}
With $I_B=B$, one has
\begin{equation}
	X=m^2+\sum_{A=v,a,t,B}\widehat\xi_A I_A.
\end{equation}
Consequently,
\begin{equation}
	\frac12X^2
	=
	\frac12m^4
	+m^2\sum_A\widehat\xi_A I_A
	+\frac12\sum_{A,B}
	\widehat\xi_A\widehat\xi_B I_A I_B.
	\label{eq:induced_torsion_counterterms}
\end{equation}

The scalar loop generates vacuum-energy,
quadratic torsion and higher-order operators.
In particular, for the Euclidean counterterm
normalization
\begin{equation}
	S_{\mathrm{ct}}
	\supset
	\frac12\int_M\epsilon_E
	\sum_{A,B}\delta d_{AB}I_A I_B,
\end{equation}
the pole matrix is
\begin{equation}
	\boxed{
		\delta d_{AB}
		=
		\frac{\hbar}{16\pi^2\varepsilon}
		\widehat\xi_A\widehat\xi_B.
	}
	\label{eq:counterterm_rank_one_matrix}
\end{equation}
For one real scalar, this matrix has rank one
unless all shifted couplings vanish.
For several independent real scalar fields,
its rank equals the dimension of the span
of their shifted coupling vectors.

This statement concerns the potential-square
contribution in the indicated invariant basis,
rather than the complete curvature-squared
counterterm sector.

Thus a purely quadratic NGR gravitational
action is generally not closed under scalar
one-loop renormalization. A gravitational
effective theory must accommodate the induced
higher-order invariants, including mixed
torsion--boundary operators
\cite{BahamondeReview,Vassilevich,ParkerToms}.

On the curvature-equivalent line of Section~3,
the potential-square contribution reduces to
\begin{equation}
	\frac12
	\left[
	m^2+\left(\xi-\frac16\right)\mathring R
	\right]^2,
\end{equation}
recovering the metric scalar-field result.

\subsection{Conformal anomaly and local semiclassical sources}

For the massless conformally covariant family,
write
\begin{equation}
	M^2=\frac16\mathring R+W_T,
	\qquad
	W_T=\alpha I_a+\beta I_t.
\end{equation}
Then $X=W_T$, and Eq.~\eqref{eq:scalar_heat_kernel_a4}
becomes
\begin{equation}
	\boxed{
		a_4
		=
		\frac1{120}\mathring C_{\mu\nu\rho\sigma}
		\mathring C^{\mu\nu\rho\sigma}
		-\frac1{360}\mathring{\mathcal E}_4
		+\frac12W_T^2
		+\frac1{180}\mathring\Delta\mathring R
		-\frac16\mathring\Delta W_T,
	}
	\label{eq:torsion_conformal_anomaly}
\end{equation}
where $\mathring C_{\mu\nu\rho\sigma}$ is the
Weyl tensor and
\begin{equation}
	\mathring{\mathcal E}_4
	=
	\mathring R_{\mu\nu\rho\sigma}^2
	-4\mathring R_{\mu\nu}^2
	+\mathring R^2
\end{equation}
is the Euler density. Under an infinitesimal Weyl transformation
of the background coframe,
\begin{equation}
	\delta_\sigma h^a=\sigma h^a,
	\qquad
	\delta_\sigma\omega^a{}_b=0,
\end{equation}
the renormalized effective action defines
the local Weyl anomaly through its
corresponding conformal variation.

In the standard trace-anomaly convention,
the coefficient in Eq.~\eqref{eq:torsion_conformal_anomaly} produces
the additional torsion-dependent contribution
\begin{equation}
	\mathcal{A}_{\mathrm{torsion}}
	=
	\frac{\hbar}{32\pi^2}W_T^2.
\end{equation}
The total-derivative terms depend on the
finite local renormalization prescription,
whereas the displayed Weyl-invariant
density represents a nontrivial contribution
within the regular local polynomial
counterterm class considered here
\cite{BD,Vassilevich,ParkerToms,HollandsWald}. Classical conformal covariance therefore does
not imply the absence of torsion-dependent
quantum corrections.

For a Hadamard state $\mathfrak s$, define the
renormalized Wick square
\begin{equation}
	\mathcal W(x)
	=
	\langle\widehat\varphi^2(x)\rangle_{\mathfrak s,
		\mathrm{ren}}.
\end{equation}
Within the polynomial, parity-even invariant
family considered here, its local
dimension-two renormalization ambiguity is
of the form
\begin{equation}
	\mathcal W\longmapsto
	\mathcal W+\hbar
	\left(
	c_m m^2+\sum_{A=v,a,t,B}c_A I_A
	\right).
\end{equation}
This assumes the corresponding local covariance,
scaling and regularity conditions
\cite{Radzikowski,HollandsWald,FewsterVerch2012}.

For fixed-metric relative teleparallel variations,
the scalar-induced semiclassical source is
determined by
\begin{equation}
	\delta\Gamma_{\mathrm{sc}}
	=
	-\frac12\int_M\epsilon\,
	\mathcal W\,\delta U
	+\delta\Gamma_{\mathrm{loc}},
	\label{eq:semiclassical_relative_source}
\end{equation}
where $\Gamma_{\mathrm{loc}}$ accounts for
additional local gravitational counterterms.

The torsion constitutive source follows directly
from Section~9 through
\begin{equation}
	\boxed{
		\vartheta^2\longmapsto\mathcal W,
		\qquad
		D_a(\vartheta^2)\longmapsto D_a\mathcal W.
	}
	\label{eq:semiclassical_constitutive_substitution}
\end{equation}
Thus the semiclassical coframe and connection
sources inherit the constitutive structure
of Section~5.

A symmetry-preserving renormalization prescription
must satisfy the corresponding Lorentz and
diffeomorphism Ward identities.
The Wick square alone determines the relative
torsion source, but not the complete renormalized
metric stress tensor.

For a general Hadamard state, this expression
is understood as the scalar-induced
semiclassical variational source. It does
not assume the existence of an ordinary
single-field effective action whose second
variation reproduces the state-dependent
retarded response.

A causal variational formulation can instead
be constructed using an in-in effective
action with doubled background variables,
whereas the Euclidean determinant describes
the corresponding Euclidean vacuum
functional when such a continuation exists.

\subsection{Causal response and nonlocal vacuum polarization}

For a compactly supported fixed-metric perturbation
$\delta U$, the retarded response of the Wick
square is
\begin{align}
	\delta\mathcal W(x)
	&=
	-\frac{i}{2\hbar}
	\int_M\epsilon_y\,
	\theta_+(x,y)\delta U(y)
	\left\langle
	[\widehat\varphi^2(x),\widehat\varphi^2(y)]
	\right\rangle_{\mathfrak s}
	+\delta\mathcal W_{\mathrm{loc}}(x).
	\label{eq:retarded_Wick_square_response}
\end{align}
Here $\theta_+(x,y)$ selects the retarded ordering,
and the local term includes the required
renormalization contributions.

For a zero-mean quasifree state with two-point
function $W(x,y)$, Wick's theorem gives,
away from coincident-point singularities,
\begin{equation}
	\left\langle
	[\widehat\varphi^2(x),\widehat\varphi^2(y)]
	\right\rangle
	=
	2[W(x,y)^2-W(y,x)^2].
\end{equation}
The causal response is therefore determined by
the quantum state and the scalar commutator,
consistently with the relative dynamics of
Section~8 \cite{BFV,FewsterVerch2012,HollandsWald}.

The sign of the retarded response follows
from the interaction Hamiltonian
\begin{equation}
	\delta H(t)
	=
	\frac12\int_{\Sigma_t}d^3x\,
	N\sqrt q\,\delta U\,
	\widehat{\phi}^{\,2}.
\end{equation}
At first order, the response of an observable
$\widehat{\mathcal{O}}(t)$ is
\begin{equation}
	\delta\langle\widehat{\mathcal{O}}(t)\rangle
	=
	\frac{i}{\hbar}
	\int_{-\infty}^{t}dt'\,
	\left\langle
	[\delta H(t'),\widehat{\mathcal{O}}(t)]
	\right\rangle,
\end{equation}
which gives Eq.~\eqref{eq:retarded_Wick_square_response} for the renormalized Wick square, including the required local
renormalization terms.

For comparison, the Euclidean determinant yields
a state-independent vacuum form factor.
Consider a fixed metric and
\begin{equation}
	U_\varepsilon
	=
	U_0+\varepsilon U_1
	+\frac12\varepsilon^2U_2+O(\varepsilon^3),
\end{equation}
and let $G_E=\mathscr P_{E,0}^{-1}$.
Then
\begin{equation}
	\frac{d^2\Gamma_E^{(1)}}{d\varepsilon^2}
	\bigg|_0
	=
	\frac{\hbar}{2}
	\operatorname{Tr}
	\left(
	G_EU_2-G_EU_1G_EU_1
	\right).
	\label{eq:effective_action_second_variation}
\end{equation}

On a flat Euclidean metric with $m>0$ and
reference potential $U_0=0$, the term quadratic
in $U$ is
\begin{equation}
	\Gamma_E^{(2)}
	=
	-\frac{\hbar}{4}
	\int\frac{d^4p}{(2\pi)^4}
	|U(p)|^2\Pi(p^2),
\end{equation}
where
\begin{equation}
	\Pi(p^2)
	=
	\mu^\varepsilon
	\int\frac{d^{4-\varepsilon}q}{(2\pi)^{4-\varepsilon}}
	\frac1{(q^2+m^2)[(q+p)^2+m^2]}.
\end{equation}

After subtraction at $p^2=0$, Feynman
parameterization gives
\begin{align}
	\Pi_R(p^2)
	&=
	-\frac1{16\pi^2}
	\int_0^1dx\,
	\ln\left[1+x(1-x)\frac{p^2}{m^2}\right]
	=
	-\frac1{8\pi^2}
	\left[
	r_p\operatorname{artanh}(r_p^{-1})-1
	\right],
	\label{eq:renormalized_scalar_bubble}
\end{align}
with $r_p=\sqrt{1+4m^2/p^2}$.

The renormalized quadratic effective action is
therefore
\begin{equation}
	\boxed{
		\Gamma_{E,R}^{(2)}
		=
		\frac{\hbar}{64\pi^2}
		\int\frac{d^4p}{(2\pi)^4}|U(p)|^2
		\int_0^1dx\,
		\ln\left[1+x(1-x)\frac{p^2}{m^2}\right].
	}
	\label{eq:nonlocal_scalar_effective_action}
\end{equation}

For momenta small compared with $m$, its
derivative expansion is
\begin{align}
	\Gamma_{E,R}^{(2)}
	&=
	\frac{\hbar}{384\pi^2m^2}
	\int d^4x\,\delta^{\mu\nu}
	\partial_\mu U\,\partial_\nu U
	\nonumber\\
	&\quad
	-
	\frac{\hbar}{3840\pi^2m^4}
	\int d^4x\,(\Delta_E U)^2
	+
	O(\partial^6/m^6),
\end{align}
with
\begin{equation}
	\Delta_E=\delta^{\mu\nu}
	\partial_\mu\partial_\nu.
\end{equation}
For the boost-generated flat-metric potential
$U=g_Tb^2$, the leading derivative contribution
becomes
\begin{equation}
	\Gamma_{E,R}^{(2)}
	\supset
	\frac{\hbar g_T^2}{96\pi^2m^2}
	\int d^4x\,b^2(\partial b)^2.
\end{equation}

In the ultraviolet regime $p^2\gg m^2$,
the leading nonlocal term is
\begin{equation}
	\Gamma_{E,R}^{(2)}
	\sim
	\frac{\hbar}{64\pi^2}
	\int d^4x\,
	U\ln\left(\frac{-\partial^2}{m^2}\right)U,
\end{equation}
up to local terms and mass-suppressed corrections.

At fixed flat metric,
$U=\sum_I\zeta_I I_I$, so this expression
generates the nonlocal torsion interactions
\begin{equation}
	\boxed{
		\Gamma_{E,R}^{(2)}
		\supset
		\frac{\hbar}{64\pi^2}
		\sum_{I,J}\zeta_I\zeta_J
		\int d^4x\,
		I_I\ln\left(\frac{-\partial^2}{m^2}\right)I_J.
	}
	\label{eq:nonlocal_torsion_interactions}
\end{equation}

Under the Feynman continuation $p^2\to-s-i0$,
\begin{equation}
	\operatorname{Im}\Pi_R(-s-i0)
	=
	\frac1{16\pi}
	\sqrt{1-\frac{4m^2}{s}}\,
	\Theta(s-4m^2).
\end{equation}
The threshold $s=4m^2$ corresponds to the
two-scalar continuum.

The Euclidean and Feynman form factors
must not be identified directly with the
retarded, state-dependent kernel
\eqref{eq:retarded_Wick_square_response}
required for causal semiclassical evolution
\cite{DeWitt,Vassilevich,ParkerToms}.

\subsection{Ultraviolet coefficients on selected backgrounds}

The geometrical invariants of Section~11
allow direct evaluation of the local
ultraviolet coefficients.
Modulo total derivatives,
\begin{equation}
	a_4\simeq
	\frac1{180}
	\left(
	\mathring R_{\mu\nu\rho\sigma}^2
	-\mathring R_{\mu\nu}^2
	\right)
	+\frac12X^2.
\end{equation}

\paragraph{Cosmological geometries.}

For the spatially flat Robertson--Walker pair,
\begin{align}
	X_{\mathrm{FLRW}}
	&=
	m^2+(6\xi_B-1)\dot H
	+(18\xi_B-9\xi_v-2)H^2,
	\\
	a_4^{\mathrm{FLRW}}
	&\simeq
	-\frac1{15}H^2(\dot H+H^2)
	+\frac12X_{\mathrm{FLRW}}^2.
\end{align}
In de Sitter spacetime this reduces to
\begin{equation}
	a_4^{\mathrm{dS}}
	=
	-\frac{H^4}{15}
	+\frac12
	[m^2+(18\xi_B-9\xi_v-2)H^2]^2.
\end{equation}

For Bianchi type-I,
\begin{align}
	X_{\mathrm{BI}}
	&=
	m^2+\left(2\xi_B-\frac13\right)\dot\Theta
	+\left(2\xi_B-\xi_v-\frac29\right)\Theta^2
	-\left(\frac32\xi_t+\frac16\right)\Sigma^2.
\end{align}
The potential-square contribution contains
the quartic shear term
\begin{equation}
	\frac12
	\left(\frac32\xi_t+\frac16\right)^2
	(\Sigma^2)^2.
\end{equation}

\paragraph{Schwarzschild realizations.}

For a Ricci-flat Schwarzschild metric,
\begin{equation}
	a_4^{\mathrm{Sch}}
	\simeq
	\frac{r_h^2}{15r^6}
	+\frac12(m^2+U_{\mathrm{Sch}})^2.
\end{equation}
Writing $f=1-r_h/r$, the static pair
of Section~11 gives
\begin{equation}
	\frac12(m^2+U_{\mathrm{stat}})^2
	\sim
	\begin{cases}
		\dfrac{(\zeta_v+\zeta_t)^2}{32r_h^4f^2},
		& \zeta_v+\zeta_t\neq0,\\[6pt]
		\dfrac{9\zeta_v^2}{2r_h^4f},
		& \zeta_v+\zeta_t=0,\ \zeta_v\neq0.
	\end{cases}
\end{equation}

For the Painlev\'e--Gullstrand realization,
the local total-derivative contribution
can be evaluated explicitly:
\begin{align}
	\mathring{\Box}U_{\mathrm{PG}}
	&=
	\frac{1}{r^2}\frac{d}{dr}
	\left(
	r^2 f\frac{dU_{\mathrm{PG}}}{dr}
	\right)
	=
	\frac{27r_hg_T}{4}
	\left(
	-\frac{2}{r^5}
	+\frac{3r_h}{r^6}
	\right).
\end{align}
In particular,
\begin{equation}
	\left.
	\mathring{\Box}U_{\mathrm{PG}}
	\right|_{r=r_h}
	=
	\frac{27g_T}{4r_h^4}.
\end{equation}
The complete local horizon coefficient,
including the total-derivative contribution,
is therefore
\begin{equation}
	\boxed{
		a_4^{\mathrm{PG}}\big|_{r_h}
		=
		\frac1{15r_h^4}
		+\frac12
		\left(m^2-\frac{9g_T}{4r_h^2}\right)^2
		-\frac{9g_T}{8r_h^4}.
	}
	\label{eq:PG_horizon_heat_kernel}
\end{equation}
The last term is the contribution of the
local total derivative in
Eq.~\eqref{eq:scalar_heat_kernel_a4}.

Regularity of these local coefficients does
not establish regularity of a particular
quantum state or its complete renormalized
stress tensor \cite{WaldQ,KayWald,Radzikowski}.

\paragraph{Flat-metric torsion backgrounds.}

For the boost-generated Minkowski realization,
\begin{equation}
	a_4^{\mathrm{Mink}}
	\simeq
	\frac12[m^2+g_Tb^2(t)]^2,
\end{equation}
with the replacement $g_Tb^2\mapsto g_{\mathrm{rot}}c^2$
for the rotation-generated realization.

Thus local and nonlocal scalar-induced
torsion interactions occur even when the
metric curvature vanishes identically.

A self-consistent semiclassical evolution
requires the induced gravitational operators,
finite renormalization conditions, an admissible
quantum state and consistent constraint reduction.
The present construction includes scalar loops
but not gravitational quantum loops.

\section{Applications to selected teleparallel geometries}
\label{sec:applications}

We specialize the scalar operator of Section~3
to selected cosmological and spherically symmetric
teleparallel geometries.
The following coframe--connection pairs are
regarded as prescribed backgrounds unless their
dynamical admissibility is established independently
\cite{ColeyVanDenHoogenMcNutt2020,
	McNuttColeyVanDenHoogen2021,
	ColeyLandryVanDenHoogenMcNutt2023,
	ColeyLandryVanDenHoogenMcNutt2024,
	McNuttColeyVanDenHoogen2024RC}.

\subsection{Homogeneous cosmological geometries}
\label{subsec:applications_FLRW}

For a homogeneous geometry with spatial volume
factor $\mathcal V(t)$, define
\begin{equation}
	\Theta=\frac{\dot{\mathcal V}}{\mathcal V}.
\end{equation}
After spatial mode decomposition,
\begin{equation}
	\ddot f_{\mathbf k}
	+\Theta\dot f_{\mathbf k}
	+(\mathcal K_{\mathbf k}+M^2)f_{\mathbf k}=0,
	\label{eq:homogeneous_general_mode}
\end{equation}
where $\mathcal K_{\mathbf k}$ denotes the
spatial momentum contribution.

The rescaled mode
$\chi_{\mathbf k}=\sqrt{\mathcal V}f_{\mathbf k}$
satisfies
\begin{equation}
	\boxed{
		\ddot\chi_{\mathbf k}
		+
		\left(
		\mathcal K_{\mathbf k}+M^2
		-\frac12\dot\Theta-\frac14\Theta^2
		\right)\chi_{\mathbf k}=0,
	}
	\label{eq:homogeneous_rescaled_mode}
\end{equation}
with Klein--Gordon normalization
\begin{equation}
	\chi_{\mathbf k}\dot\chi_{\mathbf k}^*
	-\dot\chi_{\mathbf k}\chi_{\mathbf k}^*=i.
	\label{eq:homogeneous_mode_normalization}
\end{equation}

\paragraph{Robertson--Walker and de Sitter geometries.}

For the spatially flat Robertson--Walker pair
\begin{equation}
	h^0=dt,\qquad h^i=a(t)dx^i,
	\qquad\omega^a{}_b=0,
\end{equation}
with $H=\dot a/a$, one obtains
\begin{equation}
	I_v=-9H^2,\qquad I_a=I_t=0,
	\qquad
	T=6H^2,\qquad B=6(\dot H+3H^2).
\end{equation}
Hence
\begin{equation}
	U_{\mathrm{FLRW}}
	=
	6\xi_B\dot H+(18\xi_B-9\xi_v)H^2.
\end{equation}
Here $\mathcal V=a^3$, $\Theta=3H$ and
$\mathcal K_{\mathbf k}=k^2/a^2$.

In conformal time $d\eta=dt/a$, the rescaled
mode $u_{\mathbf k}=af_{\mathbf k}$ obeys
\begin{equation}
	u_{\mathbf k}''
	+
	\left[
	k^2+a^2(m^2+U_{\mathrm{FLRW}})
	-\frac{a''}{a}
	\right]u_{\mathbf k}=0.
	\label{eq:FLRW_conformal_mode}
\end{equation}

For the massless conformally covariant family,
$I_a=I_t=0$ implies $U=\mathring R/6$,
and the mode equation reduces to
$u_{\mathbf k}''+k^2u_{\mathbf k}=0$.
The corresponding conformal modes exhibit no
Bogoliubov mixing, although the conformal anomaly
of Section~10 remains.

For de Sitter spacetime,
$a(\eta)=-1/(H\eta)$, with $\eta<0$, and
\begin{equation}
	u_{\mathbf k}''
	+
	\left[
	k^2-\frac{\nu^2-1/4}{\eta^2}
	\right]u_{\mathbf k}=0,
	\qquad
	\nu^2=\frac94-\frac{m^2}{H^2}
	+9\xi_v-18\xi_B.
\end{equation}
The short-wavelength positive-frequency mode is
\begin{equation}
	u_{\mathbf k}(\eta)
	=
	\frac{\sqrt{-\pi\eta}}2
	e^{i\pi(2\nu+1)/4}
	H_\nu^{(1)}(-k\eta).
\end{equation}
The normalization of this mode follows from
its short-wavelength positive-frequency
asymptotics and the conserved Klein--Gordon
Wronskian.

The existence of these normalized modes does
not by itself guarantee a globally admissible
de Sitter-invariant Hadamard state. In
particular, the massless minimally coupled
case requires a separate treatment of its
infrared and zero-mode sector
\cite{BD,WaldQ,Fulling,KayWald}.

These geometries probe the vectorial and
boundary couplings and complement existing
teleparallel cosmological constructions
\cite{ColeyLandryVanDenHoogenMcNutt2023,
	Lopez25,Lopez26}.

\paragraph{Bianchi type-I geometry.}
\label{subsec:applications_BianchiI}

For
\begin{equation}
	h^0=dt,\qquad h^i=a_i(t)dx^i,
	\qquad\omega^a{}_b=0,
\end{equation}
define
\begin{equation}
	H_i=\frac{\dot a_i}{a_i},
	\qquad
	\Theta=\sum_iH_i,
	\qquad
	\Sigma^2=\sum_i
	\left(H_i-\frac{\Theta}{3}\right)^2.
\end{equation}
The invariants are
\begin{align}
	I_v&=-\Theta^2,
	&I_a&=0,
	&I_t&=-\frac32\Sigma^2,
	\\
	T&=\frac23\Theta^2-\Sigma^2,
	&B&=2(\dot\Theta+\Theta^2).
\end{align}
Consequently,
\begin{equation}
	U_{\mathrm{BI}}
	=
	-\xi_v\Theta^2-\frac32\xi_t\Sigma^2
	+2\xi_B(\dot\Theta+\Theta^2).
\end{equation}
The mode equation
\eqref{eq:homogeneous_rescaled_mode} applies with
\begin{equation}
	\mathcal V=a_1a_2a_3,
	\qquad
	\mathcal K_{\mathbf k}=\sum_i\frac{k_i^2}{a_i^2}.
\end{equation}

Writing $a_i=ae^{\beta_i}$ with $\sum_i\beta_i=0$,
the torsion-dependent anisotropic correction is
\begin{equation}
	\Delta U_{\mathrm{shear}}
	=
	-\frac32\xi_t\sum_i\dot\beta_i^2.
\end{equation}
The tensorial torsion contribution therefore
begins at second order in the anisotropy,
whereas the spatial momentum contribution
generally changes at first order.

\paragraph{Kantowski--Sachs geometry.}
\label{subsec:applications_TKS}

Consider the coframe
\begin{equation}
	h^0=dt,\quad h^1=A(t)dr,\quad
	h^2=C(t)d\theta,\quad
	h^3=C(t)\sin\theta\,d\phi,
\end{equation}
with the flat spherical spin connection
\begin{equation}
	\omega^1{}_2=-d\theta,\qquad
	\omega^1{}_3=-\sin\theta\,d\phi,\qquad
	\omega^2{}_3=-\cos\theta\,d\phi,
	\label{eq:spherical_flat_spin_connection}
\end{equation}
and remaining components fixed by antisymmetry.

Writing $H_A=\dot A/A$, $H_C=\dot C/C$ and
$\Theta=H_A+2H_C$, the nonvanishing torsion two-forms are
\begin{align}
	T^1
	&=
	H_A h^0\wedge h^1,\\
	T^2
	&=
	H_C h^0\wedge h^2
	-
	\frac{1}{C}h^1\wedge h^2,\\
	T^3
	&=
	H_C h^0\wedge h^3
	-
	\frac{1}{C}h^1\wedge h^3.
\end{align}
The torsion vector and axial component are
\begin{equation}
	v_a
	=
	\left(-\Theta,\frac{2}{C},0,0\right),
	\qquad
	a^a=0.
\end{equation}
The invariants are
\begin{align}
	I_v&=-\Theta^2+\frac4{C^2},
	\qquad I_a=0,
	\\
	I_t&=-(H_A-H_C)^2+\frac1{C^2},
	\\
	T&=4H_AH_C+2H_C^2-\frac2{C^2},
	\\
	B&=2(\dot\Theta+\Theta^2).
\end{align}
The potential follows directly from
Eq.~\eqref{eq:nonminimal_torsion_potential}. As a consistency check, the curvature identity
$\mathring R=-T+B$ gives
\begin{equation}
	\mathring R
	=
	2\dot H_A+4\dot H_C
	+2H_A^2+4H_AH_C+6H_C^2
	+\frac{2}{C^2},
\end{equation}
which is the Ricci scalar of the corresponding
Kantowski--Sachs metric.

The homogeneous mode equation applies with
\begin{equation}
	\mathcal V=AC^2,\qquad
	\mathcal K_{k\ell}
	=
	\frac{k^2}{A^2}+\frac{\ell(\ell+1)}{C^2}.
\end{equation}
Unlike the selected flat Robertson--Walker pair,
this realization retains tensorial and spatial
torsion contributions even when $H_A=H_C$.

\subsection{Static spherically symmetric geometries}
\label{subsec:applications_TSS}

Consider the static coframe
\begin{equation}
	h^0=A(r)dt,\quad h^1=D(r)dr,\quad
	h^2=C(r)d\theta,\quad
	h^3=C(r)\sin\theta\,d\phi,
\end{equation}
with the spherical connection
\eqref{eq:spherical_flat_spin_connection}
\cite{ColeyLandryVanDenHoogenMcNutt2024,
	McNuttColeyVanDenHoogen2024RC}.

Defining
\begin{equation}
	p=\frac{A'}{AD},
	\qquad
	q=\frac{C'-D}{DC},
\end{equation}
the nonvanishing torsion two-forms are
\begin{equation}
	T^0=-p\,h^0\wedge h^1,\qquad
	T^2=q\,h^1\wedge h^2,\qquad
	T^3=q\,h^1\wedge h^3.
\end{equation}
Consequently,
\begin{align}
	I_v&=(p+2q)^2,
	\qquad I_a=0,
	\qquad I_t=(p-q)^2,
	\\
	T&=-2q(2p+q),
	\\
	B&=-\frac2{ADC^2}
	\frac{d}{dr}[AC^2(p+2q)].
\end{align}

For the separated scalar field
\begin{equation}
	\varphi=e^{-i\sigma t}
	R_\ell(r)Y_{\ell m}(\theta,\phi),
\end{equation}
the radial equation is
\begin{equation}
	\frac1{ADC^2}
	\frac{d}{dr}
	\left(\frac{AC^2}{D}R_\ell'\right)
	+
	\left[
	\frac{\sigma^2}{A^2}
	-\frac{\ell(\ell+1)}{C^2}-M^2
	\right]R_\ell=0.
	\label{eq:TSS_radial_KG}
\end{equation}

Introducing $dr_*/dr=D/A$ and $u_\ell=CR_\ell$,
one obtains
\begin{equation}
	\boxed{
		-\frac{d^2u_\ell}{dr_*^2}
		+V_\ell u_\ell=\sigma^2u_\ell,
	}
	\label{eq:TSS_Schrodinger_equation}
\end{equation}
where
\begin{equation}
	V_\ell
	=
	A^2\left[M^2+\frac{\ell(\ell+1)}{C^2}\right]
	+\frac1C\frac{d^2C}{dr_*^2}.
	\label{eq:TSS_radial_potential}
\end{equation}
This reduction separates the metric
characteristic geometry from the
torsion-dependent spectral potential.

\subsection{Schwarzschild realizations and spectral stability}
\label{subsec:applications_Schwarzschild}

Let $f=1-r_h/r$, where $r_h$ is the
Schwarzschild horizon radius.

\paragraph{Static teleparallel realization.}

For $A=\sqrt f$, $D=f^{-1/2}$ and $C=r$,
\begin{equation}
	p=\frac{r_h}{2r^2\sqrt f},
	\qquad
	q=\frac{\sqrt f-1}{r}.
\end{equation}
Since $\mathring R=0$, the scalar potential is
\begin{equation}
	U_{\mathrm{stat}}
	=
	\zeta_v(p+2q)^2+\zeta_t(p-q)^2.
\end{equation}
Its near-horizon behaviour is
\begin{equation}
	U_{\mathrm{stat}}\sim
	\begin{cases}
		\dfrac{\zeta_v+\zeta_t}{4r_h^2f},
		&\zeta_v+\zeta_t\neq0,\\[6pt]
		-\dfrac{3\zeta_v}{r_h^2\sqrt f},
		&\zeta_v+\zeta_t=0,\ \zeta_v\neq0.
	\end{cases}
\end{equation}
Thus boundedness of the scalar potential
at the horizon requires $\zeta_v=\zeta_t=0$
within this realization.

The reduced radial potential is
\begin{equation}
	V_\ell^{\mathrm{stat}}
	=
	f\left[
	m^2+U_{\mathrm{stat}}
	+\frac{\ell(\ell+1)}{r^2}
	+\frac{r_h}{r^3}
	\right].
\end{equation}
With $g_T=\xi_v+\xi_t=\zeta_v+\zeta_t$,
\begin{equation}
	\lim_{r\to r_h^+}V_\ell^{\mathrm{stat}}
	=
	\frac{g_T}{4r_h^2}.
\end{equation}
The corresponding horizon wave number is
$k_h^2=\sigma^2-g_T/(4r_h^2)$. 

The cancellation of the scalar-potential
singularity for particular coupling constants
does not imply regularity of the underlying
teleparallel geometry. Indeed, the individual
torsion invariants may remain divergent even
when their contribution to the scalar operator
cancels identically.

Cancellation of this radial threshold does
not necessarily remove the singularity of
$U_{\mathrm{stat}}$.

\paragraph{Horizon-regular teleparallel realization.}

Consider instead the Painlev\'e--Gullstrand
(PG) coframe
\begin{equation}
	h^0=dt,\qquad
	h^1=dr+s(r)dt,\qquad
	h^2=r\,d\theta,\qquad
	h^3=r\sin\theta\,d\phi,
\end{equation}
where $s(r)=\sqrt{r_h/r}$, retaining the
spherical connection
\eqref{eq:spherical_flat_spin_connection}.

The nonvanishing torsion two-forms are
\begin{equation}
	T^1=-s'h^0\wedge h^1,\qquad
	T^2=-\frac srh^0\wedge h^2,\qquad
	T^3=-\frac srh^0\wedge h^3.
\end{equation}
They give
\begin{equation}
	I_v=I_t=-\frac{9r_h}{4r^3},
	\qquad I_a=T=B=0.
\end{equation}
Consequently,
\begin{equation}
	\boxed{
		U_{\mathrm{PG}}=-\frac{9r_hg_T}{4r^3}.
	}
	\label{eq:PG_scalar_potential}
\end{equation}
This potential is regular at the horizon.

In exterior Schwarzschild coordinates,
the radial potential becomes
\begin{equation}
	\boxed{
		V_\ell^{\mathrm{PG}}
		=
		f\left[
		m^2+\frac{\ell(\ell+1)}{r^2}
		+\frac{r_h}{r^3}
		\left(1-\frac94g_T\right)
		\right].
	}
	\label{eq:PG_radial_potential}
\end{equation}
In particular, $V_\ell^{\mathrm{PG}}\to0$
as $r\to r_h^+$.

The static and PG pairs induce the same metric
but possess different spacetime torsion tensors.
They are not related by a simultaneous
Lorentz gauge transformation and generically
define different scalar operators.

\paragraph{Exact massless spectral threshold.}

Consider the radial Schr\"odinger operator
\begin{equation}
	\mathcal{H}_\ell
	=
	-\frac{d^2}{dr_*^2}
	+
	V_\ell^{\mathrm{PG}}
\end{equation}
on $L^2(\mathbb{R},dr_*)$.
For finite real coupling constants,
$V_\ell^{\mathrm{PG}}$ is a real bounded
potential on the exterior tortoise-coordinate
domain. Consequently, the operator initially
defined on $C_0^\infty(\mathbb{R})$ admits
a unique self-adjoint closure with domain
$H^2(\mathbb{R})$.

For $m^2\geq0$, the condition
\begin{equation}
	g_T\leq\frac49(1+m^2r_h^2)
	\label{eq:PG_massive_stability_bound}
\end{equation}
is sufficient for nonnegativity in every
angular momentum sector.

For $m=0$ and $\ell=0$,
\begin{equation}
	V_0^{\mathrm{PG}}
	=
	\frac{r_hf}{r^3}
	\left(1-\frac94g_T\right),
\end{equation}
and
\begin{equation}
	\int_{\mathbb R}V_0^{\mathrm{PG}}\,dr_*
	=
	\frac1{2r_h}\left(1-\frac94g_T\right).
\end{equation}

Choose a normalized $\chi\in C_0^\infty(\mathbb R)$
with $\chi(0)\neq0$, and define
$\psi_L=L^{-1/2}\chi(r_*/L)$.
Since $V_0^{\mathrm{PG}}\in L^1(\mathbb R)$,
its quadratic form satisfies
\begin{equation}
	\langle\psi_L,\mathcal H_0\psi_L\rangle
	=
	\frac{|\chi(0)|^2}{L}
	\int_{\mathbb R}V_0^{\mathrm{PG}}\,dr_*
	+o(L^{-1}).
\end{equation}
For $g_T>4/9$, the right-hand side is negative
for sufficiently large $L$.

Because the potential vanishes at both
asymptotic ends, the essential spectrum
begins at zero. The negative spectral value
therefore corresponds to a discrete eigenvalue.

The exact massless $\ell=0$ threshold is
\begin{equation}
	\boxed{
		\begin{aligned}
			g_T\leq\frac49
			&\quad\Longrightarrow\quad\mathcal H_0\geq0,
			\\
			g_T>\frac49
			&\quad\Longrightarrow\quad
			\inf\operatorname{spec}(\mathcal H_0)<0.
		\end{aligned}
	}
	\label{eq:PG_exact_stability_threshold}
\end{equation}
A negative eigenvalue
$\sigma^2=-\gamma^2$, with $\gamma>0$,
produces a scalar perturbation of the form
\begin{equation}
	\phi_{\mathrm{unst}}
	=
	e^{\gamma t_S}
	\frac{u_\gamma(r_*)}{r}
	Y_{00}(\theta,\varphi),
\end{equation}
where $t_S$ denotes exterior Schwarzschild
time and $u_\gamma$ is the corresponding
square-integrable radial eigenfunction.

Near the future horizon, the admissible
radial solution behaves as
\begin{equation}
	u_\gamma(r_*)\sim e^{\gamma r_*},
	\qquad r_*\rightarrow-\infty.
\end{equation}
Hence the growing mode behaves as
$e^{\gamma(t_S+r_*)}$ near the future
horizon, consistently with the ingoing
Eddington--Finkelstein coordinate.

The instability therefore concerns a
normalizable scalar mode on the prescribed
Painlev\'e--Gullstrand realization. It does
not establish an instability of the complete
coupled gravitational system.

The corresponding distinction between
singular and regular ultraviolet coefficients
was established in Section~10.
Quantum-state regularity remains an independent
requirement \cite{WaldQ,KayWald,Radzikowski}.

\subsection{Generalized McVittie geometries}
\label{subsec:applications_McVittie}

Recent investigations of black-hole persistence
in NGR and scalar--tensor cosmologies motivate
the study of scalar propagation on combined
cosmological and localized gravitational
backgrounds \cite{Lopez25,Lopez26,YCL,YildirimColey}.

Consider the generalized isotropic metric
\begin{equation}
	ds^2
	=
	-N^2(\eta,r)d\eta^2
	+L^2(\eta,r)(dr^2+r^2d\Omega^2),
\end{equation}
with coframe
\begin{equation}
	h^0=N\,d\eta,\qquad
	h^1=L\,dr,\qquad
	h^2=Lr\,d\theta,\qquad
	h^3=Lr\sin\theta\,d\phi,
\end{equation}
and the spherical connection
\eqref{eq:spherical_flat_spin_connection}.

Define
\begin{equation}
	H_L=\frac{\partial_\eta L}{NL},
	\qquad
	p=\frac{\partial_rN}{NL},
	\qquad
	q=\frac{\partial_rL}{L^2}.
\end{equation}
The nonvanishing torsion two-forms are
\begin{align}
	T^0
	&=
	-p\,h^0\wedge h^1,\\
	T^1
	&=
	H_L\,h^0\wedge h^1,\\
	T^2
	&=
	H_L\,h^0\wedge h^2
	+
	q\,h^1\wedge h^2,\\
	T^3
	&=
	H_L\,h^0\wedge h^3
	+
	q\,h^1\wedge h^3.
\end{align}
Consequently,
\begin{equation}
	v_a=(-3H_L,-p-2q,0,0),
	\qquad
	a^a=0.
\end{equation}
The invariants are
\begin{align}
	I_v&=-9H_L^2+(p+2q)^2,
	\qquad I_a=0,
	\\
	I_t&=(p-q)^2,
	\qquad T=6H_L^2-2q(2p+q),
	\\
	B&=
	\frac2{NL^3r^2}
	\left[
	3\partial_\eta(L^3r^2H_L)
	-\partial_r(NL^2r^2(p+2q))
	\right].
\end{align}

For the partial-wave expansion
$\varphi=\sum_{\ell,m}\psi_{\ell m}Y_{\ell m}$,
the Klein--Gordon equation becomes
\begin{align}
	0
	&=
	-\frac1{NL^3}
	\partial_\eta
	\left(\frac{L^3}{N}\partial_\eta\psi_{\ell m}\right)
	+\frac1{NL^3r^2}
	\partial_r(NLr^2\partial_r\psi_{\ell m})
	-\left[
	\frac{\ell(\ell+1)}{L^2r^2}+M^2
	\right]\psi_{\ell m}.
	\label{eq:McVittie_scalar_equation}
\end{align}
Time and radial dependences do not generally
separate.

For a weak deformation of a spatially flat
Robertson--Walker background, write
\begin{equation}
	N=a(\eta)(1+\varepsilon\alpha),
	\qquad
	L=a(\eta)(1+\varepsilon\beta).
\end{equation}
Introducing
\begin{equation}
	\mathcal{H}=\frac{a'}{a},
	\qquad
	H=\frac{a'}{a^2},
\end{equation}
the fundamental torsion quantities expand as
\begin{align}
	H_L
	&=
	H+
	\frac{\varepsilon}{a}
	(\beta'-\mathcal{H}\alpha)
	+O(\varepsilon^2),\\
	p
	&=
	\frac{\varepsilon}{a}\partial_r\alpha
	+O(\varepsilon^2),\\
	q
	&=
	\frac{\varepsilon}{a}\partial_r\beta
	+O(\varepsilon^2).
\end{align}
Moreover,
\begin{equation}
	NL^3
	=
	a^4
	\left[
	1+\varepsilon(\alpha+3\beta)
	\right]
	+O(\varepsilon^2).
\end{equation}
Substituting these expansions into the exact
torsion invariants gives the following
first-order variations:
\begin{align}
	\delta I_v
	&=-\frac{18H}{a}(\beta'-\mathcal H\alpha),
	\\
	\delta I_a&=\delta I_t=0,
	\\
	\delta T
	&=\frac{12H}{a}(\beta'-\mathcal H\alpha),
	\\
	\delta B
	&=
	\frac6{a^2}
	\left[
	\beta''+5\mathcal H\beta'
	-\mathcal H\alpha'
	-2\alpha(\mathcal H'+2\mathcal H^2)
	\right]
	-\frac2{a^2}
	\left(\partial_r^2+\frac2r\partial_r\right)
	(\alpha+2\beta).
\end{align}
The first-order scalar potential is therefore
\begin{equation}
	\boxed{
		\delta U
		=
		-\frac{18\xi_vH}{a}
		(\beta'-\mathcal H\alpha)
		+\xi_B\delta B.
	}
	\label{eq:McVittie_linear_scalar_potential}
\end{equation}
The tensorial contribution begins at second order:
\begin{equation}
	I_t
	=
	\frac{\varepsilon^2}{a^2}
	[\partial_r(\alpha-\beta)]^2
	+O(\varepsilon^3).
\end{equation}
As an independent consistency check,
the teleparallel curvature identity gives
\begin{align}
	\delta\mathring R
	&=
	-\delta T+\delta B
	=
	\frac{6}{a^2}
	\left[
	\beta''
	+3\mathcal{H}\beta'
	-\mathcal{H}\alpha'
	-2\alpha(\mathcal{H}'+\mathcal{H}^2)
	\right]
	-
	\frac{2}{a^2}
	\left(
	\partial_r^2+\frac{2}{r}\partial_r
	\right)(\alpha+2\beta).
\end{align}
This agrees with the linearized Ricci scalar
of the generalized isotropic metric.

On the curvature-equivalent coupling line,
one consequently recovers
\begin{equation}
	\delta U=\xi\,\delta\mathring R,
\end{equation}
as required by the general classification
of Section~3.

For the generalized McVittie parameterization
of Ref.~\cite{YildirimColey},
\begin{equation}
	N=a\frac{1-M/(2r)}{1+M/(2r)},
	\qquad
	L=\mathcal A(\eta,r)(1+M/(2r))^2,
\end{equation}
with
$M=\varepsilon\widetilde m$ and
$\mathcal A=a+\varepsilon\widetilde a$,
the perturbations are identified as
\begin{equation}
	\alpha=-\frac{\widetilde m}{r},
	\qquad
	\beta=\frac{\widetilde a}{a}
	+\frac{\widetilde m}{r}.
\end{equation}
The gravitational scalar of that scalar--tensor
construction must be distinguished from the
independent Klein--Gordon field considered here.

The perturbative expressions apply only where
$|\varepsilon\alpha|\ll1$ and
$|\varepsilon\beta|\ll1$.
They do not establish horizon regularity in
regions where the localized perturbation
becomes nonperturbative.

Together, the selected examples distinguish
scalar-operator regularity, dynamical admissibility
of the teleparallel background, spectral stability
and quantum-state admissibility.
These requirements are logically independent.

\section{Discussion and conclusions}
\label{sec:conclusions}

The present investigation establishes a covariant
framework for Klein--Gordon fields in teleparallel
gravity, formulated in terms of a coframe and
a flat Lorentz spin connection.
Together with Ref.~\cite{LandryDirac}, it provides
a complementary description of the spin-zero
and spinorial sectors within a common
geometrical framework.

The central geometrical result is that minimal
scalar coupling is insensitive to the choice
of teleparallel realization of a given metric.
Formal self-adjointness removes the torsion-trace
contribution of the affine d'Alembertian,
recovering the standard metric Klein--Gordon
operator.
Independent nonminimal couplings, however,
allow the scalar field to probe geometrical
information not determined by the metric.
The curvature-equivalent sector is characterized
by the simultaneous conditions
\begin{equation}
	\zeta_v=\zeta_a=\zeta_t=0.
\end{equation}
Outside this sector, metric equivalence does
not generally imply equality of the scalar
operators.

The dynamical scalar--torsion formulation
further demonstrates that boundary couplings
affect not only the effective scalar potential
but also the canonical structure of the
coupled system. The mixed kinetic condition
\begin{equation}
	\Delta=C_vZ-A^2=0
\end{equation}
identifies an additional primary degeneracy
of the coupled coframe--scalar Legendre map.
Its invariance under regular field
transformations and its compatibility with
the generalized Brans--Dicke limit provide
independent consistency checks of the
canonical construction.

Structural degeneracies must nevertheless
be distinguished from field-dependent
rank-changing loci. Neither the kinetic rank
nor its variation alone determines the
physical degree-of-freedom count, which
requires the complete stabilized constraint
algebra.

On prescribed globally hyperbolic geometries,
the quantum scalar theory is governed by
the usual symplectic and causal constructions.
Its specifically teleparallel content resides
in the dependence of the scalar operator on
the coframe--connection pair.
The exact flat-metric examples demonstrate
that time-dependent torsion can generate
particles without metric curvature.
Conversely, nontrivial transparent torsion
profiles establish that the absence of
asymptotic particle production does not imply
the absence of scalar--torsion interactions.

These observations distinguish metric
equivalence, teleparallel equivalence,
equality of scalar operators and asymptotic
scattering transparency.
They are different notions and must not be
identified with one another.

The semiclassical analysis reveals a further
consequence of nonminimal torsion couplings.
Scalar loops generate higher-order local
operators and nonlocal interactions that
are generally absent from the original
quadratic gravitational action.
The resulting theory must therefore be
interpreted within an effective-field-theory
framework.
The distinction between Euclidean effective
actions and state-dependent causal response
is essential for a consistent treatment
of semiclassical backreaction.

The Schwarzschild examples illustrate the
physical relevance of these geometrical
distinctions.
The static and Painlev\'e--Gullstrand
teleparallel realizations possess different
scalar horizon behaviour despite inducing
the same metric.
For the horizon-regular Painlev\'e--Gullstrand
pair, the exact massless scalar spectral
threshold is
\begin{equation}
	g_T=\xi_v+\xi_t=\frac49.
\end{equation}
Above this value, the spherically symmetric
scalar sector admits a negative radial
eigenvalue.
This result concerns scalar stability on
the prescribed realization and does not
establish the stability of the complete
gravitational system.

More generally, physical applications require
the simultaneous consideration of geometrical
regularity, dynamical admissibility, spectral
stability and quantum-state admissibility.
The cosmological and black-hole examples
demonstrate that these conditions cannot
be inferred from metric regularity alone.

Several extensions follow naturally from
this work.
A complete branch-dependent Hamiltonian
reduction is required to determine the
propagating gravitational degrees of freedom
and their coupling to scalar fluctuations.
Self-consistent semiclassical solutions
will require the inclusion of the induced
gravitational counterterms and an appropriate
choice of quantum state.
Further investigations of massive vector
fields and Maxwell--Yang--Mills systems
would extend the present framework to
the spin-one sector.

In conclusion, the coframe--spin-connection
formulation provides a common geometrical
basis for classical scalar dynamics,
constrained Hamiltonian systems and quantum
fields in teleparallel gravity.
Its principal implication is that
teleparallel torsion can constitute an
independent source of scalar quantum
phenomena, even when the metric geometry
remains unchanged.

\section*{Acknowledgments}

The author received no specific funding for this work.

\section*{Conflict of interest}

The author declares no conflict of interest.

\section*{Data availability statement}

No new data were created or analysed in this study.

\appendix

\section{Irreducible torsion decomposition and Legendre identities}
\label{app:projector_legendre}

This appendix collects the algebraic identities required
for the constitutive and canonical formulations of
Sections~5 and~6. Particular attention is given to the
magnetic contributions and affine momentum shifts,
which are not determined by the kinetic Hessian alone.

\subsection{Irreducible projectors and algebraic identities}
\label{app:irreducible_projectors}

Let $\mathscr T$ denote the 24-dimensional space of
torsion tensors satisfying $T_{abc}=-T_{acb}$.
The irreducible decomposition of Section~2 defines
the Lorentz-covariant projectors
\begin{align}
	(P_vT)_{abc}
	&=
	\frac13(\eta_{ab}v_c-\eta_{ac}v_b),
	\nonumber\\
	(P_aT)_{abc}
	&=
	\epsilon_{abcd}a^d,
	\nonumber\\
	(P_tT)_{abc}
	&=
	\frac23(t_{abc}-t_{acb}).
	\label{eq:app_irreducible_projectors}
\end{align}
The tensorial component satisfies
\begin{equation}
	t_{abc}=t_{bac},
	\qquad
	t_{abc}+t_{bca}+t_{cab}=0,
	\qquad
	\eta^{ab}t_{abc}=\eta^{ac}t_{abc}=0.
	\label{eq:app_tensorial_identities}
\end{equation}
These identities imply
\begin{equation}
	P_IP_J=\delta_{IJ}P_I,
	\qquad
	\sum_{I=v,a,t}P_I=\mathbb{1}_{\mathscr T},
\end{equation}
with respective ranks $4$, $4$ and $16$.

With respect to the indefinite Lorentzian contraction
$\langle X,Y\rangle=X_{abc}Y^{abc}$, the irreducible
sectors are mutually orthogonal and satisfy
\begin{equation}
	\langle P_vT,P_vT\rangle=\frac23I_v,
	\qquad
	\langle P_aT,P_aT\rangle=-6I_a,
	\qquad
	\langle P_tT,P_tT\rangle=\frac43I_t.
	\label{eq:app_projector_contractions}
\end{equation}

Introducing the quadratic contractions
\begin{equation}
	Q_1=T_{abc}T^{abc},
	\qquad
	Q_2=T_{abc}T^{cba},
\end{equation}
the reconstruction identities of Section~2 yield
\begin{equation}
	\boxed{
		\begin{aligned}
			I_a
			&=
			\frac19\left(Q_2-\frac12Q_1\right),
			\\
			I_t
			&=
			\frac34\left(Q_1-\frac23I_v+6I_a\right),
			\\
			T
			&=
			\frac14Q_1+\frac12Q_2-I_v.
		\end{aligned}
	}
	\label{eq:app_inverse_contractions}
\end{equation}
These relations provide a convenient algebraic
representation of the quadratic NGR invariants
\cite{HS,Aldrovandi,BahamondeBoehmerKrsak2017}.

At fixed internal metric, the tensorial identities
\eqref{eq:app_tensorial_identities} give
\begin{equation}
	t^{abc}\delta t_{abc}
	=
	t^{a[bc]}\delta T_{abc}.
\end{equation}
Consequently,
\begin{equation}
	\delta I_t
	=
	2t^{a[bc]}\delta T_{abc},
	\qquad
	\left.Q_a{}^{bc}\right|_t
	=
	-C_t\eta_{ad}t^{d[bc]}.
	\label{eq:app_tensorial_constitutive_derivative}
\end{equation}
This establishes the tensorial contribution to the
constitutive momentum of Section~5. The remaining
contributions follow directly from the vectorial and
axial extraction maps.

\subsection{Electric--magnetic decomposition}
\label{app:electric_magnetic}

In an adapted orthonormal frame, introduce
\begin{equation}
	E^a{}_i=T^a{}_{0i},
	\qquad
	M^a{}_{ij}=T^a{}_{ij}.
\end{equation}
The electric torsion is decomposed according to
\begin{equation}
	b_i=E^0{}_i,
	\qquad
	K_{ij}=E^i{}_j
	=
	S_{ij}+R_{ij}+\frac{k}{3}\delta_{ij},
	\label{eq:app_electric_decomposition}
\end{equation}
where $S_{ij}$ is symmetric and trace-free,
$R_{ij}$ is antisymmetric and $k=K_{ii}$.

For the magnetic components, define
\begin{equation}
	N_{ij}=M^0{}_{ij},
	\qquad
	L_{ijk}=\delta_{ia}M^a{}_{jk},
	\qquad
	\mu_i=L_{jji},
	\label{eq:app_magnetic_decomposition}
\end{equation}
where the internal index in $\delta_{ia}$ is
restricted to its spatial components.
All spatial contractions use $\delta_{ij}$.

The torsion vector and quadratic contractions become
\begin{align}
	v_0&=-k,
	&
	v_i&=b_i+\mu_i,
	\nonumber\\
	Q_1
	&=
	2b^2-2K_{ij}K_{ij}
	-N_{ij}N_{ij}+L_{ijk}L_{ijk},
	\nonumber\\
	Q_2
	&=
	b^2-K_{ij}K_{ji}
	+2R_{ij}N_{ij}+L_{ijk}L_{kji}.
	\label{eq:app_electric_magnetic_contractions}
\end{align}
Using
\begin{equation}
	K_{ij}K_{ij}
	=
	S^2+R^2+\frac{k^2}{3},
	\qquad
	K_{ij}K_{ji}
	=
	S^2-R^2+\frac{k^2}{3},
\end{equation}
together with Eq.~\eqref{eq:app_inverse_contractions},
one obtains
\begin{equation}
	\boxed{
		\begin{aligned}
			I_v
			&=
			b^2-k^2+2b_i\mu_i+\mu^2,
			\\
			I_a
			&=
			\frac29R^2+\frac29R_{ij}N_{ij}
			+I_a^{(0)},
			\\
			I_t
			&=
			b^2-\frac12R^2-\frac32S^2
			-b_i\mu_i+R_{ij}N_{ij}+I_t^{(0)}.
		\end{aligned}
	}
	\label{eq:app_complete_torsion_invariants}
\end{equation}
Here the velocity-independent magnetic contributions
are
\begin{align}
	I_a^{(0)}
	&=
	\frac1{18}N_{ij}N_{ij}
	+\frac19L_{ijk}L_{kji}
	-\frac1{18}L_{ijk}L_{ijk},
	\nonumber\\
	I_t^{(0)}
	&=
	\frac34\left[
	-N_{ij}N_{ij}
	+L_{ijk}L_{ijk}
	-\frac23\mu^2
	+6I_a^{(0)}
	\right].
	\label{eq:app_magnetic_invariants}
\end{align}

In particular, the TEGR combination reduces to
\begin{equation}
	\boxed{
		T
		=
		\frac23k^2-S^2
		-2b_i\mu_i+R_{ij}N_{ij}+T^{(0)},
	}
	\label{eq:app_complete_TEGR_scalar}
\end{equation}
where
\begin{equation}
	T^{(0)}
	=
	-\frac14N_{ij}N_{ij}
	+\frac14L_{ijk}L_{ijk}
	+\frac12L_{ijk}L_{kji}
	-\mu^2.
	\label{eq:app_magnetic_TEGR_scalar}
\end{equation}

The cancellation of the quadratic vectorial and
rotational electric contributions in the TEGR scalar
does not eliminate their linear magnetic couplings.
These terms determine the corresponding affine
primary momentum relations
\cite{Blixt,BlixtEtAl2021PrimaryConstraints,HamiltonReview}.

\subsection{Affine Legendre map}
\label{app:affine_shifts}

For the quadratic scalar--torsion Lagrangian of
Section~4, introduce
\begin{equation}
	y=s_0,
	\qquad
	\tau=\frac{k}{\sqrt3},
	\qquad
	z=(b,R,S,\tau,y).
\end{equation}
Since
\begin{equation}
	s_as^a=-y^2+s_is_i,
	\qquad
	v^as_a=ky+(b_i+\mu_i)s_i,
\end{equation}
the complete electric dependence of the Lagrangian
can be written as
\begin{equation}
	\mathcal L
	=
	\mathcal L_0+\ell^{\mathrm T}z
	+\frac12z^{\mathrm T}Wz,
	\label{eq:app_affine_lagrangian}
\end{equation}
where $W$ is the reduced kinetic matrix of Section~6.

The velocity-independent contribution is
\begin{align}
	\mathcal L_0
	={}&
	-\frac12Zs_is_i-V
	-\frac12C_v\mu^2
	-\frac12C_aI_a^{(0)}
	-\frac12C_tI_t^{(0)}
	+A\mu_is_i.
	\label{eq:app_velocity_independent_lagrangian}
\end{align}
The affine coefficients follow directly from
Eq.~\eqref{eq:app_complete_torsion_invariants}:
\begin{equation}
	\boxed{
		\begin{aligned}
			\ell_{V,i}
			&=
			\left(\frac{C_t}{2}-C_v\right)\mu_i+As_i,
			\\
			\ell_{R,ij}
			&=
			-\left(\frac{C_a}{9}+\frac{C_t}{2}\right)N_{ij},
			\\
			\ell_S&=\ell_\tau=\ell_y=0.
		\end{aligned}
	}
	\label{eq:app_affine_momentum_shifts}
\end{equation}

Let $\mathfrak{p}$ denote the projected
canonical momenta per unit spatial volume.
The shifted momentum vector is defined by
\begin{equation}
	p=\mathfrak{p}-\ell.
\end{equation}
The reduced Legendre map therefore takes
the form
\begin{equation}
	p=Wz.
\end{equation}
The kinetic matrix is explicitly given by
\begin{equation}
	W=
	\operatorname{diag}
	\left(
	\lambda_V\mathbb{1}_3,
	\lambda_R\mathbb{1}_3,
	\lambda_S\mathbb{1}_5,
	W_m
	\right),
	\label{eq:app_affine_legendre_map}
\end{equation}
with the kinetic coefficients defined in Section~6:
\begin{equation}
	\lambda_V=-(C_v+C_t),
	\qquad
	\lambda_R=\frac{C_t}{2}-\frac{2C_a}{9},
	\qquad
	\lambda_S=\frac32C_t,
\end{equation}
and
\begin{equation}
	W_m=
	\begin{pmatrix}
		3C_v & \sqrt3 A\\
		\sqrt3 A & Z
	\end{pmatrix},
	\qquad
	\det W_m=3\Delta,
	\qquad
	\Delta=C_vZ-A^2.
	\label{eq:app_mixed_kinetic_matrix}
\end{equation}

On a constant-rank branch, the primary
momentum relations are characterized by
\begin{equation}
	n^{\mathrm T}p
	=
	n^{\mathrm T}(\mathfrak{p}-\ell)
	\approx0,
	\qquad n\in\ker W.
\end{equation}
In particular,
\begin{align}
	\lambda_V=0:\qquad&
	\mathfrak{p}_{V,i}
	-
	\left(\frac{C_t}{2}-C_v\right)\mu_i
	-
	As_i
	\approx0,\\
	\lambda_R=0:\qquad&
	\mathfrak{p}_{R,ij}
	+
	\left(\frac{C_a}{9}+\frac{C_t}{2}\right)
	N_{ij}
	\approx0,\\
	\lambda_S=0:\qquad&
	\mathfrak{p}_{S,ij}
	\approx0.
\end{align}
Equivalently, the corresponding shifted
momentum components satisfy
$p_V\approx0$, $p_R\approx0$, and
$p_S\approx0$ on their respective
degenerate branches.

The singular mixed sector requires separate treatment.
For $\Delta=0$ and $C_v\neq0$, its quadratic
Lagrangian becomes
\begin{equation}
	\mathcal L_m^{(2)}
	=
	\frac{3C_v}{2}
	\left(
	\tau+\frac{A}{\sqrt3 C_v}y
	\right)^2.
\end{equation}
The corresponding primary relation and reduced
kinetic Hamiltonian are
\begin{equation}
	\sqrt3 A p_\tau-3C_vp_y\approx0,
	\qquad
	\mathcal H_m=\frac{p_\tau^2}{6C_v}.
	\label{eq:app_singular_mixed_sector}
\end{equation}
If $\Delta=C_v=0$, then $A=0$. For $Z\neq0$,
one obtains
\begin{equation}
	p_\tau\approx0,
	\qquad
	\mathcal H_m=\frac{p_y^2}{2Z}.
\end{equation}
If $Z=0$ as well, both mixed momenta are constrained
and $\mathcal H_m=0$.

A unified expression for the reduced Legendre
transform is
\begin{equation}
	\boxed{
		\mathcal H_{\mathrm{red}}
		=
		\frac12p^{\mathrm T}W^+p-\mathcal L_0,
		\qquad
		p\in\operatorname{Im}W,
	}
	\label{eq:app_reduced_legendre_transform}
\end{equation}
where $W^+$ denotes the Moore--Penrose inverse
in the chosen normalized velocity basis.

Indeed, every solution of the Legendre map has
the form
\begin{equation}
	z=W^+p+z_0,
	\qquad
	z_0\in\ker W.
\end{equation}
Since $W$ is symmetric and $p\in\operatorname{Im}W$,
one has $p^{\mathrm T}z_0=0$. The reduced Hamiltonian
is therefore independent of the undetermined null
velocities.

The latter enter the total Hamiltonian through
multipliers of the corresponding primary constraints.
The rank classification and regular-sector inversion
are given in Section~6 and are not repeated here.

These algebraic relations do not determine the
secondary constraints or their first- and second-class
classification
\cite{Blixt,BlixtEtAl2021PrimaryConstraints,
	Dirac,Henneaux}.

\subsection{TEGR and scalar--tensor limits}
\label{app:TEGR_BD_checks}

The curvature-equivalent scalar--tensor sector
provides a direct consistency check of the affine
momentum relations. Substituting the coefficients
of Section~4,
\begin{equation}
	C_v=-\frac{2F}{3\kappa},
	\qquad
	C_a=\frac{3F}{2\kappa},
	\qquad
	C_t=\frac{2F}{3\kappa},
	\qquad
	A=-\frac{F'}{\kappa},
\end{equation}
into Eqs.~\eqref{eq:app_affine_momentum_shifts}
and \eqref{eq:app_mixed_kinetic_matrix} gives
\begin{equation}
	\lambda_V=\lambda_R=0,
	\qquad
	\lambda_S=\frac{F}{\kappa},
\end{equation}
together with
\begin{equation}
	\boxed{
		\ell_{V,i}
		=
		\frac{F\mu_i-F's_i}{\kappa},
		\qquad
		\ell_{R,ij}
		=
		-\frac{F}{2\kappa}N_{ij}.
	}
	\label{eq:app_scalar_tensor_affine_shifts}
\end{equation}
The corresponding six primary momentum
relations are
\begin{align}
	\mathfrak{p}_{V,i}
	-
	\frac{F\mu_i-F's_i}{\kappa}
	&\approx0,\\
	\mathfrak{p}_{R,ij}
	+
	\frac{F}{2\kappa}N_{ij}
	&\approx0.
\end{align}
Equivalently,
\begin{equation}
	p_{V,i}\approx0,
	\qquad
	p_{R,ij}\approx0.
\end{equation}

For minimally coupled TEGR with a canonical scalar,
$F=Z=1$ and $A=0$. Hence
\begin{equation}
	\ell_{V,i}=\frac{\mu_i}{\kappa},
	\qquad
	\ell_{R,ij}=-\frac{N_{ij}}{2\kappa},
	\qquad
	W_m=
	\begin{pmatrix}
		-2/\kappa&0\\
		0&1
	\end{pmatrix}.
\end{equation}
It follows that
\begin{equation}
	\operatorname{rank}W=7,
	\qquad
	\dim\ker W=6,
\end{equation}
in agreement with the TEGR kinetic degeneracies
\cite{Maluf,Blixt,HamiltonReview}.

For the general curvature-equivalent family,
\begin{equation}
	\Delta
	=
	-\frac{2FZ}{3\kappa}
	-\frac{(F')^2}{\kappa^2}
	=
	-\frac{2F^2}{3\kappa}Z_E,
	\label{eq:app_scalar_tensor_mixed_determinant}
\end{equation}
where the last equality uses the Einstein-frame
coefficient $Z_E$ of Section~4 on the branch $F>0$.

For $F>0$, the reduced kinetic rank is therefore
seven when $Z_E\neq0$ and six when $Z_E=0$.
This additional degeneracy is independent of the
six vectorial and rotational null directions.

In the generalized Brans--Dicke specialization
\cite{Brans,H3,YildirimColey},
\begin{equation}
	F=\Phi,
	\qquad
	Z=\frac{\omega_{\mathrm{BD}}(\Phi)}{\kappa\Phi},
\end{equation}
one obtains
\begin{equation}
	\Delta
	=
	-\frac{3+2\omega_{\mathrm{BD}}}{3\kappa^2}.
\end{equation}
On the degenerate branch
$\omega_{\mathrm{BD}}=-3/2$, with $\Phi\neq0$,
Eq.~\eqref{eq:app_singular_mixed_sector} becomes
\begin{equation}
	\boxed{
		2\Phi p_\Phi-3p_k\approx0,
		\qquad
		p_k=\frac{p_\tau}{\sqrt3}.
	}
	\label{eq:app_BD_primary_constraint}
\end{equation}
Here $p_\Phi$ denotes the momentum conjugate to the
normal scalar velocity of $\Phi$.

The mixed canonical degeneracy thus agrees with
the disappearance of the second-order scalar term
in the trace-reduced scalar--tensor field equation
of Section~5.

All ranks and primary relations established here
refer to the reduced coframe--scalar velocity matrix.
They do not include the independent connection and
curvature-multiplier sectors, nor do they constitute
a physical degree-of-freedom count.

\section{Boundary terms and symplectic consistency}
\label{app:boundary_symplectic}

This appendix establishes the consistency of the
boundary-equivalent scalar--torsion actions and
clarifies the relation between restricted connection
variations and the curvature-multiplier formulation.
The presymplectic conventions are those of Section~7.

\subsection{Boundary-equivalent Lagrangian representatives}
\label{app:boundary_equivalence}

The scalar-dependent boundary interaction introduced
in Section~4 satisfies
\begin{align}
	L_B
	&=
	-\frac12 C_B(\varphi)B\,\epsilon
	\nonumber\\
	&=
	-C_B\,d(\iota_v\epsilon)
	\nonumber\\
	&=
	A(\varphi)v^\mu\partial_\mu\varphi\,\epsilon
	-d\mu,
	\label{eq:app_boundary_representatives}
\end{align}
where
\begin{equation}
	A=C_B',
	\qquad
	\mu=C_B\iota_v\epsilon.
\end{equation}
Thus, denoting the first-order derivative interaction
by $L_Y$, one has
\begin{equation}
	L_B=L_Y-d\mu.
\end{equation}

The replacement of $L_Y$ by $L_B$ leaves the bulk
Euler--Lagrange equations unchanged and induces the
presymplectic potential transformation
\begin{equation}
	\Theta_B(\delta)
	=
	\Theta_Y(\delta)-\delta\mu.
	\label{eq:app_boundary_potential_shift}
\end{equation}

For possibly noncommuting field-space variations,
the convention of Section~7 extends to
\begin{equation}
	\omega(\delta_1,\delta_2)
	=
	\delta_2\Theta(\delta_1)
	-\delta_1\Theta(\delta_2)
	+\Theta([\delta_1,\delta_2]).
\end{equation}
Consequently,
\begin{align}
	\omega_B-\omega_Y
	&=
	-\delta_2\delta_1\mu
	+\delta_1\delta_2\mu
	-[\delta_1,\delta_2]\mu
	\nonumber\\
	&=0.
\end{align}
Hence
\begin{equation}
	\boxed{\omega_B=\omega_Y.}
	\label{eq:app_boundary_current_equivalence}
\end{equation}

The two representatives therefore induce the same
presymplectic current when their potentials are
chosen according to
Eq.~\eqref{eq:app_boundary_potential_shift}.
Their boundary variational principles and canonical
boundary terms must nevertheless be compared using
compatible boundary conditions
\cite{LeeWald,Henneaux}.

\subsection{Curvature multiplier and restricted variations}
\label{app:multiplier_presymplectic}

For the curvature-multiplier Lagrangian
\begin{equation}
	L_\lambda=\lambda_{ab}\wedge R^{ab},
\end{equation}
the identity $\delta R^{ab}=D\delta\omega^{ab}$
gives
\begin{align}
	\delta L_\lambda
	={}&
	\delta\lambda_{ab}\wedge R^{ab}
	+\delta\omega^{ab}\wedge D\lambda_{ab}
	+d(\lambda_{ab}\wedge\delta\omega^{ab}).
	\label{eq:app_multiplier_variation}
\end{align}
This establishes the multiplier potential used in
Sections~5 and~7,
\begin{equation}
	\Theta_\lambda
	=
	\lambda_{ab}\wedge\delta\omega^{ab}.
\end{equation}

Let $\mathcal J_{ab}$ denote the connection source
three-form defined in Section~5. On the multiplier
constraint surface,
\begin{equation}
	R^{ab}=0,
	\qquad
	D\lambda_{ab}=-\mathcal J_{ab}.
\end{equation}

Locally, a tangent variation preserving flatness
can be represented as
\begin{equation}
	\delta\omega^{ab}=D\chi^{ab}.
\end{equation}
The multiplier potential then becomes
\begin{align}
	\Theta_\lambda
	&=
	\lambda_{ab}\wedge D\chi^{ab}
	=
	d(\lambda_{ab}\chi^{ab})
	+\mathcal J_{ab}\chi^{ab}.
	\label{eq:app_multiplier_restricted_potential}
\end{align}

The restricted-variation potential obtained in
Section~5 is
\begin{equation}
	\Theta_{\mathrm{res}}
	=
	\Theta_{h,\varphi}
	+\mathcal J_{ab}\chi^{ab}.
\end{equation}
Consequently, on the common local solution space,
\begin{equation}
	\boxed{
		\Theta_{\mathrm{tot}}
		=
		\Theta_{\mathrm{res}}
		+d(\lambda_{ab}\chi^{ab}).
	}
	\label{eq:app_restricted_multiplier_equivalence}
\end{equation}

For commuting variations tangent to this solution
space, it follows that
\begin{equation}
	\omega_{\mathrm{tot}}
	-
	\omega_{\mathrm{res}}
	=
	d\mathcal K(\delta_1,\delta_2),
	\label{eq:app_relative_presymplectic_current}
\end{equation}
where
\begin{align}
	\mathcal K(\delta_1,\delta_2)
	={}&
	\delta_2(\lambda_{ab}\chi_1^{ab})
	-
	\delta_1(\lambda_{ab}\chi_2^{ab}).
\end{align}
Here $\chi_i$ is the field-dependent parameter
associated with $\delta_i\omega=D\chi_i$. The variations in Eq.~(B.17) act on both
the multiplier and the field-dependent
parameters $\chi_i$. In particular,
\begin{align}
	K(\delta_1,\delta_2)
	&=
	\delta_2\lambda_{ab}\,\chi_1^{ab}
	-
	\delta_1\lambda_{ab}\,\chi_2^{ab}
	+
	\lambda_{ab}
	\left(
	\delta_2\chi_1^{ab}
	-
	\delta_1\chi_2^{ab}
	\right).
\end{align}
The last contribution cannot in general
be omitted when the local representation
$\delta_i\omega=D\chi_i$ is field dependent.

Integration over a Cauchy hypersurface yields
\begin{equation}
	\boxed{
		\Omega_{\mathrm{tot}}
		-
		\Omega_{\mathrm{res}}
		=
		\int_{\partial\Sigma}
		\mathcal K(\delta_1,\delta_2).
	}
	\label{eq:app_relative_presymplectic_form}
\end{equation}

The two formulations therefore have locally
equivalent presymplectic structures modulo a
boundary contribution. Equality of the integrated
forms requires this contribution to vanish.

This result complements the local equivalence of
the connection equations established in Section~5.
It does not imply equivalence of unrestricted
global phase spaces.

\subsection{Multiplier gauge transformations and boundary charges}
\label{app:multiplier_gauge}

The curvature-multiplier action admits the shift
symmetry
\begin{equation}
	\delta_\zeta\lambda_{ab}=D\zeta_{ab},
	\qquad
	\delta_\zeta\omega^{ab}
	=
	\delta_\zeta h^a
	=
	\delta_\zeta\varphi=0,
\end{equation}
where $\zeta_{ab}$ is a Lorentz-algebra-valued
one-form.

The second Bianchi identity implies
\begin{equation}
	\delta_\zeta L_\lambda
	=
	d(\zeta_{ab}\wedge R^{ab}).
\end{equation}
On the flat sector, this symmetry is reducible
under
\begin{equation}
	\zeta_{ab}\longmapsto
	\zeta_{ab}+D\alpha_{ab},
\end{equation}
since $D^2\alpha=[R,\alpha]=0$.

For a tangent variation satisfying
$D\delta\omega^{ab}=0$, the multiplier contribution
to the presymplectic current of Section~7 gives
\begin{align}
	\omega_\lambda(\delta,\delta_\zeta)
	&=
	D\zeta_{ab}\wedge\delta\omega^{ab}
	\nonumber\\
	&=
	d(\zeta_{ab}\wedge\delta\omega^{ab}).
\end{align}
Therefore,
\begin{equation}
	\boxed{
		\Omega_{\mathrm{tot}}(\delta,\delta_\zeta)
		=
		\int_{\partial\Sigma}
		\zeta_{ab}\wedge\delta\omega^{ab}.
	}
	\label{eq:app_multiplier_boundary_charge}
\end{equation}

For compactly supported gauge parameters, or
boundary conditions making this integral vanish,
the multiplier shift is a degenerate direction
of the presymplectic form.

For field-independent boundary parameters, the
corresponding surface-charge variation is integrable:
\begin{equation}
	\delta Q_\zeta
	=
	\Omega_{\mathrm{tot}}(\delta,\delta_\zeta),
	\qquad
	Q_\zeta
	=
	\int_{\partial\Sigma}
	\zeta_{ab}\wedge\omega^{ab}
	+\mathrm{const.},
	\label{eq:app_multiplier_surface_charge}
\end{equation}
in a fixed boundary trivialization and with the
Hamiltonian sign convention specified above.
Its interpretation as a physical boundary charge
depends on the admissible boundary conditions and
gauge transformations.

For field-dependent parameters $\zeta_{ab}$,
the integrability condition must be examined
separately. In particular, the variation
of $\int_{\partial\Sigma}\zeta_{ab}\wedge
\omega^{ab}$ then contains an additional
term involving $\delta\zeta_{ab}$. The expression above therefore applies to
the field-independent parameter sector
with the specified boundary trivialization.

Finally, the local representation
$\delta\omega=D\chi$ and the local solvability of
$D\lambda=-\mathcal J$ need not extend globally.
On a flat Lorentz bundle, the relevant obstructions
are associated with the twisted cohomology classes
\begin{equation}
	[\delta\omega]\in H_D^1(M),
	\qquad
	[\mathcal J]\in H_D^3(M),
\end{equation}
where
\begin{equation}
	H_D^p(M)
	=
	\frac{
		\ker(D:\Omega^p\rightarrow\Omega^{p+1})
	}{
		\operatorname{im}
		(D:\Omega^{p-1}\rightarrow\Omega^p)
	}.
\end{equation}
The differential forms are understood to take
values in the adjoint Lorentz bundle.

Moreover, homogeneous multiplier solutions modulo
exact shifts may contribute classes in $H_D^2(M)$.
The appropriate cohomology must incorporate the
imposed support and boundary conditions.

Thus the equivalence between restricted and
multiplier formulations is local unless the
global flat-connection moduli, multiplier sectors
and boundary data are controlled independently
\cite{LeeWald,Dirac,Henneaux}.

\section{Mode normalization and exact Bogoliubov coefficients}
\label{app:mode_normalization}

This appendix complements the fixed-background
quantization of Sections~7 and~8 and the geometrical
applications of Section~11. We summarize the relevant
mode normalization identities and derive the exact
scattering coefficients and integrated particle
densities associated with the solvable torsion profiles.

\subsection{Conserved Klein--Gordon product}
\label{app:KG_product}

For two complex solutions $u$ and $w$ of the
Klein--Gordon operator
\begin{equation}
	P=\mathring{\Box}-M^2,
\end{equation}
with real $M^2$, the sesquilinear current
\begin{equation}
	j^\mu(u,w)
	=
	i\left(
	u^*\partial^\mu w
	-
	w\partial^\mu u^*
	\right)
\end{equation}
satisfies
\begin{equation}
	\mathring{\nabla}_\mu j^\mu
	=
	\nabla^{\mathrm{TP}}_\mu j^\mu-v_\mu j^\mu
	=
	i\left[u^*Pw-w(Pu)^*\right]
	=0.
\end{equation}

The associated Klein--Gordon product is
\begin{equation}
	(u,w)_{\mathrm{KG}}
	=
	i\int_\Sigma d^3x\,\sqrt{q}\,
	\left(
	u^*n^\mu\partial_\mu w
	-
	wn^\mu\partial_\mu u^*
	\right).
	\label{eq:app_KG_product}
\end{equation}
It is independent of the Cauchy hypersurface
provided the boundary flux vanishes.

For a normalized positive-frequency mode family,
\begin{align}
	(u_\alpha,u_\beta)_{\mathrm{KG}}
	&=\delta_{\alpha\beta},
	\nonumber\\
	(u_\alpha^*,u_\beta^*)_{\mathrm{KG}}
	&=-\delta_{\alpha\beta},
	\nonumber\\
	(u_\alpha,u_\beta^*)_{\mathrm{KG}}
	&=0.
	\label{eq:app_KG_orthonormality}
\end{align}
These relations provide the mode normalization
underlying the canonical algebra of Section~8,
without selecting a preferred quantum state
\cite{BD,WaldQ,Fulling}.

\subsection{Cosmological and anisotropic mode normalization}
\label{app:cosmological_normalization}

Consider a separated mode equation of the form
\begin{equation}
	\ddot f_\alpha+\Theta\dot f_\alpha
	+\omega_\alpha^2(t)f_\alpha=0,
	\qquad
	\Theta=\frac{\dot{\mathcal V}}{\mathcal V},
\end{equation}
where $\mathcal V$ is the time-dependent spatial
volume factor.

For real $\omega_\alpha^2$, the Wronskian satisfies
\begin{equation}
	\frac{d}{dt}
	\left[
	\mathcal V
	\left(
	f_\alpha\dot f_\alpha^*
	-
	\dot f_\alpha f_\alpha^*
	\right)
	\right]=0.
\end{equation}
With spatial modes normalized in the
time-independent coordinate measure, the
Klein--Gordon normalization requires
\begin{equation}
	\mathcal V
	\left(
	f_\alpha\dot f_\alpha^*
	-
	\dot f_\alpha f_\alpha^*
	\right)=i.
	\label{eq:app_volume_Wronskian}
\end{equation}

The rescaling $\chi_\alpha=\mathcal V^{1/2}f_\alpha$
therefore gives
\begin{align}
	\ddot\chi_\alpha+\Omega_\alpha^2\chi_\alpha&=0,
	\nonumber\\
	\Omega_\alpha^2
	&=
	\omega_\alpha^2
	-\frac12\dot\Theta
	-\frac14\Theta^2,
	\label{eq:app_rescaled_frequency}\\
	\chi_\alpha\dot\chi_\alpha^*
	-
	\dot\chi_\alpha\chi_\alpha^*
	&=i.
\end{align}

The geometries considered in Section~11 correspond to
\begin{equation}
	\mathcal V=
	\begin{cases}
		a^3, & \text{Robertson--Walker},\\
		a_1a_2a_3, & \text{Bianchi type I},\\
		AC^2, & \text{Kantowski--Sachs}.
	\end{cases}
\end{equation}

For spatially flat Robertson--Walker spacetime
in conformal time, the rescaling $\chi_k=af_k$
instead gives
\begin{equation}
	\chi_k\chi_k^{*\prime}
	-
	\chi_k'\chi_k^*=i.
\end{equation}
For real de Sitter index $\nu$, this normalization
follows directly from
\begin{equation}
	H_\nu^{(1)}(x)
	\frac{dH_\nu^{(2)}(x)}{dx}
	-
	\frac{dH_\nu^{(1)}(x)}{dx}
	H_\nu^{(2)}(x)
	=
	-\frac{4i}{\pi x}.
\end{equation}
For complex $\nu$, the normalization follows
from the positive-frequency short-wavelength
asymptotics and Wronskian conservation
\cite{BD,Fulling,Parker}.

\subsection{Static spherical normalization and scattering flux}
\label{app:spherical_normalization}

For the static spherical metric of Section~11,
\begin{equation}
	ds^2=-A^2dt^2+D^2dr^2+C^2d\Omega^2,
\end{equation}
introduce the separated modes and tortoise coordinate
\begin{equation}
	u_{\sigma\ell m}
	=
	e^{-i\sigma t}Y_{\ell m}R_{\sigma\ell},
	\qquad
	\frac{dr_*}{dr}=\frac{D}{A},
	\qquad
	\psi_{\sigma\ell}=CR_{\sigma\ell}.
\end{equation}

Equation~\eqref{eq:app_KG_product} reduces to
\begin{align}
	&(u_{\sigma\ell m},
	u_{\sigma'\ell'm'})_{\mathrm{KG}}
	\nonumber\\
	&\quad=
	(\sigma+\sigma')
	e^{i(\sigma-\sigma')t}
	\delta_{\ell\ell'}\delta_{mm'}
	\int dr_*\,
	\psi_{\sigma\ell}^*
	\psi_{\sigma'\ell}.
	\label{eq:app_radial_KG_product}
\end{align}

For the real radial potential appearing in
\begin{equation}
	-\frac{d^2\psi}{dr_*^2}
	+V_\ell\psi=\sigma^2\psi,
\end{equation}
the conserved radial flux is
\begin{equation}
	\mathcal F
	=
	\frac{1}{2i}
	\left(
	\psi^*\frac{d\psi}{dr_*}
	-
	\psi\frac{d\psi^*}{dr_*}
	\right).
\end{equation}

Suppose the two asymptotic regions admit real
positive wave numbers $k_-$ and $k_+$. For a
wave incident from the left,
\begin{equation}
	\psi\sim
	\begin{cases}
		e^{ik_-r_*}
		+\mathcal R e^{-ik_-r_*},
		&r_*\rightarrow-\infty,\\
		\mathcal T e^{ik_+r_*},
		&r_*\rightarrow+\infty.
	\end{cases}
\end{equation}
Flux conservation then gives
\begin{equation}
	\boxed{
		|\mathcal R|^2
		+
		\frac{k_+}{k_-}|\mathcal T|^2=1.
	}
	\label{eq:app_radial_flux}
\end{equation}

The wave-number ratio is essential when the
asymptotic potentials differ, as in certain
teleparallel Schwarzschild realizations.
An imaginary asymptotic wave number instead
corresponds to an evanescent channel.

The spectral construction additionally requires
an appropriate self-adjoint radial realization
and admissible boundary conditions
\cite{WaldQ,Fulling,KayWald}.

\subsection{Exact hypergeometric modes and Bogoliubov coefficients}
\label{app:exact_Bogoliubov}

The boost- and rotation-generated torsion profiles
of Section~2 lead to the common mode equation
\begin{equation}
	\frac{d^2u_k}{dx^2}
	+
	\left[
	K^2+L\,\mathrm{sech}^2x
	\right]u_k=0,
	\label{eq:app_exact_mode_equation}
\end{equation}
where
\begin{equation}
	x=\frac{t}{\tau},
	\qquad
	K=\omega_k\tau,
	\qquad
	\omega_k=\sqrt{k^2+m^2},
\end{equation}
and
\begin{equation}
	L=
	\begin{cases}
		\varepsilon^2g_{\mathrm{boost}}b_0^2\tau^2,
		&\text{boost realization},\\
		\varepsilon^2g_{\mathrm{rot}}c_0^2\tau^2,
		&\text{rotation realization}.
	\end{cases}
\end{equation}
We assume $\tau>0$, $K>0$ and real $L$.

Introduce
\begin{equation}
	z=\frac{1+\tanh x}{2},
	\qquad
	\frac{dz}{dx}=2z(1-z),
\end{equation}
and factorize the asymptotic oscillations through
\begin{equation}
	u_k=z^{-iK/2}(1-z)^{iK/2}F(z).
\end{equation}
Equation~\eqref{eq:app_exact_mode_equation}
then reduces to
\begin{equation}
	z(1-z)F''
	+(1-iK-2z)F'
	+LF=0.
\end{equation}

This is the hypergeometric equation with parameters
\begin{equation}
	a=-\lambda,
	\qquad
	b=1+\lambda,
	\qquad
	c=1-iK,
\end{equation}
where
\begin{equation}
	\lambda(\lambda+1)=L,
	\qquad
	\lambda=\frac{-1+\sqrt{1+4L}}{2}.
\end{equation}

The incoming normalized mode is therefore
\begin{align}
	u_k^{\mathrm{in}}
	&=
	\frac{
		z^{-iK/2}(1-z)^{iK/2}
	}{\sqrt{2\omega_k}}
	\nonumber\\
	&\quad\times
	{}_2F_1(-\lambda,1+\lambda;1-iK;z).
	\label{eq:app_exact_in_mode}
\end{align}

Since $z\sim e^{2x}$ as $x\rightarrow-\infty$,
this solution approaches
$e^{-i\omega_kt}/\sqrt{2\omega_k}$ and satisfies
the normalized Wronskian condition.

At $z\rightarrow1$, the hypergeometric connection
formula yields
\begin{equation}
	u_k^{\mathrm{in}}
	\sim
	\frac{
		\alpha_ke^{-i\omega_kt}
		+
		\beta_ke^{i\omega_kt}
	}{\sqrt{2\omega_k}},
\end{equation}
with
\begin{align}
	\alpha_k
	&=
	\frac{
		\Gamma(1-iK)\Gamma(-iK)
	}{
		\Gamma(1+\lambda-iK)
		\Gamma(-\lambda-iK)
	},
	\label{eq:app_exact_alpha}\\
	\beta_k
	&=
	\frac{
		\Gamma(1-iK)\Gamma(iK)
	}{
		\Gamma(-\lambda)\Gamma(1+\lambda)
	}.
	\label{eq:app_exact_beta}
\end{align}
Euler's reflection formula gives
\begin{equation}
	\boxed{
		\beta_k=
		\frac{i\sin(\pi\lambda)}
		{\sinh(\pi K)}.
	}
\end{equation}

Consequently,
\begin{equation}
	|\alpha_k|^2-|\beta_k|^2=1,
	\qquad
	N_k=
	\frac{|\sin(\pi\lambda)|^2}
	{\sinh^2(\pi K)},
	\label{eq:app_exact_particle_spectrum}
\end{equation}
in agreement with the Bogoliubov normalization
of Section~8 \cite{BD,Fulling,Parker}.

For $L<-1/4$, the hypergeometric index becomes
\begin{equation}
	\lambda=-\frac12+i\rho,
	\qquad
	\rho=\sqrt{-L-\frac14}.
\end{equation}
Since $\sin(\pi\lambda)=-\cosh(\pi\rho)$,
the spectrum remains real and nonnegative:
\begin{equation}
	N_k=
	\frac{\cosh^2(\pi\rho)}
	{\sinh^2(\pi K)}.
	\label{eq:app_complex_index_spectrum}
\end{equation}

The transition to a complex index is distinct
from the occurrence of a negative instantaneous
frequency squared, which requires $L<-K^2$
for the corresponding mode. Neither condition
invalidates the exact asymptotic Bogoliubov
construction.

\subsection{Transparent profiles and transmission phase}
\label{app:transparent_profiles}

For the discrete family
\begin{equation}
	L=n(n+1),
	\qquad
	n\in\mathbb N_0,
\end{equation}
one has $\lambda=n$ and $\beta_k=0$.

Using the gamma-function recurrence relation in
Eq.~\eqref{eq:app_exact_alpha}, the remaining
coefficient reduces to
\begin{equation}
	\boxed{
		\alpha_k=
		\prod_{j=1}^{n}
		\frac{K-ij}{K+ij}.
	}
	\label{eq:app_transparent_alpha}
\end{equation}
Thus $|\alpha_k|=1$, and the exact transmission
phase is
\begin{equation}
	\delta_n(K)
	=
	-2\sum_{j=1}^{n}
	\arctan\left(\frac{j}{K}\right)
	\quad (\mathrm{mod}\ 2\pi).
	\label{eq:app_transmission_phase}
\end{equation}

For the first nontrivial transparent profile,
$L=2$, the hypergeometric polynomial reduces
to a linear function of $z$, giving
\begin{equation}
	\boxed{
		u_k^{\mathrm{in}}(t)
		=
		\frac{e^{-i\omega_kt}}{\sqrt{2\omega_k}}
		\frac{
			K-i\tanh(t/\tau)
		}{K+i}.
	}
	\label{eq:app_first_transparent_mode}
\end{equation}

Although the asymptotic occupation number
vanishes, the transmission phase and the
intermediate-time mode evolution remain
nontrivial. Transparency to particle production
is therefore weaker than scalar-operator
equivalence, as characterized in Section~3.

\subsection{Integrated particle number and energy densities}
\label{app:integrated_particle_densities}

Define the nonnegative profile-dependent factor
\begin{equation}
	\mathcal A(L)=|\sin(\pi\lambda)|^2.
\end{equation}
For a real scalar field, the asymptotic particle
number density and vacuum-subtracted particle
energy density are
\begin{align}
	n_{\mathrm{out}}
	&=
	\frac{\mathcal A(L)}{2\pi^2}
	\int_0^\infty
	\frac{k^2\,dk}
	{\sinh^2(\pi\tau\omega_k)},
	\label{eq:app_number_density_integral}\\
	\rho_{\mathrm{out}}
	&=
	\frac{\hbar\mathcal{A}(L)}{2\pi^2}
	\int_0^\infty
	\frac{k^2\omega_k\,dk}
	{\sinh^2(\pi\tau\omega_k)}.
	\label{eq:app_energy_density_integral}
\end{align}
The factor $\hbar$ is retained explicitly
in the asymptotic particle energy, consistently
with the conventions of Sections 8 and 10.

\paragraph{Massive fields.}

For $m>0$, use the expansion
\begin{equation}
	\frac{1}{\sinh^2x}
	=
	4\sum_{j=1}^{\infty}je^{-2jx},
	\qquad x>0,
\end{equation}
together with the modified Bessel integral
\begin{equation}
	\int_0^\infty k^2e^{-a\omega_k}\,dk
	=
	\frac{m^2}{a}K_2(am).
\end{equation}
Differentiation with respect to $a$ gives
\begin{equation}
	\int_0^\infty k^2\omega_k e^{-a\omega_k}\,dk
	=
	\frac{3m^2}{a^2}K_2(am)
	+
	\frac{m^3}{a}K_1(am).
\end{equation}

Setting $a=2\pi j\tau$ yields the exact
convergent series
\begin{equation}
	\boxed{
		n_{\mathrm{out}}
		=
		\frac{\mathcal A(L)m^2}{\pi^3\tau}
		\sum_{j=1}^{\infty}K_2(2\pi jm\tau).
	}
	\label{eq:app_massive_number_density}
\end{equation}
Similarly,
\begin{equation}
	\rho_{\mathrm{out}}
	=
	\frac{3\hbar\mathcal{A}(L)m^2}
	{2\pi^4\tau^2}
	\sum_{j=1}^\infty
	\frac{K_2(2\pi jm\tau)}{j}
	+
	\frac{\hbar\mathcal{A}(L)m^3}
	{\pi^3\tau}
	\sum_{j=1}^\infty
	K_1(2\pi jm\tau).
	\label{eq:app_massive_energy_density}
\end{equation}
Here $K_\nu$ denotes the modified Bessel function
of the second kind.

\paragraph{Massless fields.}

For $m=0$, the substitution $x=\pi\tau k$
reduces both densities to the integral identity
\begin{equation}
	\int_0^\infty
	\frac{x^p}{\sinh^2x}\,dx
	=
	2^{1-p}\Gamma(p+1)\zeta(p),
	\qquad p>1.
\end{equation}
Taking $p=2$ and $p=3$, respectively, gives
\begin{equation}
\boxed{
	n_{\mathrm{out}}
	=
	\frac{\mathcal{A}(L)}{12\pi^3\tau^3},
	\qquad
	\rho_{\mathrm{out}}
	=
	\frac{3\hbar\zeta(3)\mathcal{A}(L)}
	{4\pi^6\tau^4}.
}
	\label{eq:app_massless_densities}
\end{equation}

For nontransparent profiles, the mean
asymptotic particle energy is therefore
\begin{equation}
	\frac{\rho_{\mathrm{out}}}{n_{\mathrm{out}}}
	=
	\frac{9\hbar\zeta(3)}{\pi^3\tau}.
	\label{eq:app_mean_particle_energy}
\end{equation}

Although $N_k\sim k^{-2}$ at small $k$ for
generic nontransparent massless profiles,
both integrated densities are infrared finite.
The strictly zero-frequency mode is excluded
from the preceding in/out normalization.

Both densities vanish for the transparent
family $L=n(n+1)$. At fixed $\mathcal A(L)$,
the massless densities scale as $\tau^{-3}$
and $\tau^{-4}$, respectively.

These results characterize the asymptotic
particle content relative to the out vacuum.
For spatially homogeneous production on
noncompact Minkowski spacetime, finite
densities do not establish a finite total
particle number or global unitary equivalence
of the in and out Fock representations
\cite{Shale1962,WaldQ}.

The densities also exclude transient vacuum
polarization during the torsion pulse.
The corresponding renormalized semiclassical
response requires the separate construction
developed in Section~10
\cite{BD,ParkerToms,HollandsWald}.


\begin{thebibliography}{99}
	
	
	\bibitem{HS}
	K.~Hayashi and T.~Shirafuji,
	``New general relativity,''
	Phys.\ Rev.\ D \textbf{19}, 3524 (1979).
	
	\bibitem{Aldrovandi}
	R.~Aldrovandi and J.~G.~Pereira,
	\emph{Teleparallel Gravity: An Introduction}
	(Springer, Dordrecht, 2013).
	
	\bibitem{Maluf}
	J.~W.~Maluf,
	``The teleparallel equivalent of general relativity,''
	Ann.\ Phys.\ (Berlin) \textbf{525}, 339--357 (2013),
	arXiv:1303.3897 [gr-qc].
	
	\bibitem{BahamondeReview}
	S.~Bahamonde, K.~F.~Dialektopoulos,
	C.~Escamilla-Rivera, G.~Farrugia, V.~Gakis,
	M.~Hendry, M.~Hohmann, J.~L.~Said,
	J.~Mifsud and E.~Di Valentino,
	``Teleparallel gravity: From theory to cosmology,''
	Rep.\ Prog.\ Phys.\ \textbf{86}, 026901 (2023),
	arXiv:2106.13793 [gr-qc].
	
	\bibitem{BahamondeBoehmerKrsak2017}
	S.~Bahamonde, C.~G.~B\"ohmer and M.~Kr\v{s}\v{s}\'ak,
	``New classes of modified teleparallel gravity models,''
	Phys.\ Lett.\ B \textbf{775}, 37--43 (2017),
	arXiv:1706.04920 [gr-qc].
	
	\bibitem{Krssak}
	M.~Kr\v{s}\v{s}\'ak and E.~N.~Saridakis,
	``The covariant formulation of $f(T)$ gravity,''
	Class.\ Quantum Grav.\ \textbf{33}, 115009 (2016),
	arXiv:1510.08432 [gr-qc].
	
	\bibitem{ColeyVanDenHoogenMcNutt2020}
	A.~A.~Coley, R.~J.~van den Hoogen and D.~D.~McNutt,
	``Symmetry and equivalence in teleparallel gravity,''
	J.\ Math.\ Phys.\ \textbf{61}, 072503 (2020).
	
	\bibitem{McNuttColeyVanDenHoogen2021}
	D.~D.~McNutt, A.~A.~Coley and R.~J.~van den Hoogen,
	``Teleparallel geometries not characterized by
	their scalar polynomial torsion invariants,''
	J.\ Math.\ Phys.\ \textbf{62}, 052501 (2021).
	
	\bibitem{ColeySym}
	A.~A.~Coley, R.~J.~van den Hoogen and D.~D.~McNutt,
	``Symmetric teleparallel geometries,''
	Class.\ Quantum Grav.\ \textbf{39}, 22LT01 (2022).
	
	\bibitem{McNuttSym}
	D.~D.~McNutt, A.~A.~Coley and R.~J.~van den Hoogen,
	``A frame based approach to computing symmetries
	with non-trivial isotropy groups,''
	J.\ Math.\ Phys.\ \textbf{64}, 032503 (2023).
	
	\bibitem{McNuttColeyVanDenHoogen2024RC}
	D.~D.~McNutt, A.~A.~Coley and R.~J.~van den Hoogen,
	``Symmetries in Riemann--Cartan geometries,''
	SIGMA \textbf{20}, 078 (2024).
	
	\bibitem{Geng}
	C.-Q.~Geng, C.-C.~Lee,
	E.~N.~Saridakis and Y.-P.~Wu,
	``Teleparallel dark energy,''
	Phys.\ Lett.\ B \textbf{704}, 384--387 (2011),
	arXiv:1109.1092 [hep-th].
	
	\bibitem{BW}
	S.~Bahamonde and M.~Wright,
	``Teleparallel quintessence with a nonminimal coupling
	to a boundary term,''
	Phys.\ Rev.\ D \textbf{92}, 084034 (2015),
	arXiv:1508.06580 [gr-qc].
	
	\bibitem{BBW}
	S.~Bahamonde, C.~G.~B\"ohmer and M.~Wright,
	``Modified teleparallel theories of gravity,''
	Phys.\ Rev.\ D \textbf{92}, 104042 (2015),
	arXiv:1508.05120 [gr-qc].
	
	\bibitem{HJU}
	M.~Hohmann, L.~J\"arv and U.~Ualikhanova,
	``Covariant formulation of scalar-torsion gravity,''
	Phys.\ Rev.\ D \textbf{97}, 104011 (2018),
	arXiv:1801.05786 [gr-qc].
	
	\bibitem{H1}
	M.~Hohmann,
	``Scalar-torsion theories of gravity. I.
	General formalism and conformal transformations,''
	Phys.\ Rev.\ D \textbf{98}, 064002 (2018).
	
	\bibitem{H2}
	M.~Hohmann and C.~Pfeifer,
	``Scalar-torsion theories of gravity. II.
	$L(T,X,Y,\phi)$ theory,''
	Phys.\ Rev.\ D \textbf{98}, 064003 (2018).
	
	\bibitem{H3}
	M.~Hohmann,
	``Scalar-torsion theories of gravity. III.
	Analogue of scalar-tensor gravity
	and conformal invariants,''
	Phys.\ Rev.\ D \textbf{98}, 064004 (2018).
	
	\bibitem{Flathmann}
	K.~Flathmann and M.~Hohmann,
	``Post-Newtonian limit of generalized
	scalar-torsion theories of gravity,''
	Phys.\ Rev.\ D \textbf{101}, 024005 (2020).
	
	\bibitem{HohmannPfeifer2021Axion}
	M.~Hohmann and C.~Pfeifer,
	``Teleparallel axions and cosmology,''
	Eur.\ Phys.\ J.\ C \textbf{81}, 376 (2021),
	arXiv:2012.14423 [gr-qc].
	
	\bibitem{Brans}
	C.~Brans and R.~H.~Dicke,
	``Mach's principle and a relativistic theory
	of gravitation,''
	Phys.\ Rev.\ \textbf{124}, 925--935 (1961).
	
	\bibitem{H2024}
	M.~Hohmann,
	``Field transformations and invariant quantities
	in scalar-teleparallel theories of gravity,''
	Phys.\ Rev.\ D \textbf{109}, 064003 (2024),
	arXiv:2312.17609 [gr-qc].
	
	\bibitem{BD}
	N.~D.~Birrell and P.~C.~W.~Davies,
	\emph{Quantum Fields in Curved Space}
	(Cambridge University Press, Cambridge, 1982).
	
	\bibitem{WaldQ}
	R.~M.~Wald,
	\emph{Quantum Field Theory in Curved Spacetime
		and Black Hole Thermodynamics}
	(University of Chicago Press, Chicago, 1994).
	
	\bibitem{Fulling}
	S.~A.~Fulling,
	\emph{Aspects of Quantum Field Theory in Curved
		Space-Time}
	(Cambridge University Press, Cambridge, 1989).
	
	\bibitem{BGP}
	C.~B\"ar, N.~Ginoux and F.~Pf\"affle,
	\emph{Wave Equations on Lorentzian Manifolds
		and Quantization}
	(European Mathematical Society, Z\"urich, 2007).
	
	\bibitem{Bar}
	C.~B\"ar,
	``Green-hyperbolic operators on globally
	hyperbolic spacetimes,''
	Commun.\ Math.\ Phys.\ \textbf{333}, 1585--1615 (2015),
	arXiv:1310.0738 [math-ph].
	
	\bibitem{BeniniDappiaggiHack2013}
	M.~Benini, C.~Dappiaggi and T.-P.~Hack,
	``Quantum field theory on curved backgrounds:
	A primer,''
	Int.\ J.\ Mod.\ Phys.\ A \textbf{28}, 1330023 (2013),
	arXiv:1306.0527 [gr-qc].
	
	\bibitem{Radzikowski}
	M.~J.~Radzikowski,
	``Micro-local approach to the Hadamard condition
	in quantum field theory on curved space-time,''
	Commun.\ Math.\ Phys.\ \textbf{179}, 529--553 (1996).
	
	\bibitem{BFV}
	R.~Brunetti, K.~Fredenhagen and R.~Verch,
	``The generally covariant locality principle:
	A new paradigm for local quantum physics,''
	Commun.\ Math.\ Phys.\ \textbf{237}, 31--68 (2003),
	arXiv:math-ph/0112041.
	
	\bibitem{FewsterVerch2012}
	C.~J.~Fewster and R.~Verch,
	``Dynamical locality and covariance:
	What makes a physical theory the same
	in all spacetimes?''
	Annales Henri Poincar\'e \textbf{13}, 1613--1674 (2012),
	arXiv:1106.4785 [math-ph].
	
	\bibitem{LandryDirac}
	A.~Landry,
	``Toward Dirac Quantization of Teleparallel Gravity
	with a Coframe--Spin-Connection Pair,''
	arXiv:2611.36580 [gr-qc] (2026).
	
	\bibitem{Blixt}
	D.~Blixt, M.~Hohmann and C.~Pfeifer,
	``Hamiltonian and primary constraints
	of new general relativity,''
	Phys.\ Rev.\ D \textbf{99}, 084025 (2019),
	arXiv:1811.11137 [gr-qc].
	
	\bibitem{BlixtEtAl2021PrimaryConstraints}
	D.~Blixt, M.~Hohmann and C.~Pfeifer,
	``On the gauge fixing in the Hamiltonian analysis
	of general teleparallel theories,''
	Universe \textbf{5}, 143 (2019),
	arXiv:1905.01048 [gr-qc].
	
	\bibitem{HamiltonReview}
	D.~Blixt, M.-J.~Guzm\'an,
	M.~Hohmann and C.~Pfeifer,
	``Review of the Hamiltonian analysis
	in teleparallel gravity,''
	Int.\ J.\ Geom.\ Methods Mod.\ Phys.\
	\textbf{18}, 2130005 (2021).
	
	\bibitem{Dirac}
	P.~A.~M.~Dirac,
	\emph{Lectures on Quantum Mechanics}
	(Belfer Graduate School of Science,
	Yeshiva University, New York, 1964).
	
	\bibitem{Henneaux}
	M.~Henneaux and C.~Teitelboim,
	\emph{Quantization of Gauge Systems}
	(Princeton University Press, Princeton, 1992).
	
	\bibitem{LeeWald}
	J.~Lee and R.~M.~Wald,
	``Local symmetries and constraints,''
	J.\ Math.\ Phys.\ \textbf{31}, 725--743 (1990).
	
	\bibitem{Parker}
	L.~Parker,
	``Quantized fields and particle creation
	in expanding universes. I,''
	Phys.\ Rev.\ \textbf{183}, 1057--1068 (1969).
	
	\bibitem{Shale1962}
	D.~Shale,
	``Linear symmetries of free boson fields,''
	Trans.\ Amer.\ Math.\ Soc.\ \textbf{103},
	149--167 (1962).
	
	\bibitem{DeWitt}
	B.~S.~DeWitt,
	``Quantum field theory in curved spacetime,''
	Phys.\ Rep.\ \textbf{19}, 295--357 (1975).
	
	\bibitem{Vassilevich}
	D.~V.~Vassilevich,
	``Heat kernel expansion: User's manual,''
	Phys.\ Rep.\ \textbf{388}, 279--360 (2003),
	arXiv:hep-th/0306138.
	
	\bibitem{ParkerToms}
	L.~Parker and D.~Toms,
	\emph{Quantum Field Theory in Curved Spacetime:
		Quantized Fields and Gravity}
	(Cambridge University Press, Cambridge, 2009).
	
	\bibitem{HollandsWald}
	S.~Hollands and R.~M.~Wald,
	``Local Wick polynomials and time ordered products
	of quantum fields in curved spacetime,''
	Commun.\ Math.\ Phys.\ \textbf{223}, 289--326 (2001),
	arXiv:gr-qc/0103074.
	
	\bibitem{ColeyLandryVanDenHoogenMcNutt2023}
	A.~A.~Coley, A.~Landry,
	R.~J.~van den Hoogen and D.~D.~McNutt,
	``Generalized teleparallel de Sitter geometries,''
	Eur.\ Phys.\ J.\ C \textbf{83}, 977 (2023).
	
	\bibitem{ColeyLandryVanDenHoogenMcNutt2024}
	A.~A.~Coley, A.~Landry,
	R.~J.~van den Hoogen and D.~D.~McNutt,
	``Spherically symmetric teleparallel geometries,''
	Eur.\ Phys.\ J.\ C \textbf{84}, 334 (2024).
	
	\bibitem{Lopez25}
	D.~F.~L\'opez, A.~A.~Coley and R.~J.~van den Hoogen,
	``On black holes in new general relativity,''
	Class.\ Quantum Grav.\ \textbf{42}, 245011 (2025).
	
	\bibitem{Lopez26}
	D.~F.~L\'opez, A.~A.~Coley and B.~Yildirim,
	``On non-vacuum black holes in new general relativity,''
	Gen.\ Relativ.\ Gravit.\ \textbf{58}, 101 (2026).
	
	\bibitem{YCL}
	B.~Yildirim, A.~A.~Coley and D.~F.~L\'opez,
	``Black Hole Persistence in New General Relativity,''
	Gen.\ Relativ.\ Gravit.\ \textbf{58}, 42 (2026).
	
	\bibitem{YildirimColey}
	B.~Yildirim and A.~A.~Coley,
	``Black Hole Persistence in Scalar Tensor Theories,''
	Gen.\ Relativ.\ Gravit.\ \textbf{58}, 111 (2026).
	
	\bibitem{KayWald}
	B.~S.~Kay and R.~M.~Wald,
	``Theorems on the uniqueness and thermal properties
	of stationary, nonsingular, quasifree states on
	spacetimes with a bifurcate Killing horizon,''
	Phys.\ Rep.\ \textbf{207}, 49--136 (1991).
	
\end{thebibliography}
\end{document}